\documentclass[aps,prl,reprint,floatfix]{revtex4-2}
\usepackage{amsmath}
\usepackage{amssymb}
\usepackage[T1]{fontenc}
\usepackage{graphicx}
\usepackage{xcolor}
\usepackage{booktabs}
\usepackage{docmute}
\newcommand{\be}{\begin{eqnarray}}
\newcommand{\ee}{\end{eqnarray}}

\newcommand{\dt}{{\Delta t}}
\makeatletter
\def\SI@strip M-#1\@nil{#1}
\newcommand{\SI@key}[1]{\SI@test#1\@empty\@empty\@nil{#1}}
\def\SI@test#1#2#3\@nil#4{\ifx#1M\ifx#2-\SI@strip#4\@nil\else S-#4\fi\else S-#4\fi}
\newcommand{\SIlabels}{%
  \let\SI@label\label \let\SI@ltxlabel\ltx@label \let\SI@ref\ref
  \renewcommand{\label}[1]{\SI@label{S-##1}}%
  \renewcommand{\ltx@label}[1]{\SI@ltxlabel{S-##1}}%
  \renewcommand{\ref}[1]{\SI@ref{\SI@key{##1}}}}
\makeatother
\begin{document}

\author{Pietro Faccioli}
\email{pietro.faccioli@unimib.it}
\affiliation{Dipartimento di Fisica Universit\`a di Milano-Bicocca, Piazza della Scienza 3, 20126 Milano, Italy}
\affiliation{Istituto Nazionale di Fisica Nucleare, sezione di Milano-Bicocca, Piazza della Scienza 3, 20126 Milano, Italy}
\title{Active Learning of Macromolecular Free-Energy Landscapes}

\begin{abstract}
The slow structural dynamics of macromolecules is often beyond the reach of molecular dynamics (MD) simulations. Enhanced-sampling methods based on biasing forces greatly accelerate the exploration, but require prior knowledge of the slow collective variables (CVs). Here, we develop an active-learning scheme that requires neither biasing forces nor CVs. First, configuration space is explored by Intrinsic Map Dynamics (IMapD), in iterations of many short unbiased MD trajectories: at each iteration, the diffusion map, a principled low-dimensional representation of the configurations sampled so far, is learned from the data and used to decide where to start the next trajectories. Next, a Bayesian analysis of these trajectories infers the free energy and the position-dependent diffusion tensor on the diffusion map. From these, we obtain the equilibrium distribution, by reweighting the configurations generated by IMapD, and a multi-dimensional coarse-grained Langevin dynamics. We show that the statistical error of this scheme does not grow with the height of the free-energy barriers, so that its advantage over plain MD grows exponentially with the barrier height. With about 45 GPU hours, we recover the free-energy landscape and the folding mechanism of a miniproteins obtained on the Anton supercomputer. 
In the human prion protein, the method identifies a near-native metastable state that hosts a known druggable pocket.
\end{abstract}

\maketitle

\section{Introduction}

Characterizing the statistical physics of macromolecules with microscopic models often remains computationally prohibitive: owing to the high dimensionality and the ruggedness of the energy landscapes, thermalization times can exceed by many orders of magnitude the time intervals accessible to molecular dynamics (MD) simulations.

Several enhanced-sampling methods mitigate this problem by introducing biasing forces, often history-dependent, along collective variables (CVs)~\cite{METAD,AMD,You2019PMF,steeredMD,BFA,rMD2}. While highly successful in many applications (a few representative examples are Refs.~\cite{Vendruscolo,Gervasio,Cavalli,PPI-FIT}), these approaches rely on a heuristic choice of the CVs or of the reaction coordinate. For some of them, the equilibrium distribution is formally recovered in an asymptotic limit~\cite{idealMETAD0,idealMETAD1}, or for an ideal choice of the CVs~\cite{AMD,irMD}. In practice, however, the efficiency of these schemes depends strongly on the choice of the CVs, and the systematic errors introduced by the unphysical bias are difficult to estimate.

Alternative strategies avoid biasing forces, and break the rare-event problem into a set of more manageable tasks~\cite{milestoning,TPS1,TPS2,TIS,NoeMSM,FoldingHome,REMD}. In Markov state models (MSMs)~\cite{NoeMSM}, for example, the configuration space is partitioned into discrete states, and the dynamics is encoded in a transition matrix estimated from many short trajectories. Building an MSM, however, requires that the transitions between the states be sampled by many trajectories. For biologically relevant proteins, this task can become challenging, even when resorting to massively distributed computational resources~\cite{FoldingHome}.

Intrinsic Map Dynamics (IMapD)~\cite{IMAPD} is a related data-driven strategy that navigates complex energy landscapes very efficiently. As in MSMs, it uses many short, unbiased MD trajectories to explore the intrinsic manifold of the configurations. Unlike in MSMs, the initial conditions of the trajectories are chosen adaptively, so as to minimize the computational time spent in regions already visited. IMapD requires neither CVs nor a partition of the configuration space, since the boundary of the explored region is identified in a fully data-driven way, in the space of diffusion-map coordinates~\cite{DMAP}. Precisely because the initial conditions are chosen by the algorithm, however, the ensemble generated by IMapD is far from equilibrium, and the problem of recovering from it equilibrium averages and dynamical information has remained open.

In this work, we overcome this limitation by developing a statistical analysis that yields both the thermodynamics and the slow dynamics of a protein from the short MD trajectories generated by the IMapD algorithm.
We formulate our approach in the space of the diffusion coordinates, where the low-dimensional dynamics is described by a free energy and a position-dependent diffusion tensor, and we estimate both by Bayesian inference. Once these two ingredients are known, the equilibrium distribution is recovered by reweighting the configurations generated by IMapD, and the stochastic dynamics in the space of the diffusion coordinates can be simulated directly; the resulting trajectories are mapped back onto the configuration space through the configurations of the data set.

We show that the statistical error of this procedure does not grow with the height of the free-energy barriers, so that its computational gain over plain MD grows exponentially with the barrier height. Unlike MSMs, the method does not require the sampling of transitions between metastable states: it only requires short trajectories, connecting configurations that are kinetically close. Because the method relies on a data-driven dimensional reduction, the projected dynamics loses its Markovian character when too few coordinates are retained. We analyze this and other sources of systematic error, and we devise internal diagnostics to detect them without any reference result.

We validate our approach on systems of increasing complexity, from analytically solvable models to a protein of pharmacological interest.

\section{Theory}

We consider a molecular system with configurations $q\in\mathbb{R}^{3N}$ and potential energy $U(q)$. Since we are interested in describing the dynamics with a time resolution of several ps, we model the time evolution with an overdamped Langevin equation. The probability density $P(q,t)$ then obeys the Fokker--Planck (FP) equation,
\be
\label{FPE} \partial_t P(q,t) \, =\, D_0\, \nabla\cdot\big[\nabla P(q,t) +\beta P(q,t) \nabla U(q)\big],
\ee
where $D_0$ is the diffusion coefficient (here assumed, for notational simplicity, to be the same for all atoms) and $\beta= 1/k_BT$.

The Fokker--Planck dynamics satisfies detailed balance with respect to the Boltzmann distribution, $p_{\rm eq}(q)\propto e^{-\beta U(q)}$:
\be
  \ln\frac{P(q',t\,|\,q)}{P(q,t\,|\,q')} = -\beta\big[U(q')-U(q)\big].\label{eq:detailed}
\ee
This relation holds for any time $t$ and shows that the short-time propagator $P(q',\Delta t\,|\,q)$ carries local information on the equilibrium distribution, irrespective of how the starting points $q$ are distributed.

\subsection{The intrinsic manifold and its parametrization}
The propagator $P(q',t\,|\,q)$ expresses the probability of transition between different points in the $3N$-dimensional configuration space, which is far too large to be sampled or represented exhaustively. However, at the temperature of interest, the configurations with a non-negligible Boltzmann weight do not fill the configuration space: owing to the covalent structure, to steric repulsion and to the strong cooperativity of the interactions, they lie close to a low-dimensional subset of it, which is referred to as the \emph{intrinsic manifold}, $\mathcal{M}$. Fast local fluctuations, such as bond stretching or angle vibrations, take place in the directions orthogonal to this manifold. Conversely, the slow, large-scale conformational changes take place along it. The local dimensionality of the intrinsic manifold has been estimated from equilibrium configurational ensembles to be in the range $\sim 10$--$15$ for proteins of typical size~\cite{laiodimred}.

We introduce $m$ intrinsic coordinates, $\xi(q)=\big(\xi_1(q),\ldots,\xi_m(q)\big)$, smooth functions of the configuration that specify the position of $q$ on the manifold.
These coordinates are not known in advance: the manifold is in general curved, and it cannot be parametrized by any simple combination of the Cartesian coordinates.

The diffusion-map formalism~\cite{DM1,DM2,DM3} provides a numerical prescription to construct the intrinsic coordinates $\xi(q)$ starting from a set of configurations, $\mathbb Q =\{q_1, \ldots, q_n\}$, that belong to $\mathcal{M}$.
As detailed in Sec.~\ref{S-sec:dm} of the Supplementary Information (SI), they are obtained from the eigenvectors $\psi_k$ and the eigenvalues $\mu_k$ of the diffusion kernel $M(q',q)$, an $n\times n$ matrix built from a distance $d(q,q')$ between the configurations of $\mathbb Q$. This distance need not coincide with the metric of the physical diffusion.
With a suitable normalization of the kernel ($\alpha=1$ in the notation of Coifman and Lafon~\cite{DMAP}), the local density of the configurations in $\mathbb Q$ is divided out, so that the diffusion coordinates retain only the geometry of the manifold, independently of how densely the sampling has covered its different regions. The diffusion coordinates are extended to configurations $q\notin \mathbb Q$ by the Nystr\"om formula~\cite{nystrom1930,coifman2006gh},
\be\label{eq:nystrom}
\xi_k(q) = \frac{1}{\mu_k}\sum_{j=1}^{n} M(q,q_j)\,\psi_k(q_j),
\ee
where the normalized kernel $M(q,q_j)$ is evaluated between the new configuration $q$ and the configurations $q_j\in \mathbb Q$.

\subsection{Stochastic dynamics on the intrinsic manifold}
The equilibrium distribution along $\xi$ defines the free energy
\be
e^{-\beta F(\xi)} = \int dq\; e^{-\beta U(q)}\,\delta\big(\xi(q)-\xi\big). \label{eq:Fxi}
\ee

We define the propagator in $\xi$ space as the probability of reaching $\xi'$ after a time $\Delta t$, starting from configurations at equilibrium within the slice $\xi$,
\be
P_\xi(\xi',\Delta t\,|\,\xi)&=&\int dq'\,dq\;\delta\big(\xi(q')-\xi'\big)\nonumber\\
&&\times P(q',\Delta t\,|\,q)\,p_{\rm eq}(q\,|\,\xi),
\label{eq:Jxi}
\ee
where $p_{\rm eq}(q\,|\,\xi)=\delta\big(\xi(q)-\xi\big)\,e^{-\beta U(q)}/e^{-\beta F(\xi)}$ is the
equilibrium distribution conditional on $\xi$. Multiplying by $e^{-\beta F(\xi)}$ and using Eq.~\eqref{eq:detailed} yields
the detailed-balance relation,
\be
\ln\frac{P_\xi(\xi', \dt\,|\,\xi)}{P_\xi(\xi, \dt\,|\,\xi')} = -\beta\big[F(\xi')-F(\xi)\big]. \label{eq:split}
\ee
This relation is exact for any $\Delta t$. It applies to the displacements observed in a set of trajectories if their starting configurations are locally equilibrated within the slices, which holds for non-equilibrium data when the degrees of freedom orthogonal to $\mathcal{M}$ relax rapidly compared with the dynamics along it.

In a data set made of many short trajectories, this condition may be violated. The configurations from which the trajectories are started are selected, or generated by shooting, by the sampling algorithm, and the degrees of freedom orthogonal to $\mathcal{M}$ need a finite time to equilibrate within the slices. During this time the mean displacement of $\xi$ is not that dictated by $F(\xi)$ alone. We account for this ageing of the trajectories with a phenomenological model, in which the displacements observed at a time $s$ after the start of a trajectory (its age) are governed by an effective free energy that relaxes to the equilibrium one,
\be
\beta F_{\rm eff}(\xi,s)=\beta F(\xi)+\phi(\xi)\,e^{-s/\tau_h}, \label{eq:Feff}
\ee
where $\phi(\xi)$ is an unknown function, inferred from the data together with $F(\xi)$, and $\tau_h$ is the relaxation time of the unresolved degrees of freedom. The free energy $F(\xi)$ is thus identified with the limit of large age, in which the memory of the starting configuration is lost, and Eq.~\eqref{eq:split} is assumed to hold at each age with $F$ replaced by $F_{\rm eff}$. We stress that Eq.~\eqref{eq:Feff} is not derived from the microscopic dynamics: it is the simplest form that relaxes to the equilibrium description, with a single relaxation time and a transient that is a function of $\xi$ only. If the starting configurations are locally equilibrated, the data return $\phi\simeq0$ and the standard description is recovered.

If, moreover, these degrees of freedom relax on a time scale shorter than the lag time $\Delta t$, the dynamics of $\xi$ is Markovian at this resolution, and the probability density $p(\xi,t)$ obeys the Smoluchowski equation
\be
\frac{\partial p}{\partial t} = \sum_{a,b=1}^{m}\frac{\partial}{\partial\xi_a}\left[D_{ab}(\xi)\left(\frac{\partial p}{\partial\xi_b}+\beta\,p\,\frac{\partial F(\xi)}{\partial\xi_b}\right)\right], \label{eq:smol}
\ee
with the free energy $F(\xi)$ of Eq.~\eqref{eq:Fxi} and a position-dependent diffusion tensor $D_{ab}(\xi)$. Its stationary solution is the equilibrium distribution $e^{-\beta F(\xi)}$, for any positive-definite $D_{ab}(\xi)$. The form of the diffusion tensor follows from the microscopic dynamics. In a short time $dt$, each configurational coordinate $q_i$ receives a random displacement of variance $2D_0\,dt$, independent of the others. To first order, the coordinate $\xi_a(q)$ is displaced by the sum of these random terms weighted by the derivatives $J_{ai}\equiv\partial\xi_a/\partial q_i$, so that the covariance of the random displacements of $\xi_a$ and $\xi_b$ is $2D_0\sum_{i=1}^{3N} J_{ai}J_{bi}\,dt$. This quantity depends on the full configuration $q$. Since the configurations within a slice are visited according to their local equilibrium distribution, the dynamics of $\xi$ is governed by its average over the slice~\cite{legoll2010},
\be
D_{ab}(\xi) = D_0\,\Big\langle \sum_{i=1}^{3N} J_{ai}\,J_{bi}\Big\rangle_\xi, \label{eq:Dxi}
\ee
where $\langle\cdot\rangle_\xi$ denotes the average with $p_{\rm eq}(q\,|\,\xi)$. The diffusion tensor thus depends on $\xi$ even if $D_0$ is a constant, because the derivatives $J_{ai}$ vary along the manifold. Written in the Fokker--Planck form, $\partial_t p=-\sum_a\partial_{\xi_a}(\mu_a\,p)+\sum_{a,b}\partial_{\xi_a}\partial_{\xi_b}(D_{ab}\,p)$, Eq.~\eqref{eq:smol} identifies the drift $\mu_a(\xi)$, which contains, in addition to the projected force, a geometric term generated by the dependence of $D$ on $\xi$:
\be
\mu_a(\xi) =
\sum_{b=1}^{m}\left[\frac{\partial D_{ab}(\xi)}{\partial\xi_b} - \beta D_{ab}(\xi)\,\frac{\partial F(\xi)}{\partial\xi_b}\right].
\label{eq:driftxi}
\ee
Equivalently, the dynamics of $\xi$ obeys an overdamped Langevin equation with drift $\mu_a(\xi)$ and diffusion tensor $D_{ab}(\xi)$. In the It\^o discretization with time step $h$, it reads
\be
\xi_a(t+h) &=& \xi_a(t) + h\,\mu_a\big(\xi(t)\big) \nonumber\\
&&+ \sqrt{2h}\sum_{b=1}^{m}\Lambda_{ab}\big(\xi(t)\big)\,\eta_b(t), \label{eq:EM}
\ee
where $\Lambda$ is a square root of the diffusion tensor, $\sum_c\Lambda_{ac}\Lambda_{bc}=D_{ab}$, and $\eta_b(t)$ are independent standard normal variables. In this convention, the drift must contain the term $\nabla\cdot D$ for the Boltzmann distribution $e^{-\beta F(\xi)}$ to be the stationary solution~\cite{lau2007}.

Setting $h=\Delta t$ in Eq.~\eqref{eq:EM}, the short-time propagator is, to leading order in $\Delta t$,
\be
P_\xi(\xi^+,\Delta t\,|\,\xi) &=& \frac{e^{-Q(\xi^+,\xi)/4\Delta t}}{\big[(4\pi\Delta t)^m\det D(\xi)\big]^{1/2}}, \label{eq:gauss}\\
Q(\xi^+,\xi) &=& \sum_{a,b=1}^{m}\big[\xi_a^+-\xi_a-\Delta t\,\mu_a(\xi)\big]\,\big[D^{-1}(\xi)\big]_{ab}\nonumber\\
&&\times\big[\xi_b^+-\xi_b-\Delta t\,\mu_b(\xi)\big], \nonumber
\ee
i.e., a Gaussian distribution with mean $\xi_a+\Delta t\,\mu_a(\xi)$ and covariance $2\Delta t\,D_{ab}(\xi)$.

It is important to distinguish the conditions required by Eq.~\eqref{eq:gauss} from those required by Eqs.~\eqref{eq:smol} and \eqref{eq:EM}. The Gaussian form of a single displacement does not rely on the Markovianity of the projected dynamics. Since the microscopic dynamics is Markovian, the displacement of $\xi(q)$ in a short time, conditional on the full starting configuration $q$, is Gaussian, with a drift and a covariance that depend on $q$. The displacement conditional on $\xi$ alone is the mixture of these Gaussians over the configurations of the slice: to leading order in $\Delta t$ it is Gaussian, with the slice averages of the drift and of the covariance. If the starting configurations are locally equilibrated, these averages are $\mu_a(\xi)$ of Eq.~\eqref{eq:driftxi} and $2\Delta t\,D_{ab}(\xi)$ of Eq.~\eqref{eq:Dxi}. Hence, Eq.~\eqref{eq:gauss} holds for each pair of frames under local equilibration alone, and this is the only condition used to infer $F(\xi)$. The Markovianity of $\xi$ is the stronger requirement that the unresolved degrees of freedom re-equilibrate within the slices after each displacement, i.e., faster than $\xi$ evolves. It is needed to treat consecutive pairs as statistically independent, which affects the width of the posterior distribution but not its maximum, and to use Eq.~\eqref{eq:EM} as a generator of the dynamics.

In the phenomenological model of ageing, Eq.~\eqref{eq:Feff}, the propagator of a frame of age $s$ retains the Gaussian form~\eqref{eq:gauss} and the same diffusion tensor, while its drift is generated by the effective free energy:
\be
P_\xi(\xi^+,\Delta t\,|\,\xi,s) &=& \frac{e^{-Q_s(\xi^+,\xi)/4\Delta t}}{\big[(4\pi\Delta t)^m\det D(\xi)\big]^{1/2}}, \label{eq:gauss_age}\\
\mu_a(\xi,s) &=& \mu_a(\xi)-e^{-s/\tau_h}\sum_{b=1}^{m}D_{ab}(\xi)\,\frac{\partial\phi(\xi)}{\partial\xi_b}, \nonumber
\ee
where $Q_s$ is the quadratic form of Eq.~\eqref{eq:gauss} with $\mu_a(\xi)$ replaced by $\mu_a(\xi,s)$, and we have assumed that the age changes little over a lag, $\Delta t\ll\tau_h$. The mean displacement of a young frame is thus shifted by $-\Delta t\,e^{-s/\tau_h}D\nabla\phi$ with respect to that of a locally equilibrated one, the covariance is unchanged, and Eq.~\eqref{eq:gauss} is recovered for $s\gg\tau_h$. It is this propagator that enters the likelihood of the inference described below.

The time interval $\Delta t$ in Eq.~\eqref{eq:gauss} defines the temporal resolution of the stochastic theory.
The spatial resolution $\sigma$ is bounded from below by the Einstein relation,
\be
\sigma^2 \gtrsim 2\,{\rm Tr}\,D\,\Delta t.
\ee

The diffusion tensor $D(\xi)$ absorbs the motions that are not resolved at the model's resolution, e.g., the confinement within a well of size $\ll \sigma$. In the language of the renormalization group, $D(\xi)$ is a running coupling of the coarse theory, i.e., it varies with the resolution scale $\Delta t$. In contrast, equilibrium properties such as the free energy $F(\xi)$ do not depend on $\Delta t$. A renormalization of the diffusion coefficient induced by integrating out the dynamics faster than the resolution was derived in Ref.~\cite{faccioli2010}, in the context of Langevin simulations with large time steps. 


The diffusion tensor $D(\xi)$ can be obtained from plain MD, by averaging over the displacements along $\mathcal{M}$ in a time $\Delta t$, starting from configurations in the slice $\xi$.
In principle, the free energy $F(\xi)$ can also be obtained from long (ergodic) MD trajectories, directly from Eq.~\eqref{eq:Fxi}. For macromolecular systems, however, sampling the Boltzmann distribution by plain MD is often unfeasible, and more efficient schemes have to be employed.

\subsection{Calculation of $F(\xi)$ and $D(\xi)$}
To overcome the limitations of plain MD simulations, we develop a multi-step procedure that yields the free energy  and an effective Langevin dynamics,  both defined directly on the intrinsic manifold. First, we use the IMapD algorithm to rapidly explore the energy landscape, generating a set of configurations $\mathbb Q\subset \mathcal{M}$ that is not distributed according to the Boltzmann distribution. Second, we use diffusion-map theory to select a set of slow coordinates on the intrinsic manifold, by a geometry-based or a dynamics-based criterion, and we compute $\xi(q)$ for each $q\in \mathbb Q$.
Third, we perform a Bayesian analysis of the short, unbiased MD trajectories generated by IMapD to infer the free energy $F(\xi)$ and the diffusion tensor $D(\xi)$. In the following, we describe each step in turn.

\begin{enumerate}
\item {\bf Navigating a Rugged Energy Landscape with IMapD.}
The IMapD scheme~\cite{IMAPD} (see also Sec.~\ref{S-sec:imapd} of the SI) employs several short plain MD simulations to locally navigate the energy landscape, starting from some initial seed. The configurations generated by MD are then projected onto the space of the relevant diffusion coordinates~\cite{DM1}, to identify the boundary of the explored portion of the intrinsic manifold, as illustrated in Fig.~\ref{fig:imapd}(a).

In an IMapD \emph{exploration campaign}, illustrated in the upper panel of Fig.~\ref{fig:imapd}(b), the seeds of the MD runs are generated by extrapolating (\emph{shooting}) outside the boundary of the visited region. The shooting direction may be obtained from a local principal component analysis (PCA) of the configurations near the boundary of the explored region, i.e., along the directions of largest structural variability. With respect to the original protocol, we restrict this analysis to the structured part of the chain: otherwise, the leading principal components would be dominated by the large thermal fluctuations of the disordered regions, such as the terminal tails, and the shooting would displace these regions instead of advancing the boundary along the conformational change of interest. The so-called \emph{Polar Star} shooting introduced in Ref.~\cite{gTPS1} ensures that the new seed configurations belong to the intrinsic manifold (see Sec.~\ref{S-sec:imapd} of the SI for further details).
Once the new MD runs are terminated, the boundary of the explored region is updated and the process is iterated.

\begin{figure*}[t]
\centering
\begin{minipage}[c]{0.45\textwidth}
\includegraphics[width=\linewidth]{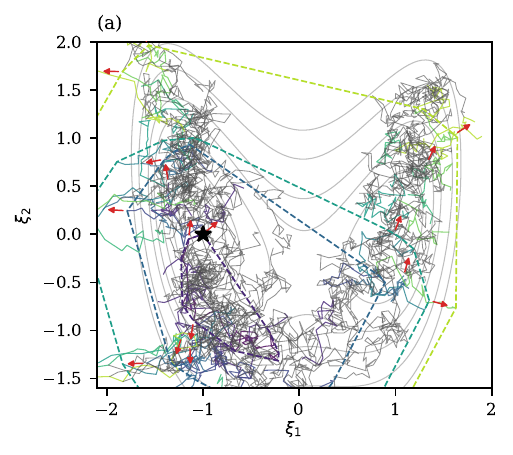}
\end{minipage}\hfill
\begin{minipage}[c]{0.5\textwidth}
{\small (b)}\\[2pt]
\includegraphics[width=\linewidth]{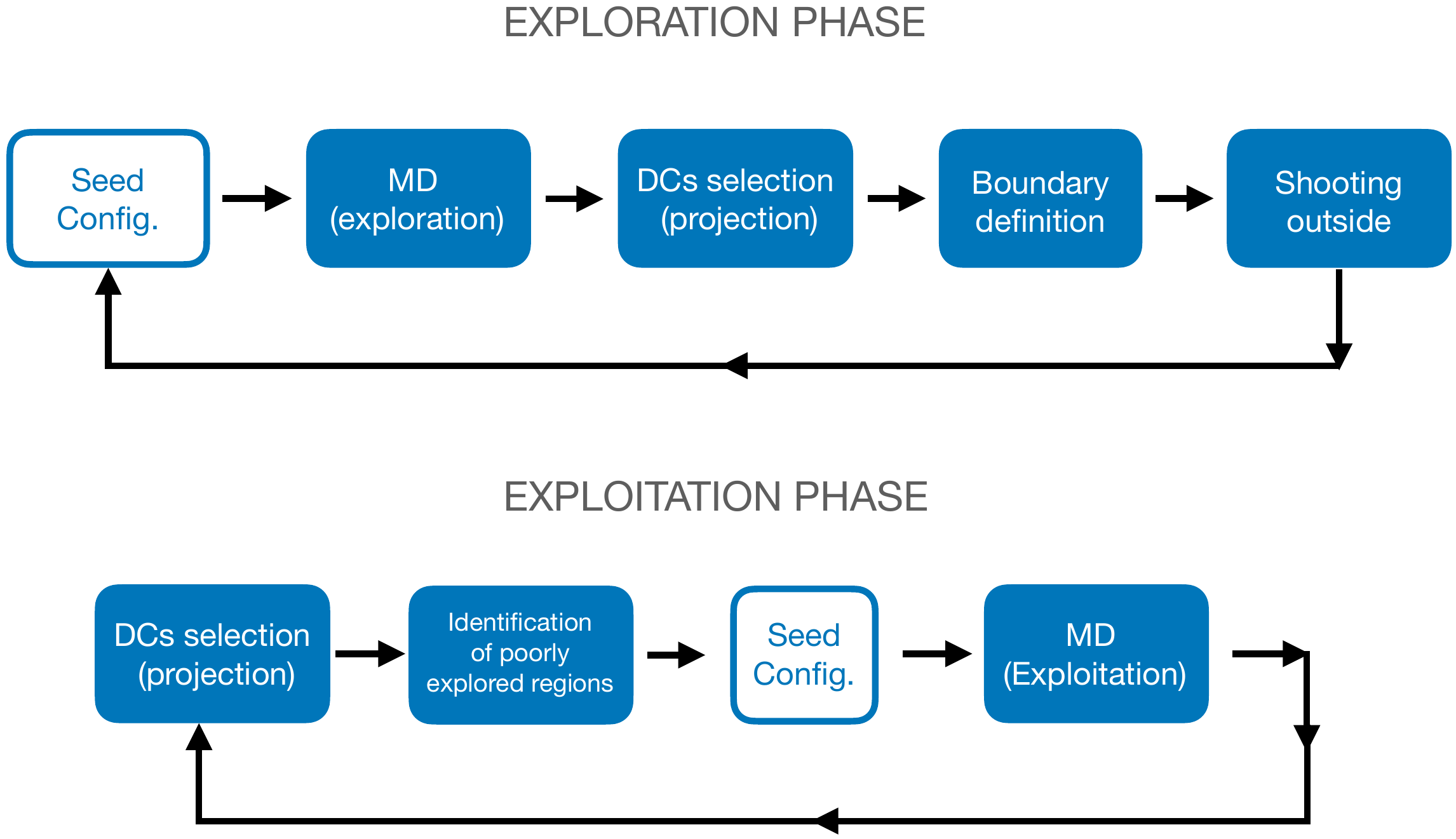}
\end{minipage}
\caption{Intrinsic Map Dynamics. (a) IMapD sampling of a two-dimensional model (gray contours: $\beta U$). Starting from a configuration in basin $A$ (star), short trajectories (colors: exploration iterations) are shot beyond the boundary of the explored region (red arrows; dashed lines: boundary after iterations 1, 3, 5, and 8), and the explored region is then covered uniformly by exploitation trajectories (gray). (b) Logic of the two phases. Exploration: MD trajectories are started from the seed configurations, the frames are projected onto the selected diffusion coordinates, the boundary of the explored region is identified, and new seeds are generated by shooting outside it. Exploitation: MD trajectories are started from seeds chosen in the poorly explored parts of the visited region, identified in the same projection.}
\label{fig:imapd}
\end{figure*}

In the original work, IMapD was used only for exploration. Here, we also introduce IMapD \emph{exploitation runs}, illustrated in the lower panel of Fig.~\ref{fig:imapd}(b). In these runs, the seeds of the short MD trajectories are chosen among the configurations generated previously, inside the boundary of the explored region. The space of the diffusion coordinates is divided into a grid of cells, and the new seeds are assigned to the least populated occupied cells, so that the density of frames becomes as uniform as possible over the explored region (see Sec.~\ref{S-sec:imapd} of the SI).

At convergence, all the exploration trajectories rapidly return within the boundary of the explored region, while the exploitation runs do not appreciably alter the density distribution. Exploration and exploitation runs may be performed in series or alternated, according to deterministic or stochastic criteria. This procedure is illustrated in Fig.~\ref{fig:imapd} for a two-dimensional model, together with the logic of the exploration and exploitation phases.

Clearly, the configurations generated by IMapD are not sampled from the Gibbs distribution. However, since all runs are performed with plain MD, local properties of the sampled trajectories are not affected. In particular, the transition between two consecutive saved frames, $x$ and $y$, of the same trajectory is an unbiased sample of the microscopic propagator $P(y,\Delta t|x)$, irrespective of how the seed of that trajectory was chosen: the non-equilibrium initialization affects only the distribution of the starting points, not the conditional statistics of the transitions.

\item {\bf Selection of the slow coordinates on the intrinsic manifold.}
\label{sec:vamp}

The coarse-grained description of the previous section rests on two conditions on the degrees of freedom not resolved by the coordinates $\xi$: they must be locally equilibrated within the slices, which is required for the free energy, and they must relax within the lag time $\Delta t$, which makes the projected dynamics Markovian and is required for the Langevin dynamics. Both conditions hold if the coordinates $\xi$ resolve all the degrees of freedom that relax on time scales longer than $\Delta t$. This is ensured if they parametrize the whole intrinsic manifold, whose dimension, however, is typically larger than $10$ for molecular systems.

 With so many coordinates, the reconstruction of the free energy would suffer from the curse of dimensionality. To make the approach practical, the projection must retain as few coordinates as possible, while ensuring that these are the slowest ones, i.e., those along which the relaxation to equilibrium takes longest and which therefore control the dynamics on long time scales.

To this end, we adopt the variational approach for Markov processes (VAMP)~\cite{Wu2020VAMP}, a generalization of time-lagged independent component analysis~\cite{Molgedey1994,PerezHernandez2013} (see also Sec.~\ref{S-sec:dm} of the SI). VAMP is applied to the $P\sim 20$ leading diffusion coordinates, $\boldsymbol\chi(q)=(\psi_1(q),\ldots,\psi_P(q))$, used as a basis of functions on the intrinsic manifold.

The new coordinates are the $m$ linear combinations of the diffusion coordinates that decorrelate most slowly, ordered by their implied time scales. Since the instantaneous and time-lagged statistics are estimated separately, VAMP does not require the initial configurations to be drawn from the stationary distribution, and therefore applies to the non-equilibrium ensembles generated by IMapD. The geometry thus defines the space of candidate coordinates, and the VAMP criterion selects the slow combinations within it. The number $m$ is a compromise. Increasing $m$ improves the Markovianity of the projected dynamics, but lowers the resolution of the free energy: with a given amount of data, the number of basis functions that can be determined is limited, so that their width, i.e., the scale below which the features of $F(\xi)$ are not resolved, grows with $m$. The singular values and the implied time scales at several lags indicate how many slow components the data resolve, and the choice is validated by comparing the results obtained with consecutive values of $m$ (see Secs.~\ref{S-sec:protocol} and \ref{S-si:dimensionality} of the SI).

Even with this choice, a drastic projection may lead to a loss of Markovianity, and dynamics that is slow but unresolved by the selected combinations may be hidden in the discarded degrees of freedom. The VAMP selection, however, keeps these errors to a minimum: within the space spanned by the basis, the leading singular functions provide the best linear approximation of the slowest components of the dynamics, in the sense of the VAMP variational principle~\cite{Wu2020VAMP}. At the same time, the projection retains its data-driven nature, since no collective variable is chosen a priori. The residual effect of the reduction is assessed with the lag diagnostics (see Sec.~\ref{S-sec:diagnostics} of the SI). A direct comparison between the free energy computed at different lag times provides an estimate of the associated systematic error.

\paragraph{Whitening of the coordinates.}
The diffusion coordinates are defined up to their units, which are arbitrary, and the typical displacement over $\Delta t$ can be much larger along some coordinates than along others. The Bayesian inference procedure defined below, however, is based on Gaussian functions that have the same width in all directions [cf. Eq.~\eqref{eq:Fbasis}]: along a direction in which the motion is slow, a Gaussian function spans a large fraction of the relevant features of the free energy, which is then resolved too coarsely. Before the inference, we therefore whiten the coordinates, i.e., we apply the linear transformation
\be
\xi'_a &=& \sum_{b=1}^{m}(L^{-1})_{ab}\,(\xi_b-\xi_{0,b}),\\ \bar D_{ab} &\equiv& \frac{\langle\Delta\xi_a\,\Delta\xi_b\rangle}{2\Delta t} = \sum_{c=1}^{m}L_{ac}\,L_{bc}, \label{eq:whiten}
\ee
where the average runs over all the pairs, $L$ is the Cholesky factor of the average diffusion tensor $\bar D$, and $\xi_0$ is a reference point, e.g., the median of the data. In the new coordinates, the average diffusion tensor is the identity: the displacements over $\Delta t$ have the same typical size in all directions and are uncorrelated, i.e., each direction is measured in its own natural unit of motion. The name is borrowed from signal processing, where the same transformation maps correlated noise onto white noise; here, the whitened quantity is the random part of the displacements. Since the transformation is linear, its Jacobian is constant: the free energy changes only by an additive constant, the diffusion tensor transforms as $D'=L^{-1}DL^{-T}$, and the populations of any region are unchanged. Whitening removes only the average anisotropy, while the local variations of $D(\xi)$ are accounted for by the position-dependent diffusion tensor.

\item {\bf Bayesian inference of the free energy on the intrinsic manifold.}
The propagator $P_\xi(\xi^+,\Delta t\,|\,\xi)$ encodes the information about the dynamics and the equilibrium distribution in the projected space. We now describe a Bayesian procedure to infer the free energy $F(\xi)$ and the diffusion tensor $D(\xi)$ from the short MD trajectories generated by IMapD.

Each pair of frames $(\xi_p,\xi_p^+)$, separated by $\Delta t$ along the same trajectory, is an unbiased sample of the short-time propagator $P_\xi(\cdot\,|\,\xi_p)$, whatever the way in which the trajectory was initialized. The free energy and the diffusion tensor can therefore be inferred from the log-likelihood of the observed displacements, $\ln\mathcal L=\sum_p\ln P_\xi(\xi_p^+|\xi_p)$. The inference consists of the following steps.

\paragraph{a) Harvesting the frame pairs.}
From every trajectory, projected onto the diffusion coordinates (whitened as described above), we take the pairs of frames separated by the lag $\Delta t$, i.e., a multiple of the saving interval, and we keep only non-overlapping pairs: the end point of a pair is the starting point of the next one, but no frame interval is shared. For each pair $p=1,\dots,N_{\rm p}$ we record the starting point $\xi_p$, the displacement $r_{p,a}=\xi^+_{p,a}-\xi_{p,a}$, with $a=1,\dots,m$, and the age $s_p$ of the starting point, i.e., the time elapsed since the start of its trajectory. All pairs are used, irrespective of the stage of the exploration/exploitation in which they were generated: the distribution of the starting points is out of equilibrium, but it does not enter the likelihood, which is conditional on $\xi_p$ and $s_p$.

\paragraph{b) Ansatz for the free energy and for its transient.}
We represent the free energy as a linear combination of smooth basis functions,
\be
\beta F(\xi) &=& \sum_{k=1}^{K} c_k\, b_k(\xi), \label{eq:Fbasis}\\
b_k(\xi) &=& \exp\Big(-\frac{|\xi-\xi^{(k)}|^2}{2s^2}\Big), \nonumber
\ee
i.e., Gaussian functions of width $s$ centered on the nodes $\xi^{(k)}$ of a regular grid with spacing $s$. Only the nodes in the region visited by the data are retained. To identify this region, we divide the diffusion-coordinate space into (hyper-)cubic cells of side $2s$, and we mark as occupied every cell that contains at least one frame. Empty cells enclosed by occupied ones, i.e., holes inside the visited region, are also marked as occupied, so that the free energy is represented without gaps across them (see Fig.~\ref{S-fig:bayes}(a)--(c) of the SI). The basis consists of the Gaussians centered on the nodes that fall in occupied cells. The width $s$ sets the resolution of the reconstructed free energy: it must be small compared with the scale on which $F(\xi)$ varies, and large compared with the spacing between the starting points of the pairs, so that every basis function is constrained by data. If the resulting number of functions exceeds a maximum $K_{\max}$, the spacing $s$ is increased until $K\le K_{\max}$. The gradient of the free energy is also linear in the coefficients,
\be
\beta\,\frac{\partial F(\xi)}{\partial\xi_a}&=&\sum_{k=1}^{K}G_{ak}(\xi)\,c_k,\nonumber\\
 G_{ak}(\xi)&\equiv&\frac{\partial b_k(\xi)}{\partial\xi_a}, \label{eq:Gak}
\ee
where $a=1,\dots,m$ runs over the components of the embedded space, while $c=(c_1,\dots,c_K)$ is the vector of the unknown coefficients. At the starting point of pair $p$ we write $G_{p,ak}=G_{ak}(\xi_p)$. The transient part of the effective free energy~\eqref{eq:Feff}, which accounts for the incomplete local equilibration of the young frames, is expanded on the same basis,
\be
\phi(\xi)=\sum_{k=1}^{K}c'_k\,b_k(\xi), \label{eq:phibasis}
\ee
so that the unknowns of the inference are the $2K$ coefficients $\hat c=(c,c')$, and the gradient of $\beta F_{\rm eff}$ at the starting point of pair $p$ is $\sum_kG_{p,ak}\,(c_k+g_p\,c'_k)$, with
\be
g_p=e^{-s_p/\tau_h}. \label{eq:gp}
\ee
  Panels (d) and (e) of Fig.~\ref{S-fig:bayes} of the SI  illustrate how the resulting free energy emerges from the optimal linear combination of the Gaussian terms.

\paragraph{c) Estimating the diffusion tensor.}
Before inferring the free energy, the diffusion tensor is estimated from the local second moments of the displacements, which, according to Eq.~\eqref{eq:gauss}, satisfy
\be
\langle r_a\,r_b\rangle_\xi=2\Delta t\,D_{ab}(\xi)+O(\Delta t^2).\label{diffT}
\ee
Each component is expanded on the same basis, $D_{ab}(\xi)=\sum_k d^{ab}_k\,b_k(\xi)$, and the coefficients are obtained by a ridge regression of the observed second moments,
\be
d^{ab} &=& \big(B^{\mathsf T}B+\lambda\,\mathbb I\big)^{-1}B^{\mathsf T}y^{ab}, \label{eq:Dfit}\\
y^{ab}_p &=& \frac{r_{p,a}\,r_{p,b}}{2\Delta t}, \nonumber
\ee
where $B_{pk}=b_k(\xi_p)$ and $\lambda=10^{-3}N_{\rm p}/K$. Equation~\eqref{eq:Dfit} is the most
probable fit if the residuals $y^{ab}_p-\sum_kB_{pk}d^{ab}_k$ are treated as Gaussian with a common
variance $\sigma^2$, and the coefficients $d^{ab}_k$ are given independent Gaussian priors with zero
mean and variance $\sigma^2/\lambda$. The regularization leaves essentially unaffected the
combinations of basis functions that are well constrained by the pairs, and damps those that the
data do not determine, which would otherwise be fitted to noise because neighboring Gaussians overlap.
At order $\Delta t^2$ the second moments contain a contribution of the drift,
$\langle r_a\,r_b\rangle_\xi=2\Delta t\,D_{ab}+\Delta t^2\mu_a\mu_b+\ldots$.
At the lag used for the inference in this work, this contribution amounts to less than $1\%$ of the second moment on average and is therefore dropped.
Since the components of $D$ are fitted independently, the fitted tensor is symmetric but not
guaranteed to be positive definite: where the pairs are few, the noise can make one of its
eigenvalues small or even negative, and the Gaussian~\eqref{eq:gauss}, which requires $D^{-1}$,
would then be ill defined.
At the starting point of every pair we therefore diagonalize $D(\xi_p)$ and replace each
eigenvalue smaller than $5\%$ of the median eigenvalue, computed over all the pairs, by this
threshold.
The fraction of pairs at which the threshold had to be applied is a diagnostic of the quality of
the fit: a large fraction signals too few pairs or redundant coordinates, across which there is
almost no diffusion (see Sec.~\ref{S-sec:diagnostics} of the SI).
The divergence of the tensor, which enters the drift~\eqref{eq:driftxi}, follows analytically from the same expansion, $\partial D_{ab}/\partial\xi_b=\sum_kd^{ab}_k\,G_{bk}(\xi)$. In the following steps, $D$ is held fixed: hence, the posterior on the coefficients $c$ that define $F(\xi)$ is conditional on the estimated diffusion tensor. We adopt the notation $D_{p,ab}=D_{ab}(\xi_p)$.

\paragraph{d) Likelihood of the displacements.}
With $D$ fixed, and for a given relaxation time $\tau_h$, the drift $\mu_a(\xi_p,s_p)$ of Eq.~\eqref{eq:gauss_age} at the starting point of each pair is a linear function of $\hat c$, and, according to that equation, each displacement is drawn from a Gaussian distribution,
\be
r_{p,a} &\sim& \mathcal N\big[\Delta t\,\mu_{p,a},\;(\Sigma_p)_{ab}\big], \nonumber\\
\mu_{p,a} &=& \sum_{b=1}^{m}\Big[\frac{\partial D_{ab}}{\partial\xi_b}\Big|_{\xi_p}-D_{p,ab}\sum_{k=1}^{K}G_{p,bk}\,\big(c_k+g_p\,c'_k\big)\Big], \label{eq:rp}\nonumber\\
(\Sigma_p)_{ab} &=& 2\Delta t\,D_{p,ab}.\\ \nonumber
\ee
Only the second term of the drift depends on the unknowns. For old frames, $s_p\gg\tau_h$, it reduces to the thermodynamic force of the equilibrium free energy, while for young frames it also contains the transient force generated by $\phi$. It is therefore convenient to define the displacement corrected for the geometric drift,
\be
e_{p,a}=r_{p,a}-\Delta t\sum_{b=1}^{m}\frac{\partial D_{ab}(\xi)}{\partial\xi_b}\Big|_{\xi_p}, \label{eq:ep}
\ee
which must be explained by the force $-D\,\beta\nabla F_{\rm eff}$ alone.
Because the dynamics in $\xi$ is assumed to be Markovian at resolution $\Delta t$, the probability of observing a trajectory factorizes into the probability of its first frame, which is set by the IMapD protocol and does not depend on the unknowns, times the product of the propagators of its consecutive pairs. Therefore, up to an irrelevant normalization factor that does not depend on $\hat c$, the likelihood of the data is the product of the Gaussian propagators of all the pairs, $\mathcal L(\hat c)=\prod_{p}P_\xi(\xi^+_p,\Delta t\,|\,\xi_p,s_p)$. In Secs.~\ref{S-sec:likelihood} and \ref{S-sec:ageing} of the SI, we show explicitly that the log-likelihood is a quadratic function of the coefficients,
\be
\ln\mathcal L(\hat c) = \sum_{\kappa=1}^{2K}\hat h_\kappa\,\hat c_\kappa - \frac12\sum_{\kappa,\lambda=1}^{2K}\hat c_\kappa\,(\hat A_{\mathcal L})_{\kappa\lambda}\,\hat c_\lambda, \label{eq:loglikq}
\ee
where the matrix and the vector have the block structure
\be
\hat A_{\mathcal L}=\left(\begin{array}{cc}A^{(0)}&A^{(1)}\\ A^{(1)}&A^{(2)}\end{array}\right),\qquad
\hat h=\left(\begin{array}{c}h^{(0)}\\ h^{(1)}\end{array}\right), \label{eq:Ahat}
\ee
with
\be
A^{(n)}_{kl} &=& \frac{\Delta t}{2}\sum_{p=1}^{N_{\rm p}}g_p^{\,n}\sum_{a,b=1}^{m}G_{p,ak}\,D_{p,ab}\,G_{p,bl}, \nonumber\\
h^{(n)}_k &=& -\frac12\sum_{p=1}^{N_{\rm p}}g_p^{\,n}\sum_{a=1}^{m}G_{p,ak}\,e_{p,a}. \label{eq:Ab}
\ee
The upper blocks, $A^{(0)}$ and $h^{(0)}$, to which all pairs contribute equally, are those of an inference without ageing; the other blocks weight each pair by powers of $g_p$, so that only the young frames determine the transient $\phi$, and their systematic displacements are not attributed to the equilibrium free energy.
Equation~\eqref{eq:loglikq} is the log-likelihood of a weighted least-squares fit of the drift, in which the residual of each pair, i.e., the difference between the observed displacement and the one predicted by the drift, is weighted by the inverse of its covariance. The vector $\hat h$ collects the observed displacements, projected onto the gradients of the basis functions: it carries the drift, i.e., the antisymmetric part of Eq.~\eqref{eq:split}. The matrix $\hat A_{\mathcal L}$ measures how strongly the pairs constrain each direction in the space of the gradients: since $D_p$ is positive definite, $\hat A_{\mathcal L}$ is positive semidefinite, and the log-likelihood is a concave quadratic function of $\hat c$. Both $\hat A_{\mathcal L}$ and $\hat h$ are accumulated in a single pass over the pairs.

\paragraph{$\cdot$ Prior and posterior.}
We assign all the coefficients a Gaussian prior, $p(\hat c)\propto\exp\big(-\sum_\kappa\hat c_\kappa^2/2\sigma_{\rm pr}^2\big)$, with a width $\sigma_{\rm pr}$ large enough not to constrain the free energy where data are present (we use $\sigma_{\rm pr}=10$). Since the log-likelihood is quadratic, the posterior distribution is exactly Gaussian,
\be
&& p(\hat c\,|\,{\rm data}) \propto
\exp\!\Big(\sum_{\kappa}\hat h_\kappa\,\hat c_\kappa-\frac12\sum_{\kappa,\lambda}\hat c_\kappa\,\hat A_{\kappa\lambda}\,\hat c_\lambda\Big), \nonumber\\
&&  \hat A_{\kappa\lambda} = (\hat A_{\mathcal L})_{\kappa\lambda}+\sigma_{\rm pr}^{-2}\,\delta_{\kappa\lambda}, \label{eq:post}
\ee
with mean $\hat c^\star=\hat A^{-1}\hat h$ and covariance $\hat A^{-1}$. The prior makes $\hat A$ strictly positive definite, so that the posterior is proper even for directions that the data do not constrain.

\paragraph{e) Most probable free energy and its uncertainty.}
The most probable coefficients, which are also the posterior mean, are obtained by solving the $2K\times 2K$ linear system
\be
\sum_{\lambda=1}^{2K}\hat A_{\kappa\lambda}\,\hat c^\star_\lambda=\hat h_\kappa, \qquad \kappa=1,\dots,2K, \label{eq:linsys}
\ee
without any iterative optimization. Their uncertainty follows from exact samples of the posterior,
\be
\hat c^{(s)}_\kappa=\hat c^\star_\kappa+\sum_{\lambda=1}^{2K}(L_A)_{\kappa\lambda}\,z^{(s)}_\lambda, \label{eq:samples}
\ee
where $L_A$ is the Cholesky factor of $\hat A^{-1}$, i.e., the lower-triangular matrix with $L_AL_A^{\mathsf T}=\hat A^{-1}$, and $z^{(s)}_\lambda$ are independent standard normal variables. The equilibrium free energy is given by the first $K$ coefficients alone, i.e., by the limit of large age of Eq.~\eqref{eq:Feff}: $\beta F(\xi)=\sum_kc^\star_k\,b_k(\xi)$, and each sample defines a free-energy surface, $\beta F^{(s)}(\xi)=\sum_kc^{(s)}_k\,b_k(\xi)$, whose spread includes the uncertainty on the transient. The posterior distribution of any derived quantity, e.g., a population or a free-energy profile along another observable, is obtained by evaluating it on the samples.

\paragraph{$\cdot$ Relaxation time.}
The relaxation time $\tau_h$ is the only parameter on which the model depends nonlinearly. The inference is repeated for a few values of $\tau_h$, and we retain the one that maximizes the posterior probability at its maximum, $\frac12\,\hat h^{\mathsf T}\hat A^{-1}\hat h$ (Sec.~\ref{S-sec:ageing} of the SI). Since the transient doubles the number of coefficients, the posterior probability increases even in the absence of ageing. The gain with respect to an inference without the transient is therefore compared with the one obtained after permuting the ages at random among the pairs, which destroys any dependence on the age and leaves everything else unchanged. If the two gains are comparable, no ageing is detected, and the inference without the transient, in which the unknowns are the $K$ coefficients $c$ and only the blocks $A^{(0)}$ and $h^{(0)}$ are retained, can be used instead.
\end{enumerate}

Once the free energy $F(\xi)$ has been inferred, each configuration $q_i$ of the data set $\mathbb Q$ is assigned a reweighting factor to restore the equilibrium (Gibbs) distribution on the manifold:
\be
w_i \propto a(s_i)\,\frac{e^{-\beta F(\xi_i)}}{\rho_a(\xi_i)}, \label{eq:wxi}
\ee
where $\xi_i=\xi(q_i)$ and $s_i$ is the age of the frame. The factor
\be
a(s)=1-e^{-s/\tau_h} \label{eq:age_factor}
\ee
suppresses the young frames, which according to the model of Eq.~\eqref{eq:Feff} are not yet equilibrated within their slice. The model of ageing prescribes how the drift of $\xi$ depends on the age, not how the configurations are distributed within a slice at a given age: the form of $a(s)$ is therefore a practical choice, which reduces the contribution of each frame in proportion to the transient that it still carries, and not a consequence of the model. The denominator $\rho_a(\xi)$ is the density along $\xi$ of the sampled configurations, each counted with its factor $a(s_i)$; it removes the non-equilibrium distribution of the IMapD sampling. We estimate the density of the frames from the distance $r_k(\xi_i)$ to the $k$-th nearest neighbor, $\rho(\xi_i)\propto r_k(\xi_i)^{-m}$ (we use $k=30$), and we set $\rho_a(\xi_i)=\rho(\xi_i)\,\bar a_i$, where $\bar a_i$ is the mean of $a$ over the same $k$ neighbors. If no ageing is detected, $a=1$ and $\rho_a=\rho$. Frames whose coordinates fall outside the region covered by the starting points of the pairs, where $F$ is not constrained by the data, are excluded. For example, in the applications presented in this work, a frame is excluded if the distance to its 10th nearest starting point exceeds the 99th percentile of the same distance among the starting points themselves.

In principle, the non-uniform density of the IMapD sampling is fully accounted for: the Coifman--Lafon normalization removes it from the diffusion coordinates, and the factor $1/\rho_a(\xi_i)$ removes it from the weights~\eqref{eq:wxi}. With a finite data set, however, both corrections are most accurate when the underlying density is as uniform as possible, while IMapD accumulates many trajectories near the structure from which the sampling was started. To minimize the resulting bias, before the final analysis we discard part of the trajectories, retaining a subset whose starting points are distributed as uniformly as possible in the diffusion coordinates (Sec.~\ref{S-sec:protocol} of the SI).

To see how the  weights  in Eq. \eqref{eq:wxi} yield equilibrium observables, we write the Gibbs distribution as the product of the equilibrium distribution of the coordinates and of the conditional distribution within a slice, $p_{\rm eq}(q)=P_{\rm eq}\big(\xi(q)\big)\,p_{\rm eq}\big(q\,|\,\xi(q)\big)$, with $P_{\rm eq}(\xi)\propto e^{-\beta F(\xi)}$. The equilibrium average of an observable $O(q)$ then reads
\be
\langle O\rangle=\int d\xi\;P_{\rm eq}(\xi)\,\langle O\rangle_\xi,\quad
\langle O\rangle_\xi=\int dq\;p_{\rm eq}(q\,|\,\xi)\,O(q).\nonumber\\ \label{eq:avO_exact}
\ee
The configurations of the data set are not distributed according to $p_{\rm eq}(q)$. Counting each frame with its factor $a(s_i)$, their distribution can be factorized in the same way, $p_{\rm s}(q)=\rho_a\big(\xi(q)\big)\,p_{\rm s}\big(q\,|\,\xi(q)\big)$, where $\rho_a(\xi)$ is the age-weighted density of the frames along $\xi$, which is determined by the IMapD sampling, and $p_{\rm s}(q\,|\,\xi)$ is the age-weighted distribution of the frames within a slice, to which the old frames contribute most. In the limit of a large data set, a weighted sum over the frames converges to an average over $p_{\rm s}$, and the factor $\rho_a(\xi)$ cancels against the denominator of the weights~\eqref{eq:wxi}:
\be
\frac{\sum_iw_i\,O(q_i)}{\sum_iw_i}\;\longrightarrow\;\int d\xi\;P_{\rm eq}(\xi)\int dq\;p_{\rm s}(q\,|\,\xi)\,O(q). \label{eq:avO_limit}
\ee
Thus, the weights replace the sampled density $\rho_a(\xi)$ with the equilibrium distribution $P_{\rm eq}(\xi)$. Since they depend on the configuration only through $\xi$ and the age, all the frames of a given age in a slice receive the same weight, and the distribution within the slice is modified only by the suppression of the young frames. Equation~\eqref{eq:avO_limit} therefore coincides with the exact expression~\eqref{eq:avO_exact} if $p_{\rm s}(q\,|\,\xi)=p_{\rm eq}(q\,|\,\xi)$, i.e., if the frames that contribute to the average are locally equilibrated within the slices. With ageing, this holds only for the frames of age $s\gg\tau_h$, which have lost memory of their starting configuration; the factor $a(s)$ reduces the contribution of the younger ones, but does not remove it. Local equilibration is the hypothesis on which the reconstruction of $F(\xi)$ and $D(\xi)$ is based: the inference requires it of the old frames only, since the transient of Eq.~\eqref{eq:Feff} absorbs the systematic displacements of the young ones. We emphasize the different status of the two corrections. If the model of ageing holds, $F(\xi)$, and hence the average of any function of $\xi$, is free of the bias due to the young frames. For an observable that is not a function of $\xi$ this is not sufficient, because the configurations of the young frames within a slice are not distributed according to $p_{\rm eq}(q\,|\,\xi)$, however accurately the free energy is known. If the distribution within a slice relaxes with the same law as the drift, $p_{\rm s}(q\,|\,\xi,s)=p_{\rm eq}(q\,|\,\xi)+e^{-s/\tau_h}\,\delta p(q\,|\,\xi)$, the weights~\eqref{eq:wxi} leave in Eq.~\eqref{eq:avO_limit} a fraction
\be
\epsilon=\frac{\sum_ia(s_i)\,e^{-s_i/\tau_h}}{\sum_ia(s_i)} \label{eq:eps_age}
\ee
of the deviation $\delta p$, to be compared with $\sum_ie^{-s_i/\tau_h}/\sum_i1$ if all the frames are counted equally. This residue is small if the trajectories are much longer than $\tau_h$, and it vanishes for any observable whose distribution within a slice does not depend on the unresolved degrees of freedom that are still relaxing. It can be removed altogether by treating the conditional average of the observable in the same way as the free energy, i.e., by fitting its dependence on the age to an equilibrium part plus a transient that decays as $e^{-s/\tau_h}$, and retaining the equilibrium part. Under this condition, the equilibrium average of any observable is
\be
\langle O\rangle\simeq\frac{\sum_iw_i\,O(q_i)}{\sum_iw_i}. \label{eq:avO}
\ee
If $O$ depends on the configuration only through $\xi$, Eq.~\eqref{eq:avO} holds irrespective of the distribution within the slices, and of the choice of $a(s)$. Conversely, it fails for observables that depend on a slow variable not captured by the selected coordinates, along which the frames of a slice retain memory of the starting point of their trajectory: no weight depending on $\xi$ alone can correct for this.
In particular, the free-energy landscape as a function of an arbitrary set of collective variables $R(q)$, e.g., the fraction of native contacts or the RMSD from a reference structure, which need not be functions of $\xi$, is obtained by choosing $O(q)=\delta\big(R-R(q)\big)$:
\be
\beta F(R)=-\ln\frac{\sum_iw_i\,\delta_h\big(R-R(q_i)\big)}{\sum_iw_i}+{\rm const.}, \label{eq:FR}
\ee
where $\delta_h$ is a normalized kernel of width $h$, e.g., the indicator function of a histogram bin or a Gaussian. In other words, $F(R)$ is minus the logarithm of the weighted histogram of $R$ over the frames. The uncertainty of these estimates follows by repeating the calculation with the weights of the posterior samples~\eqref{eq:samples}; it accounts for the uncertainty of $F(\xi)$, but not for the error of the density estimate $\rho$ nor for deviations from local equilibration, which are monitored by repeating the analysis at longer lags.

A few remarks on this Bayesian free-energy reconstruction are in order.
First, in regions not visited by the data, $F(\xi)$ is determined by the prior alone, and its large posterior variance identifies the regions in which the free energy is not constrained. Second, the posterior~\eqref{eq:post} is conditional on the estimated diffusion tensor: errors in $D(\xi)$, and in particular in its divergence, which acts as a force, propagate into $F$ and are not part of the posterior width; they are controlled by the diagnostics discussed in Sec.~\ref{S-sec:diagnostics} of the SI. Third, the posterior assumes that the pairs are independent, which holds for consecutive, non-overlapping pairs of a Markovian trajectory.

Our Bayesian reconstruction shares some common features with the methods discussed in Refs.~\cite{hummer2005} and \cite{dietrich2021sde}. Technical analogies and differences with respect to these papers are discussed in Sec.~\ref{S-sec:related} of the SI.

\subsection{Effective Langevin dynamics on the intrinsic manifold}
Once the free energy and the diffusion tensor have been inferred, the coarse-grained model also defines an effective Langevin dynamics on the intrinsic manifold. In the whitened coordinates, we integrate the Langevin equation~\eqref{eq:EM} (Euler--Maruyama scheme), where the drift~\eqref{eq:driftxi} is evaluated with the coefficients of Eq.~\eqref{eq:linsys}, and $\Lambda$ is a square root of the fitted diffusion tensor, with the same lower bound on its eigenvalues used in the inference. Equation~\eqref{eq:EM} is the same It\^o discretization that defines the propagator~\eqref{eq:gauss}, so that the integration is consistent with the model from which $F$ and $D$ were inferred; the time step $h$ must not exceed the maximum time resolution, i.e., the lag $\Delta t$ at which $D$ was estimated. Outside the region covered by the starting points of the pairs, the free energy is determined only by the prior and the trajectories lose physical meaning.

The trajectories $\xi(t)$ are mapped back onto the configuration space through the configurations of the data set. At regular time intervals, the configuration
\be
q(t) = q_{i(t)}, \qquad i(t)\in\mathcal N_k\big(\xi(t)\big), \label{eq:embed}
\ee
is appended to the trajectory, where $\mathcal N_k(\xi)$ is the set of the $k$ frames closest to $\xi$ in the whitened diffusion coordinates, and $i(t)$ is drawn uniformly within it (we use $k=10$; $k=1$ selects the closest frame). Under the assumption of local equilibrium within the slices, the frames in a small neighborhood of $\xi$ sample the conditional equilibrium distribution of the degrees of freedom orthogonal to $\xi$, so that the random choice reproduces their fluctuations, instead of freezing the configuration on a single frame while $\xi$ fluctuates locally. The result is a trajectory of all-atom configurations, which can be analyzed with the same tools used for MD trajectories, e.g., to identify transition paths and the order of formation of the native contacts.

Two limitations should be kept in mind. First, consecutive configurations of the back-mapped trajectory are distinct frames of the data set, in general taken from different IMapD trajectories: only the evolution of $\xi$ is dynamical, while the remaining degrees of freedom are sampled independently at each step from their local equilibrium distribution at fixed $\xi$. Second, $D(\xi)$ is the diffusion tensor at the resolution $\Delta t$ (see the discussion of renormalized couplings above): the equilibrium properties of the trajectories, which depend only on $F$, are independent of this choice, while their absolute time scales are those of the coarse-grained model at that resolution, and are correct only if the projected dynamics is Markovian at $\Delta t$. 

\subsection{Statistical and systematic errors}
In our Bayesian approach, the data constrain the free energy only through its gradient: each pair of frames is a local measurement of the slope of $F(\xi)$, and the fit of the coefficients $c_k$ amounts to an implicit integration of these slopes. The free-energy difference between two distant regions therefore accumulates the statistical errors of all the slopes along the paths that connect them. A simple estimate shows how this error scales.
Consider a system with two metastable basins $A$ and $B$ and a single reactive channel of length $\ell$ along $\xi$ connecting them. We denote by $p_A$ and $p_B$ the equilibrium populations of the basins and by $D$ the diffusion constant, and we divide the reactive path into bins of width $h$. According to Eq.~\eqref{eq:EM}, in one dimension and for a constant $D$, the displacement of a pair of frames separated by the lag $\Delta t$ is $\Delta\xi=\mu\,\Delta t+\sqrt{2D\Delta t}\,\eta$, where $\mu=-\beta D\,dF/d\xi$ is the drift and $\eta$ is a Gaussian random number of unit variance. A single pair therefore estimates the drift as $\Delta\xi/\Delta t$, with variance $2D/\Delta t$, and the slope $\beta\,dF/d\xi=-\mu/D$ with variance $2/(D\Delta t)$. Averaging over the $n_k$ independent pairs that start in bin $k$ reduces this variance to $2/(n_kD\Delta t)$. The free-energy difference between the two ends of the path is obtained by summing the slopes multiplied by the bin width, $\beta\Delta F_{AB}\simeq\sum_k h\,\beta\,(dF/d\xi)_k$. Since the estimates in different bins are independent, their variances add:
\be
{\rm var}\big(\beta\Delta F_{AB}\big) \simeq \sum_k h^2\,\frac{2}{n_kD\,\Delta t}. \label{eq:varF}
\ee
The relative population of the two basins is $\ln(p_A/p_B)=\beta\Delta F_{AB}$, where $\Delta F_{AB}=F_B-F_A$ is the difference between the two minima, up to small corrections that depend on the shape of the free energy within the basins. An aggregate simulation time $t$ yields $t/\Delta t$ pairs. If the starting points of the trajectories are spread nearly uniformly along the path, as in the exploitation stage of IMapD, these pairs are evenly distributed among the $\ell/h$ bins, so that $n_k=t\,h/(\Delta t\,\ell)$. Each of the $\ell/h$ terms of the sum in Eq.~\eqref{eq:varF} is then equal to $2h\ell/(D\,t)$, and
\be\label{eq:varF2}
{\rm var}_\textrm{IMapD}\,\ln(p_A/p_B) \simeq \frac{2\ell^2}{D\,t}.
\ee
Both the lag $\Delta t$ and the bin width $h$ cancel: a shorter lag makes each pair noisier, but yields proportionally more pairs. The variance is the ratio between the time $\ell^2/D$ needed to diffuse along the path in the absence of a barrier and the simulation time, and does not depend on the height of the barrier.

Let us now compare this result against the variance in a plain MD trajectory of length $t$.
To estimate the latter, we describe the trajectory as a two-state Markov process with transition rates $k_{AB}$ and $k_{BA}$, for which $\lambda_1=k_{AB}+k_{BA}$, $p_A=k_{BA}/\lambda_1$ and $p_B=k_{AB}/\lambda_1$, where $\lambda_1$ is the slowest relaxation rate, i.e., the inverse of the barrier-crossing time. The population $p_A$ is estimated by the fraction of time spent in $A$, i.e., by the time average of the indicator function of the basin. At a given time, the indicator function has variance $p_Ap_B$, and its correlation time is $1/\lambda_1$. For $t\gg1/\lambda_1$, the variance of the time average of the indicator function is therefore $2p_Ap_B/(\lambda_1t)$. Propagating this error to $\ln(p_A/p_B)$, using $d\ln(p_A/p_B)/dp_A=1/(p_Ap_B)$,  we obtain
\be\label{scale2}
{\rm var}_{\textrm{MD}}\,\ln(p_A/p_B)\simeq \frac{2}{\lambda_1\, t\, p_Ap_B}.
\ee
 Since $\lambda_1\,t\,p_Ap_B$ is the mean number of transitions from $A$ to $B$ in the time $t$, the statistical error of plain MD is set by the number of barrier crossings observed.

The ratio of the variances in Eq.s \eqref{eq:varF2} and \eqref{scale2}  is of order $\lambda_1\ell^2/D$, i.e., of the ratio between the time needed to diffuse along the path in the absence of a barrier and the mean barrier-crossing time, which decreases exponentially with the barrier height. The gain is therefore negligible for low barriers, and grows exponentially with the barrier height, which is precisely the regime in which enhanced sampling is needed.
\begin{figure*}[t!]
\includegraphics[width=0.8 \textwidth]{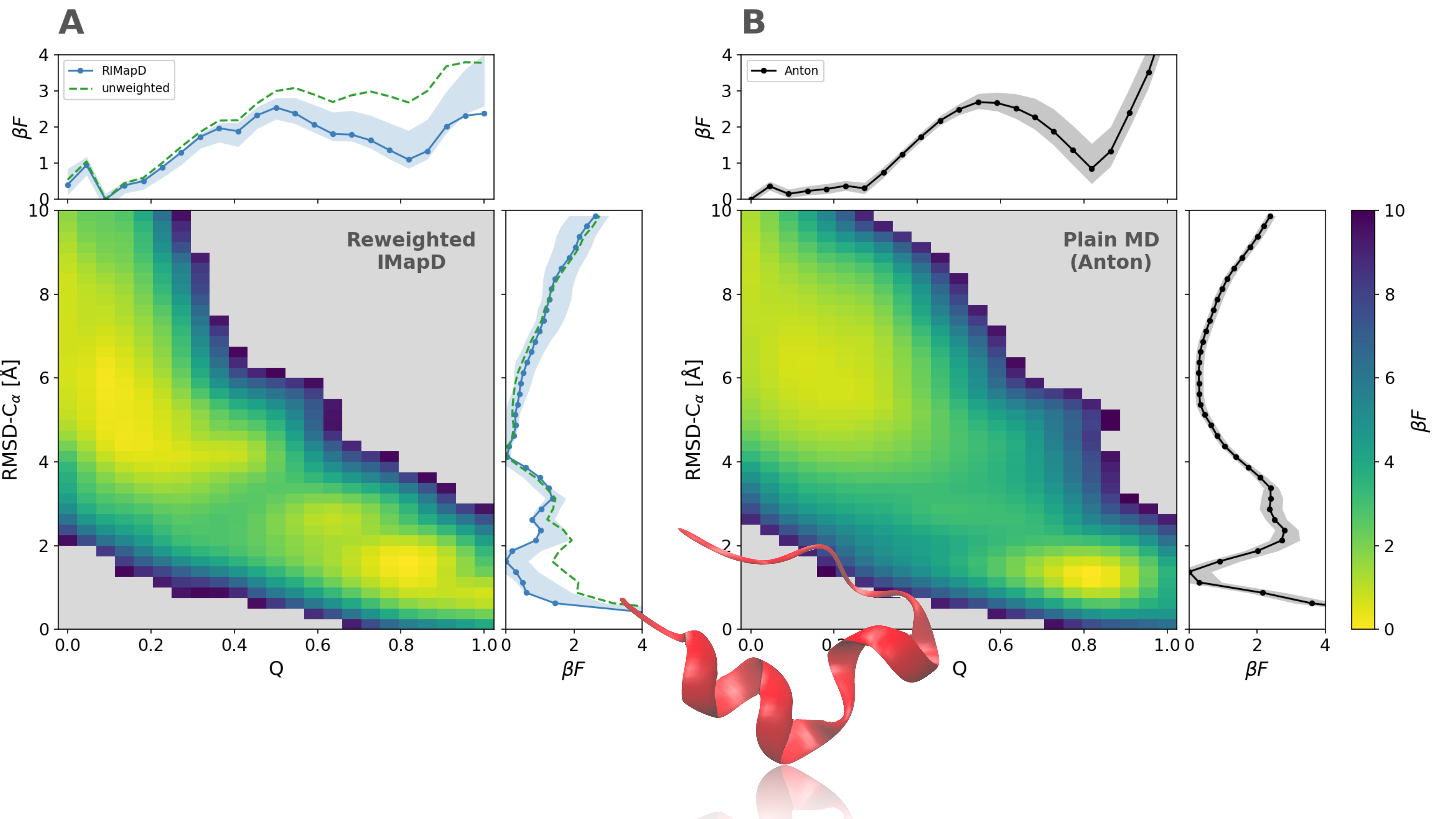}
\caption{Free energy of the Trp-cage miniprotein in the reweighted IMapD ensemble (A) and in plain MD~\cite{LL2011} (B), computed with the same definition of the fraction of native contacts $Q$ and of the C$_\alpha$-RMSD from the native structure. Heat maps: free energy $\beta F(Q,{\rm RMSD})$ (gray: no data), from a histograms smoothed with a Gaussian kernel of width $0.8$ bins ($0.04$ in $Q$ and $0.2$~\AA\ in RMSD). The plots above and to the right of each map show the free energies $\beta F(Q)$ and $\beta F({\rm RMSD})$ obtained from the marginal distributions. Shaded bands are $95\%$ intervals, from the posterior samples of the weights for IMapD and from a block bootstrap for plain MD. The dashed green lines in panel A are the same quantities for the IMapD frames without reweighting. The IMapD results include the ageing correction of Eq.~\eqref{eq:Feff}, with $\tau_h=100$~ps.}
\label{fig:trpcage}
\end{figure*}

In addition to statistical errors, the results of our approach may be affected by systematic errors, when some of its working assumptions are violated. No reference result is available in applications, so their validity must be checked on the data themselves. In practice, we rely on four diagnostics: the lag test discussed below, which detects the error of the projection; a split-half test, in which the free energies inferred from two independent halves of the trajectories are compared with the posterior uncertainty; the width of the basis functions, which sets the resolution of the free energy; and the effective sample size of the reweighted ensemble. They are described, with their interpretation, in Sec.~\ref{S-sec:diagnostics} of the SI.

\emph{Choice of the lag time.} Our method relies on identifying a range of lag times in which the degrees of freedom orthogonal to the projected manifold are locally equilibrated, while the propagator and the diffusion tensor can be reliably estimated.
In this range, the free energies inferred separately at different lags, $\Delta t,2\Delta t,\dots$, must coincide. The diffusion tensor $D(\xi)$, on the other hand, may run with the lag time $\dt$.

\emph{Connectivity.}
Free-energy differences are determined only between regions connected by observed transitions, and the estimate in Eq.~\eqref{eq:varF} shows that the error accumulates in weakly populated regions along the connecting paths. The exploration stage of IMapD can be supplemented accordingly, by placing new seeds in the gaps between regions that are not connected by transitions, or where they most reduce the posterior uncertainty of the quantities of interest. These seeds should not be fully energy-minimized, so that the first frames, which carry the largest drift, are recorded where they are needed.

For the details of the implementation of our approach, the simulation protocol, and the internal diagnostics, we refer the reader to Secs.~\ref{S-sec:protocol} and~\ref{S-sec:diagnostics} of the SI.
In Sec.~\ref{S-sec:validation} of the SI, we discuss two validation studies, designed to test each potential source of error in isolation from the others. Namely, we used a one-dimensional toy model to test the Bayesian inference in the absence of any projection (Sec.~\ref{S-sec:1d}) and a ten-dimensional toy model whose slow dynamics takes place on a curved two-dimensional manifold, to test the projection onto the diffusion coordinates (Sec.~\ref{S-sec:10d}). 

These preliminary studies confirmed that the statistical error of the reweighted IMapD scheme does not grow with the height of the barriers.
The 10-dimensional model shows that with faithful, non-redundant, and whitened diffusion coordinates, the equilibrium populations can be recovered from IMapD data without any
knowledge of the slow coordinates and with an accuracy that improves with the amount of data.

\section{Results}
\label{sec:results}

In the following, we  assess the performance and accuracy of our approach in two realistic applications.

\subsection{Energy landscape and folding of a miniprotein}

As a first validation, we benchmark our approach on a miniprotein whose energy landscape and folding mechanism have been fully characterized by plain MD simulations on the Anton supercomputer~\cite{LL2011}.

{\bf Trp-cage} (PDB code: 2JOF, sequence: DAYAQWLADGGPSSGRPPPS)  is a miniprotein specifically engineered to fold on the microsecond time scale. Indeed, the authors of Ref.~\cite{LL2011} reported multiple folding and unfolding events in $208~\mu$s of plain MD at $T=290$~K with the CHARMM22* force field.

Our aim is to assess how accurately our approach reproduces both thermodynamic and dynamical properties: the equilibrium populations of the folded and unfolded states, the free-energy barrier to folding, and the folding mechanism.

To this end, we performed 80 iterations of IMapD with the CHARMM36 force field~\cite{CHARMM36} in TIP3P water, using a Langevin integrator at $T=290$~K with friction coefficient $\gamma = 1~{\rm ps}^{-1}$. Each iteration consisted of 40 trajectories of 200~ps. The fraction of exploration trajectories decreased with the iteration number and vanished after about 40 iterations, the remaining iterations consisting of exploitation only. The sampling was then supplemented with 40 further iterations of exploitation only, of 40 trajectories of 200~ps each, started from configurations chosen to make the density of frames uniform in the space of the $m=3$ coordinates introduced below. The aggregate sampling is about 950~ns (about 4800 trajectories), more than two orders of magnitude less than the reference Anton simulation. The analysis was carried out on the $4374$ trajectories retained after balancing the starting points (Sec.~\ref{S-sec:protocol} of the SI).
In total, the calculation required about 45 GPU hours on a  2019 desktop computer.

The $m=3$ coordinates were selected with VAMP among the linear combinations of the first 10 diffusion coordinates and whitened. The free energy along these coordinates was inferred with our Bayesian scheme at the lag $\Delta t=2$~ps, including the ageing of the trajectories, Eq.~\eqref{eq:Feff}, with a relaxation time $\tau_h=100$~ps (Sec.~\ref{S-sec:ageing_trp} of the SI), and the frames were reweighted according to Eq.~\eqref{eq:wxi}.
Dynamical properties were obtained by integrating the effective Langevin equation~\eqref{eq:EM} and mapping the resulting trajectories back onto the configuration space of the protein, according to Eq.~\eqref{eq:embed}.

Figure~\ref{fig:trpcage} shows the free energy as a function of the fraction of native contacts $Q$ and of the C$_\alpha$ root-mean-square deviation (RMSD) from the native structure, compared with the same quantity computed from the plain MD trajectory of Ref.~\cite{LL2011}. To assess the importance of the reweighting, we evaluated the same quantities from a direct frequency histogram of the original IMapD trajectories.

The reweighted IMapD ensemble reproduces the two-state character of the folding found by Anton: an unfolded basin at small $Q$ and large RMSD, a barrier at intermediate values, centered around $Q\simeq0.5$--$0.6$, and a folded basin at $Q\simeq0.8$ and RMSD~$\simeq1.5$~\AA.
The relative stability of the two basins is also reproduced. Defining the folded state by $Q>0.75$ and the unfolded state by $Q<0.25$, we obtain $-\ln(P_f/P_u)=1.5\pm0.4$ (posterior uncertainty), against $1.5\pm0.3$ in the Anton trajectory (block bootstrap) and $2.6$ in the unweighted IMapD ensemble. The reweighting thus corrects the bias of the sampling, and the result agrees with the reference within the statistical uncertainties.
The folding barriers in $F(Q)$ are also comparable: $2.6\,k_BT$ from the unfolded basin, against $2.7\,k_BT$ in plain MD, and the profile of plain MD lies within, or at the edge of, the posterior band from the barrier top to the native minimum.
The original (unweighted) IMapD ensemble, instead, underestimates the stability of the folded state by more than $1\,k_BT$.

The agreement is less satisfactory along the RMSD. The reweighting lowers the native minimum of $F({\rm RMSD})$ by more than $1\,k_BT$ with respect to the unweighted frames, and makes it as deep as the unfolded one, as in plain MD. However, the barrier that separates the two basins is about $1.6\,k_BT$, against $2.8\,k_BT$ in plain MD, and the unfolded basin has its minimum at $4$~\AA\ instead of $6$~\AA. These differences exceed the posterior uncertainty, and are therefore systematic.

Differences of a fraction of $k_BT$, however, are expected, given the approximations involved in our scheme. In addition, we recall that the IMapD and the plain MD calculations were performed with different thermostats and with slightly different force fields (the dimensions of the unfolded states of small proteins are known to be sensitive to the force field~\cite{Robustelli2018}).

\begin{figure*}[t!]
\centering
\includegraphics[width=0.8\textwidth]{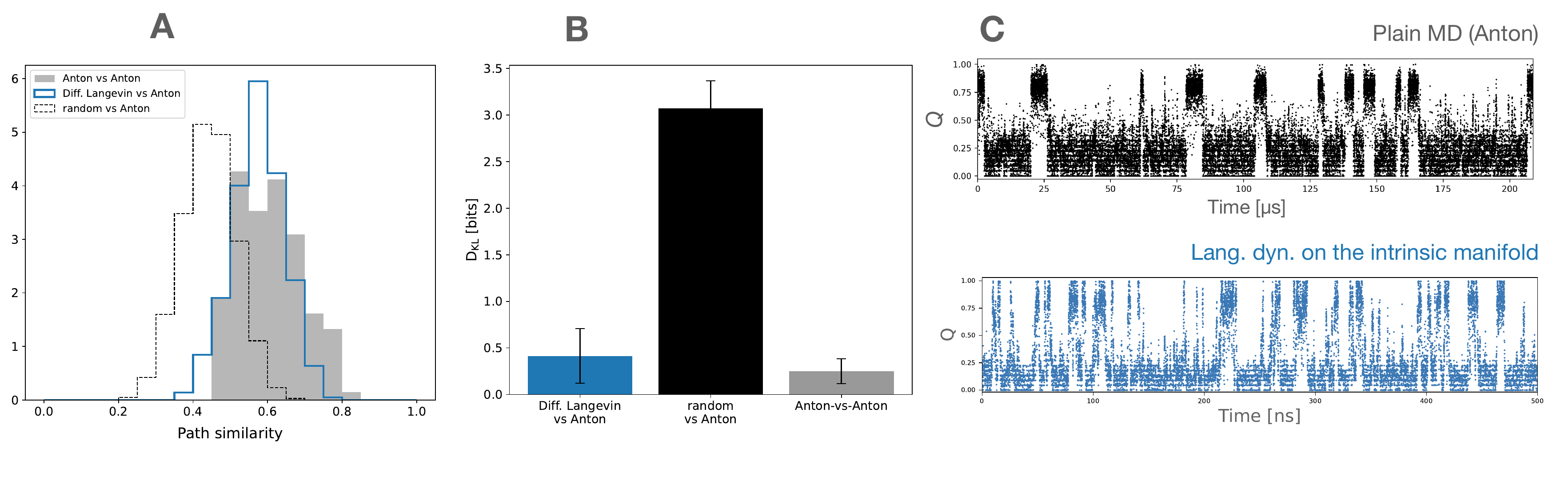}
\caption{The folding mechanism of the Trp-cage miniprotein in trajectories generated by integrating the Langevin equation \eqref{eq:EM} and in plain MD trajectories. A) Path-similarity analysis of Refs.~\cite{tiana2012ratcheted,SCPS,Het-s}: distributions of the similarity $s(k,k')$ between pairs of Anton paths (gray), between our paths and Anton paths (blue), and between random orders of native-contact formation and Anton paths (dashed). B) Kullback--Leibler divergences, in bits, of the cross-similarity and random distributions from the self-similarity distribution, together with the value expected for two statistically indistinguishable sets of paths (two halves of the Anton set). C) Fraction of native contacts $Q(t)$ in the plain MD trajectory. D) $Q(t)$ in a representative trajectory of the effective Langevin dynamics on the intrinsic manifold; its time axis is that of the coarse-grained model and is not rescaled to that of panel C. The native structure of the protein is shown next to panel D.}
\label{fig:trpcage_dynamics}
\end{figure*}
Next, we estimate the systematic errors in our free energy reconstruction, which are not included in the posterior uncertainty. Such an estimate is provided by the lag test (Sec.~\ref{S-sec:diagnostics} of the SI): a reconstruction that is free of systematic errors does not depend on the lag. In Sec.~\ref{S-sec:ageing_trp} of the SI we show that, if the ageing of the trajectories is neglected, the profiles inferred at longer lags progressively stabilize the folded basin: $-\ln(P_f/P_u)$ decreases from $1.2$ at $\Delta t=2$~ps to $0.8$, $0.5$ and $0.0$ at $\Delta t=4$, $8$ and $16$~ps. With the ageing correction most of this dependence is removed: we obtain $1.5$, $1.3$, $1.3$ and $1.2$ at the same lags, and the profiles $F(Q)$ nearly coincide (Fig.~\ref{S-fig:fq_lags} of the SI). The residual systematic error on the relative stability of the two states is thus about $0.3\,k_BT$, comparable with the statistical uncertainty.
We do not push this test to longer lags, where the short-time form of the propagator is no longer reliable.

Next, we asked whether our approach also predicts the folding mechanism.
To compare the two ensembles of folding pathways, we adopted the path-similarity analysis introduced in Ref.~\cite{tiana2012ratcheted} and later used in Refs.~\cite{SCPS,Het-s} (see Sec.~\ref{S-sec:pathsim} of the SI). Each folding path $k$ is characterized by the order in which its $N_c$ native C$_\alpha$ contacts form: the matrix element $M_{ij}(k)$ is $1$, $1/2$ or $0$ if, in path $k$, contact $i$ forms before, at the same time or after contact $j$. The similarity between two paths, $s(k,k')$, is the fraction of contact pairs whose order is the same in $k$ and $k'$: it is $1$ if all contacts form in the same order, and it is close to the value obtained for random sequences of contact formation if the two mechanisms are unrelated.

Folding is a stochastic process, so different paths of the same ensemble are not identical: their heterogeneity is measured by the distribution of the self-similarity of the Anton paths, $P_{\rm A}(s)$, obtained from all pairs $k,k'$ of Anton paths. The cross-similarity distribution $P_{\rm R}(s)$, with $k$ a path of our Langevin dynamics and $k'$ an Anton path, coincides with $P_{\rm A}(s)$ if the two methods produce the same mechanism, up to its intrinsic heterogeneity. We quantified the difference between the two distributions by the Kullback--Leibler divergence $D_{\rm KL}(P_{\rm A}\Vert P_{\rm R})$ and compared it with two reference values: the divergence obtained by replacing our paths with random orders of contact formation, which corresponds to no mechanistic information, and the divergence between two halves of the Anton set, which is the value expected for two statistically indistinguishable ensembles of the same size.

The results are shown in Fig.~\ref{fig:trpcage_dynamics}. The cross-similarity distribution overlaps with the self-similarity distribution of the Anton paths, while the distribution obtained with random orders of contact formation is shifted to lower similarities. These qualitative trends are quantified by the Kullback--Leibler divergences reported in panel B. The order of formation of the native contacts along our folding pathways is therefore consistent, within statistical errors, with that of the plain MD trajectories of Anton. This agreement also indicates that the three VAMP coordinates capture the progress of the folding reaction.

In panels C of Fig.~\ref{fig:trpcage_dynamics}, we compare the time series $Q(t)$ obtained by plain MD on Anton and by integrating the effective Langevin equation. While both time series exhibit clear two-state kinetics, the mean first-passage times of the folding and unfolding transitions differ by almost three orders of magnitude.

In Sec.~\ref{S-sec:markov} of the SI we argue that this discrepancy is due to the fact that the projected dynamics is not yet Markovian at the lag of the analysis, $\Delta t=2$~ps: the diffusion tensor inferred at this scale is much larger than the one measured at longer lags, which controls the transport on long time scales. We also show that the reconstruction of the free energy relies on assumptions that are weaker than Markovianity, and remains valid even if the projected dynamics is not Markovian at the given lag, provided that the degrees of freedom not resolved by $\xi$ are locally equilibrated. Finally, we argue that, while the loss of Markovianity compromises the kinetic predictions of the projected Langevin dynamics, the order of the events along the folding pathways, i.e., the folding mechanism, is only weakly affected, which explains the agreement observed in the path-similarity analysis.

\subsection{Thermal fluctuations to a metastable state of the human prion protein}

Trp-cage provides an ideal benchmark system, but has no biological relevance. A more demanding question is whether our approach can provide insight into structural transitions of biologically and pharmacologically relevant proteins, which occur on time scales beyond the reach of plain MD and for which the only available reference is experimental. To address it, we applied our method to the structured domain of the human prion protein.

The cellular prion protein (PrP) is a glycoprotein anchored to the outer surface of the cell membrane, mostly expressed in neurons. It consists of a disordered N-terminal tail and of a structured C-terminal domain, formed by three $\alpha$-helices and a short two-stranded $\beta$-sheet (residues 125--228 in the human protein, PDB code 1QLX~\cite{Zahn2000}). The conversion of PrP into a misfolded, aggregated and self-replicating conformer is the cause of prion diseases, a class of fatal and currently incurable neurodegenerative disorders that includes Creutzfeldt--Jakob disease and fatal familial insomnia~\cite{Prusiner1998}. Since both the replication of prions and their toxicity require the expression of PrP, lowering the cellular level of this protein is regarded as a promising therapeutic strategy.

\begin{figure*}[t]
\centering
\includegraphics[width=0.8\textwidth]{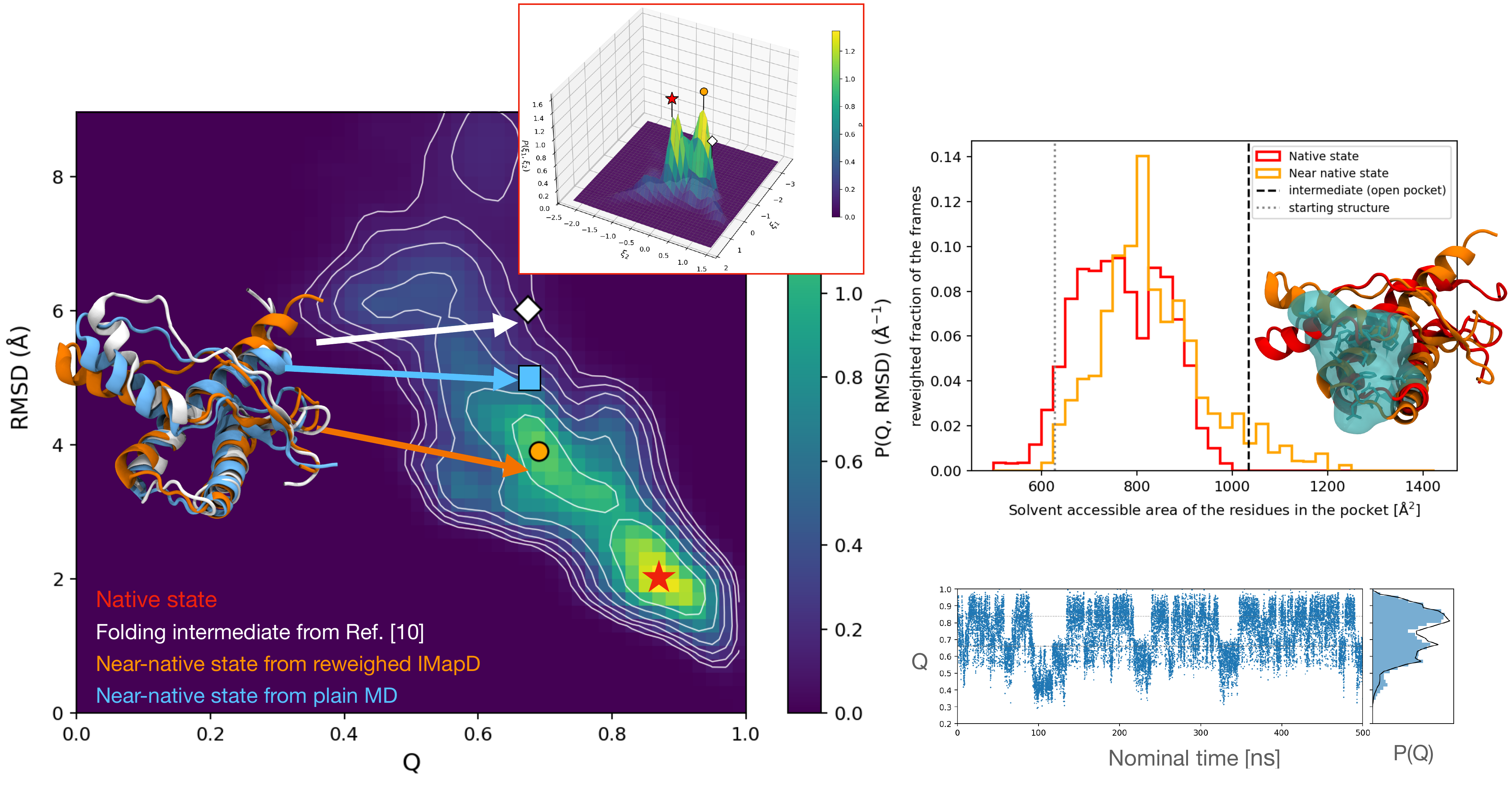}
\caption{Left: equilibrium probability distribution of the structured domain of the human prion protein at $T=320$~K, obtained by reweighting the IMapD ensemble, as a function of the fraction of native contacts $Q$ and of the C$_\alpha$-RMSD. Contours are drawn every $0.5\,k_BT$. The highest maximum is the native state; the orange circle marks the near-native metastable state and the white diamond the folding intermediate of Ref.~\cite{PPI-FIT}, the cyan box the near native state visited by the long plain MD simulation of Ref.~\cite{PPI-FIT}. The structures show a representative configuration of the near-native state (orange) superimposed on that intermediate (white), and the near native state discovered by plain MD. In the inset, the probability distribution projected onto the plane of the two leading VAMP coordinates. Top right: distribution of the solvent-accessible surface area of the residues that form the pocket of Ref.~\cite{PPI-FIT}, in the native state (red) and in the near-native state (orange); the dashed line is the value in the folding intermediate, where the pocket is open, and the dotted line the value in the starting structure. The structures show a representative configuration of the near-native state (orange), in which the residues of the pocket are highlighted in cyan, superimposed on one of the native state (red). The displacement of helix 1 leads to a partial opening of the pocket. Bottom right: time series $Q(t)$ obtained by integrating the effective Langevin equation in the whitened diffusion coordinates, and its histogram.}
\label{fig:prp}
\end{figure*}

The folding of the structured domain of PrP was studied in Ref.~\cite{PPI-FIT} by means of simulations based on the Bias Functional Approach~\cite{BFA}, a variational enhanced-sampling technique that exploits a history-dependent bias defined in terms of a previously chosen reaction coordinate. The simulations identified a near-native folding intermediate (white structure in the left panel of Fig.~\ref{fig:prp}) displaying a druggable pocket that is not solvent-exposed in the native state. This prediction made it possible to identify a small molecule that binds to this transient state, thereby hindering the completion of the folding process and promoting the degradation of the protein by the lysosomes, as shown by several biochemical assays. Most notably, the compound was found to act on nascent PrP only, with no detectable binding to the native recombinant protein.

When the compound was incubated \emph{in vitro} with recombinant PrP, it was found to trigger the aggregation of the protein in a strongly temperature-dependent manner: above the unfolding temperature the aggregation is very fast and leads to immediate precipitation, while at room temperature it is very slow and becomes detectable only on a time scale of about one hour. These results are consistent with a picture in which the binding pocket is exposed also in partially folded structures, which are frequent in the high-temperature ensemble but rare at room temperature. This picture is supported by an independent study of a pathological mutant of human PrP~\cite{SanzHernandez2021} and by recent native mass spectrometry experiments, in which the complex between PrP and the same compound was found to form slowly at room temperature~\cite{Santambrogio2026}.

In Ref.~\cite{PPI-FIT}, the native state was also simulated by plain MD at $310$~K, for a cumulative time of $21~\mu$s (three trajectories of $5~\mu$s and two of $3~\mu$s). In one of these trajectories, the protein reached a configuration that shares key features of the folding intermediate, most notably a partial displacement of helix 1, which leads to a partial opening of the pocket. The fact that this configuration was visited in an MD trajectory of a few microseconds suggests that it is separated from the native state by a marginal free-energy barrier. At the same time, the fact that the pocket is only partially open suggests that the compound binds through an induced-fit mechanism, which would explain the slow aggregation kinetics observed in the experiments. The question we address here is whether our approach can discover the same near-native metastable state, starting the exploration from the native state only.

To this end, we initiated IMapD from the native structure of the structured domain (residues 125--228 of PDB 1QLX), using the same force field, water model and integrator adopted for Trp-cage, at $T=320$~K. We performed 70 iterations of 20 trajectories of 100~ps each, for an aggregate sampling of less than $200$~ns. We emphasize that this is not a refolding simulation: no unfolded configuration is ever used as a starting point, and the algorithm explores the conformational neighborhood of the native state, progressively moving away from it. The free energy was inferred along $m=3$ coordinates selected with VAMP among the first 10 diffusion coordinates; the profiles inferred at $2$, $4$ and $8$ times the lag of the analysis differ from the reference one by less than the posterior uncertainty.

The results are shown in the left panel of Fig.~\ref{fig:prp}, where the equilibrium probability distribution is reported as a function of the fraction of native contacts $Q$ and of the C$_\alpha$-RMSD, both defined with respect to the center of the most populated cluster of the reweighted ensemble, which is $2.6$~\AA\ away from the NMR structure. Besides the native state at $Q\simeq0.9$ and RMSD~$\simeq 2$~\AA, the distribution displays a second maximum at $Q\simeq0.7$ and RMSD~$\simeq 4$~\AA. As in the case of Trp-cage, the reweighting strongly affects the free-energy landscape.
At the simulation temperature, the barrier in $F(Q)$ separating the native and the metastable state is only $\sim 1$--$2\,k_BT$. Nevertheless, the metastable state is clearly visible in the bottom right panel of Fig.~\ref{fig:prp}, which was obtained by first integrating the effective Langevin equation \eqref{eq:EM} and then reconstructing the time series $Q(t)$ by embedding the trajectory $\xi(t)$ in the configuration space of the system according to Eq.~\eqref{eq:embed}.
The time series displays three states: the native state ($Q>0.7$), an intermediate at $Q\simeq0.6$, and denatured configurations at lower values of $Q$.

The configurations in the metastable state have a degree of nativeness comparable to that of the intermediate predicted by the Bias Functional simulations of Ref.~\cite{PPI-FIT}, which has $Q\simeq0.6$ when evaluated with the native contacts of the NMR structure, and they share its structural signature: in both cases helices 2 and 3 retain a native-like arrangement, while the N-terminal half of the domain (residues 125--171), which includes the $\beta$-sheet and helix 1, is displaced from them by about $8$--$9$~\AA. The native contacts lost in the two states largely coincide: 85 of the 103 contacts broken in the intermediate of Ref.~\cite{PPI-FIT} are also broken, on average, in our metastable state. Representative structures obtained in the two calculations are compared in the left panel of Fig.~\ref{fig:prp}. The position of the displaced N-terminal region is more heterogeneous in our ensemble: the C$_\alpha$-RMSD from the structure of Ref.~\cite{PPI-FIT} is about $6$~\AA\ on average, and it is below $4$~\AA\ for about $1\%$ of the configurations. This difference may be explained by the fact that the enhanced-sampling scheme used in Ref.~\cite{PPI-FIT} is biased toward the native structure: once a native contact has formed, the bias hinders its breaking, so that the regions that are already structured are held close to the arrangement they have in the target.

Fig.\ref{fig:prp} also shows that the near-native state found here is structurally similar to the metastable state visited in a  21-$\mu$s long plain MD simulations of Ref.~\cite{PPI-FIT}. In that work, the state was identified by the C$_\alpha$-RMSD of the region of contact between helix 1 and helix 3 (residues 144--156 and 201--208) from the folding intermediate, which is about $4.5$~\AA\ in the native state and dropped to $2$--$3$~\AA. In our reweighted ensemble, this RMSD is $4.5$~\AA\ in the native structure and lies between $1.8$ and $2.8$~\AA\ for about half of the configurations of the near-native state. As in the MD simulations, the displacement of helix 1 is accompanied by a partial opening of the pocket: the solvent-accessible surface area of the 14 residues that define it in Ref.~\cite{PPI-FIT} is on average $\simeq 770$~\AA$^2$ in the native state and $\simeq 840$~\AA$^2$ in the near-native state, to be compared with $\simeq 1040$~\AA$^2$ in the folding intermediate, where the pocket is fully open (top right panel of Fig.~\ref{fig:prp}). Only about $7\%$ of the configurations of the near-native state reach the value of the intermediate, and in none of them can the pocket host the compound in its docked pose without a rearrangement of the side chains, as expected for an induced-fit mechanism. It should be stressed that while discovering the PrP near native state by plain MD took about 1200 GPU hours, using the present method it was found in about 30 GPU hours. 

These results show that our approach can discover metastable states in the conformational neighborhood of the native state and estimate their relative population, starting from the native structure only and without any prior information on the transition, even when reaching them by plain MD requires trajectories of several microseconds.

\section{Discussion and conclusions}

We have introduced a scheme to recover the equilibrium distribution and a coarse-grained dynamics of a protein from ensembles of short, unbiased trajectories whose starting points are far from equilibrium, without collective variables and without biasing forces. It rests on the observation that detailed balance relates the asymmetry between forward and backward transitions to the free-energy difference between their end points, so that each pair of frames carries local information on the equilibrium distribution, irrespective of how its starting point was chosen. As in MSMs, the input consists of transitions observed in short trajectories; however, no partition of configuration space into states is required, and the free energy is a smooth function of the diffusion coordinates, obtained from a linear problem with a Gaussian posterior.

It is instructive to compare this scheme with other strategies based on many short unbiased simulations whose initial conditions are chosen adaptively. In adaptive-sampling MSMs~\cite{Bowman2010adaptive,Doerr2014adaptive}, new trajectories are started from the states of a preliminary model that are poorly sampled, or that dominate its statistical uncertainty. IMapD follows the same logic, and our reconstruction shares with MSMs the use of conditional transition probabilities only, so that the starting points need not be distributed as at equilibrium. The difference lies in the model. An MSM is a transition matrix between discrete states: it yields populations and rates on the same footing, but it requires a lag time at which the dynamics between the states is Markovian, typically nanoseconds, and enough transitions in both directions between each pair of connected states. Here the model is a diffusion in a few continuous coordinates. It has far fewer parameters and is inferred at a lag of a few picoseconds, from much shorter trajectories; the price is that the rates are not predicted. In weighted-ensemble simulations~\cite{Huber1996WE,Zuckerman2017WE}, the trajectories carry statistical weights and are replicated or merged in bins defined along a progress coordinate, in such a way that the weighted ensemble remains statistically exact, and unbiased rates are obtained without any Markovian assumption. This rigor requires a progress coordinate chosen in advance, and a simulation long enough for the weights to relax to their stationary values across all the bins. In our scheme, no weight is propagated along the trajectories: the weights are assigned a posteriori from the inferred free energy, which makes the result approximate but removes the need for a predefined coordinate.

A different comparison is with biased simulations in which the CVs are learned from the data, e.g., metadynamics~\cite{METAD} or OPES~\cite{Invernizzi2020OPES} with CVs represented by neural networks~\cite{ParrinelloCV,Bonati2021deepTICA}. These schemes are also iterative and data-driven: a low-dimensional representation is learned from preliminary simulations and used to steer the next ones. When the learned CVs capture all the slow modes, the bias drives the system across barriers that short unbiased trajectories could hardly cross, and free-energy differences converge to well below $k_BT$. When they do not, the bias acts along the wrong directions, and the resulting hysteresis is difficult to diagnose. In our scheme the coordinates play a weaker role: they are used to choose the starting points and to represent the free energy, but they do not enter the forces. A poor choice therefore degrades the resolution or the Markovianity of the projection, which the lag test detects, without distorting the trajectories, which remain physical and can be used to analyze the mechanism. The two strategies are thus complementary: biased simulations with learned CVs are preferable when high barriers separate states that are already known, while the present scheme is designed for the exploration of the neighborhood of a given structure, when neither the states nor the coordinates are known in advance.

The method is approximate. It assumes that the degrees of freedom not resolved by the diffusion coordinates are locally equilibrated, a condition that the lag test and the dimensionality diagnostics allow one to monitor, but that is not guaranteed to hold. In our benchmark on Trp-cage the shape of the free-energy landscape and the folding mechanism were reproduced, while the relative population of the folded and unfolded states was affected by a systematic error of the order of $k_BT$, larger than the posterior uncertainty; the time scales of the coarse-grained dynamics were not predicted, since the projected dynamics is not Markovian at the lag of the analysis. Uncertainties of the order of $k_BT$ on free-energy differences should therefore be regarded as the present accuracy of the approach. Its strength is the efficiency: the cumulative sets of results could be obtained in about two days on a conventional GPU desktop computer. 

A more severe limitation arises when a high and steep free-energy barrier lies in the explored region. The inference rests on the local balance between the displacements observed at each point of the intrinsic manifold, and it is exact only if the configurations found there are distributed as at equilibrium in the degrees of freedom that $\xi$ does not resolve. At equilibrium, the configurations on the slope of a barrier are those that climbed it by a thermal fluctuation out of the adjacent basin, an event whose frequency decreases exponentially with the height reached. In an ensemble of short trajectories such uphill fluctuations are not sampled: the frames found in the barrier region descend from starting points placed there by the exploration, and relax downhill toward either basin. Their composition in the unresolved degrees of freedom is then inherited from the way the starting points were generated, and so is the mean force inferred from them. In Sec.~\ref{S-sec:steep} of the SI we illustrate this mechanism with a solvable model, in which the inferred free-energy profile ranges from the exact one to a profile with no barrier at all, depending only on the composition of the starting points. In such cases the height of the barrier is undetermined, and adding trajectories of the same kind reduces the statistical error without removing the bias. The transitions across the barrier region occurring in one direction only, and a reconstructed profile that depends on the resolution of the basis, are signatures of this regime. We therefore expect the method to be reliable for transitions with barriers of a few $k_BT$, such as those considered in this work, and to require a dedicated sampling of the transition region, e.g., trajectories started from configurations of intermediate committor, for strongly activated ones. 

These features define the scope of the method, in its current form. It is best suited to explore the conformational neighborhood of a given structure, as illustrated by the discovery of the near-native metastable state of PrP starting from its native conformation only. Arguably, it is not suited to predict folding pathways or to discover the native structure starting from fully extended chains. Even though IMapD rapidly expands the explored region of the intrinsic manifold, finding the native state in a huge conformational space remains a formidable challenge; in addition, the procedure used to initialize the exploration trajectories beyond the boundary of the explored region may compete with, or even overshadow, the funneled shape of the energy landscape that drives folding. On the other hand, the method may be particularly useful to investigate thermally activated allosteric transitions and to discover cryptic pockets near the native state of proteins, which are of direct interest for drug discovery.

Several improvements can be envisaged. The systematic error may be reduced by a denser sampling of the transition regions and by a larger number of coordinates, and the time scales of the coarse-grained dynamics may be calibrated by inferring the diffusion tensor at longer lags.  Another key improvement  we plan to develop in future work concerns developing more elaborate initialization schemes,  to enabling tackling reactions overcoming high free energy barriers.

\emph{Acknowledgments.} We thank P.~Bolhuis and L.~Meuser for useful discussions, and G. Spagnolli for providing the PrP structures obtained in Ref. \cite{PPI-FIT}. An AI agent was used to generate codes, to assist in developing the Bayesian inference scheme and the sanity checks of the simulations, and to improve the text. The author is a member of the BiQuTe Center of the University of Milano-Bicocca.

\emph{Conflict of interest.} The author is co-founder and shareholder of Sibylla Biotech SpA, a company exploiting molecular simulations for drug discovery research.

\bibliography{path_sampling}

\clearpage
\setcounter{section}{0}\setcounter{equation}{0}\setcounter{figure}{0}\setcounter{table}{0}
\renewcommand{\thesection}{S\arabic{section}}
\renewcommand{\thesubsection}{\thesection.\arabic{subsection}}
\makeatletter\def\p@subsection{}\makeatother
\renewcommand{\theequation}{S\arabic{equation}}
\renewcommand{\thefigure}{S\arabic{figure}}
\renewcommand{\thetable}{S\arabic{table}}
\setcounter{secnumdepth}{3}
\SIlabels
\renewcommand{\bibliography}[1]{}
\renewcommand{\title}[1]{\gdef\SItitle{#1}}\renewcommand{\author}[1]{}\renewcommand{\email}[1]{}\renewcommand{\affiliation}[1]{}
\def\maketitle{\onecolumngrid\begin{center}{\large\bfseries\SItitle\par}\end{center}\vspace{1.5ex}\twocolumngrid}

\author{Pietro Faccioli}
\email{pietro.faccioli@unimib.it}
\affiliation{Dipartimento di Fisica Universit\`a di Milano-Bicocca, Piazza della Scienza 3, 20126 Milano, Italy}
\affiliation{Istituto Nazionale di Fisica Nucleare, sezione di Milano-Bicocca, Piazza della Scienza 3, 20126 Milano, Italy}
\title{Supplementary Information:\\ Active Learning of Macromolecular Free-Energy Landscapes}

\maketitle
In this Supplementary Information (SI), we summarize the theoretical results used in the main text,
describe the Intrinsic Map Dynamics (IMapD) algorithm~\cite{IMAPD}, and report the validation of the
method. Section~\ref{sec:dm} introduces the diffusion distance, its relation to the diffusion
coordinates computed by Diffusion Maps (DMs)~\cite{DMAP}, and the selection of the slow coordinates.
Section~\ref{sec:imapd} describes the IMapD algorithm, and Section~\ref{sec:likelihood} derives the
log-likelihood of the displacements used in the Bayesian inference. Section~\ref{sec:related}
compares the inference with related approaches. In Section~\ref{sec:validation},
the method is validated on a one-dimensional double well and on a ten-dimensional model with a
curved slow manifold; the resulting protocol and internal diagnostics are summarized in
Section~\ref{sec:protocoldiag}. Section~\ref{si:dimensionality} analyzes how the reconstruction
degrades when the number of diffusion coordinates is increased beyond what the data resolve, Section~\ref{sec:pathsim} describes the
path-similarity analysis of the folding mechanisms, and Section~\ref{sec:markov} discusses the loss
of Markovianity of the projected dynamics.

\section{Stochastic dynamics and diffusion maps}
\label{sec:dm}

\paragraph{Fokker--Planck equation.}
Throughout the main text and this SI, we represent the macromolecular dynamics by the
Fokker--Planck (FP) equation~\cite{Risken1989}
\be\label{FPE}
\frac{\partial}{\partial t} P(x,t) = -\hat H_{\rm FP}\, P(x,t),
\ee
where $x$ is a point of the configuration space and
\be
\hat H_{\rm FP}\, P = -D_0\,\nabla\cdot\big(\nabla P+\beta P\,\nabla U\big)
\ee
is the FP operator. Here $D_0$ is the diffusion constant, assumed for simplicity to be the same for
all degrees of freedom, $\beta=1/k_BT$, and $U(x)$ is the potential energy. In terms of the
equilibrium distribution, $\pi(x)=e^{-\beta U(x)}/Z$, the FP operator reads
\be\label{HFPpi}
\hat H_{\rm FP}\, P = -D_0\,\nabla\cdot\Big[\pi\,\nabla\Big(\frac{P}{\pi}\Big)\Big].
\ee
Up to the overall time scale set by $D_0$, the FP dynamics is therefore entirely determined by its
stationary distribution.

We denote by $P(x,t|y)$ the FP propagator, i.e., the probability density of finding the system at
$x$ at time $t$, given that it was at $y$ at time $0$. In terms of the right and left eigenfunctions
of the FP operator,
\be
\hat H_{\rm FP} R_n(x) &=& \lambda_n R_n(x), \nonumber\\
\hat H^\dagger_{\rm FP} L_n(x) &=& \lambda_n L_n(x),
\ee
it reads
\be\label{spectral}
P(x,t|y) = \sum_{n\ge 0} e^{-\lambda_n t} R_n(x)\, L_n(y).
\ee
Because of detailed balance, the right and left eigenfunctions are related by
$R_n(x)=\pi(x)\,L_n(x)$, and they can be normalized as $\int dx\,\pi(x)\,L_n(x)\,L_{n'}(x)=\delta_{nn'}$.
The lowest eigenvalue is $\lambda_0=0$, with $L_0(x)=1$ and $R_0(x)=\pi(x)$; all the other
eigenvalues are positive, $0<\lambda_1\le\lambda_2\le\dots$

\paragraph{Diffusion distance.}
The diffusion distance~\cite{DMAP,Nadler2006} at the lag time $\tau$ between two configurations $x$
and $y$ is
\be\label{kindis}
d^2_\tau(x,y) = \int dz\, \frac{\big[P(z,\tau|x)-P(z,\tau|y)\big]^2}{\pi(z)}.
\ee
Two configurations are close in this metric if the probability distributions of the system started
from them have become indistinguishable after the time $\tau$, i.e., if they relax into the same
local state within $\tau$. Inserting the spectral decomposition~\eqref{spectral} and using the
orthonormality of the eigenfunctions, the term $n=0$ cancels and
\be
d^2_\tau(x,y) = \sum_{n\ge 1} e^{-2\lambda_n\tau}\,\big[L_n(x)-L_n(y)\big]^2 .
\ee
If the spectrum has a gap after the first $m$ non-zero eigenvalues, and the lag time is chosen
such that $\tau\ll\lambda_n^{-1}$ for $n\le m$ and $\tau\gg\lambda_n^{-1}$ for $n>m$, the
contributions of the fast modes are negligible. The non-linear map onto the diffusion coordinates,
\be
\xi^\tau_n(x) \equiv e^{-\lambda_n\tau}\,L_n(x), \qquad n=1,\dots,m,
\ee
then turns the diffusion distance into a Euclidean distance,
\be\label{eucl}
d^2_\tau(x,y) \simeq \sum_{n=1}^{m}\big[\xi^\tau_n(x)-\xi^\tau_n(y)\big]^2 .
\ee
In this idealized setting, the diffusion distance coincides with the kinetic distance defined from
the eigenfunctions of the transfer operator of the dynamics~\cite{noe2015kinetic}. As discussed
below, the two differ for the diffusion coordinates computed from nonequilibrium data.

\paragraph{Diffusion maps.}
DMs~\cite{DMAP} construct a discrete approximation of such a diffusion operator from a set of $N$
configurations, $\mathbb Q=\{q_k\}_{k=1}^N$. From a Gaussian kernel,
$k_{ij}=\exp[-d^2(q_i,q_j)/\epsilon]$, where $d(q_i,q_j)$ is a distance between configurations
(here, the RMSD after optimal superposition) and $\epsilon$ is the bandwidth, one defines the
normalized kernel $k^{(\alpha)}_{ij}=k_{ij}/(\rho_i\,\rho_j)^\alpha$, with $\rho_i=\sum_j k_{ij}$,
and the right-stochastic matrix
\be
T_{ij} = \frac{k^{(\alpha)}_{ij}}{\sum_{l=1}^N k^{(\alpha)}_{il}}, \qquad
\sum_{j=1}^N T_{ij}\, l^{(n)}_j = \mu_n\, l^{(n)}_i,
\ee
with $n=0,\dots,N-1$, $\mu_0=1$, and $l^{(0)}_i$ constant. In the limit of a large and dense data set, the eigenvectors
$l^{(n)}_i$ converge to the eigenfunctions of a diffusion operator, evaluated at the configurations
of the data set, and $\mu_n\simeq e^{-\lambda_n\epsilon}$. Which operator is obtained depends on the exponent
$\alpha$ and on the distribution from which the configurations are drawn~\cite{DMAP,Nadler2006}.
If the configurations are sampled from the equilibrium distribution $\pi(x)$ and $\alpha=1/2$, the
limiting operator is the adjoint of the FP operator~\eqref{HFPpi}, so that
$l^{(n)}_i\to L_n(q_i)$. If, instead, $\alpha=1$, the density of the configurations is divided out,
and the limiting operator is the Laplace--Beltrami operator of the manifold on which the
configurations lie, independently of how they were sampled.

In practice, the set of diffusion coordinates is truncated to a small number $m$, which provides
the dimensionality reduction. Starting from the first non-trivial eigenvector, $l^{(1)}$ (denoted
by $\psi_1$ in the main text and in the following sections),
coordinates are added one at a time: the next coordinate is the one with the largest eigenvalue
$\mu_n$ that is not a function of the coordinates already selected, as measured by the residual of
a local linear regression on them~\cite{dsilva2018}. The resulting coordinates parametrize a
low-dimensional projection of the intrinsic manifold; whether they also capture its slow dynamics
is tested a posteriori, e.g., by the lag test described in the main text.

\paragraph{Slow coordinates from VAMP.}
The selection above is geometric: the diffusion-map eigenvalues reflect the shape of the sampled
manifold, not the time scales of the dynamics on it. A dynamical criterion is provided by the
variational approach for Markov processes (VAMP)~\cite{Wu2020VAMP}, which identifies the
slowest linear combinations of a set of basis functions from time-lagged pairs of configurations.
We apply it to the $P$ leading diffusion coordinates, $\boldsymbol\chi(q)=(\psi_1(q),\ldots,\psi_P(q))$,
evaluated on all the pairs $(q_t,q_{t+\tau})$ of frames separated by the lag $\tau$ within the same
trajectory. With the instantaneous and time-lagged means, $\boldsymbol\mu_0$ and $\boldsymbol\mu_\tau$,
and the covariance matrices
\be
&&C_{00}=\langle \delta\boldsymbol\chi_t\,\delta\boldsymbol\chi_t^{\mathsf T}\rangle,\qquad
C_{\tau\tau}=\langle \delta\boldsymbol\chi_{t+\tau}\,\delta\boldsymbol\chi_{t+\tau}^{\mathsf T}\rangle, \nonumber\\
&&
C_{0\tau}=\langle \delta\boldsymbol\chi_t\,\delta\boldsymbol\chi_{t+\tau}^{\mathsf T}\rangle,
\ee
where $\delta\boldsymbol\chi_t=\boldsymbol\chi(q_t)-\boldsymbol\mu_0$ and
$\delta\boldsymbol\chi_{t+\tau}=\boldsymbol\chi(q_{t+\tau})-\boldsymbol\mu_\tau$, VAMP performs the singular
value decomposition of the matrix
\be
K_\tau = C_{00}^{-1/2}\,C_{0\tau}\,C_{\tau\tau}^{-1/2} = U\,\Sigma\, V^{\mathsf T},
\ee
an estimate of the Koopman operator of the process in the space spanned by the basis. The left
singular functions,
\be
f_i(q) = \big[\boldsymbol\chi(q)-\boldsymbol\mu_0\big]^{\mathsf T} C_{00}^{-1/2}\,\mathbf u_i ,
\ee
ordered by decreasing singular value $\sigma_i\le1$, are the slowest components representable in the
basis; $t_i=-\tau/\ln\sigma_i$ is the corresponding implied time scale, and
$1+\sum_i\sigma_i^2$ (the VAMP-2 score) measures how much of the slow dynamics a set of components
captures. For reversible dynamics sampled at equilibrium, VAMP reduces to time-lagged independent
component analysis (TICA)~\cite{Molgedey1994,PerezHernandez2013}; unlike TICA, it does not require the
initial configurations of the pairs to be drawn from the stationary distribution, since the
instantaneous and time-lagged statistics are estimated separately, and it therefore applies to
non-equilibrium data such as IMapD trajectories~\cite{Wu2020VAMP,Mardt2018}. The $m$ slowest
singular functions can be used as coordinates $\xi$, in place of $m$ selected eigenvectors; they
are then whitened and used in the inference as the eigenvectors are.

Two limitations are worth noting. First, VAMP can only identify slow functions that lie, at least
approximately, in the space spanned by $\psi_1,\ldots,\psi_P$ (the singular values and functions
are invariant under invertible linear transformations of the basis): a slow process represented
only by higher eigenvectors is missed if $P$ is too small, while increasing $P$ makes the
covariances noisier and $C_{00}$ worse conditioned; the stability of the slow components with
respect to $P$ is a simple check. Second, VAMP selects slow directions within the geometry defined
by the kernel distance, and cannot separate states that the distance does not distinguish. In
practice, the number of slow components is read from the singular values (a gap after the $m$-th
one) and from the stability of the implied time scales at the lags $\tau/2$, $\tau$, and $2\tau$;
time scales much longer than the trajectories are extrapolated from singular values close to one,
and can be used to rank the components, but not as rates.

\section{Intrinsic Map Dynamics (IMapD)}
\label{sec:imapd}

IMapD~\cite{IMAPD} explores the intrinsic manifold of a macromolecule by alternating short unbiased
MD trajectories with the construction of a diffusion map (DM) of all the configurations generated so
far. New trajectories are started both beyond the boundary of the explored region (exploration) and
inside it (exploitation), so that the sampling progressively extends into uncharted regions without
prescribing a reaction coordinate or resorting to a user-defined set of collective variables (CVs). The configurations are not distributed according to the
Gibbs distribution: the reconstruction of the equilibrium free energy from them is described in the main text.

Here we summarize the version of the algorithm used in this work, which includes the Polar Star
move introduced in Ref.~\cite{gTPS2}.

\paragraph{Initialization.}
The exploration starts from one or more seed structures of a known state. Since a DM requires a
minimum number of points, the first iteration consists of plain MD trajectories started from the
seeds, which yield the initial pool of configurations $\{\mathbf Q_i\}$, where
$\mathbf Q_i\in\mathbb R^{3N_a}$ and $N_a$ is the number of atoms.

\paragraph{Diffusion map and slow coordinates.}
At every iteration, the distance between configurations is the RMSD of the heavy atoms after optimal
superposition, $d_{ij}=\mathrm{RMSD}(\mathbf Q_i,\mathbf Q_j)$. When the pool exceeds a maximum
size, the DM is computed on a random subset of it, which always includes the boundary configurations
of the previous iteration. With the Gaussian kernel $k_{ij}=\exp(-d_{ij}^2/\epsilon)$ and the
normalization $\alpha=1$ described in Sec.~\ref{sec:dm}, we compute the leading $n_{\rm eig}=15$
non-trivial eigenvectors $\psi_k$ and eigenvalues $\mu_k$ of the DM Markov matrix. The bandwidth is
set from the local spacing of the data, $\epsilon=2\,\mathrm{median}_i\,d^2_{i,(k)}$, where
$d_{i,(k)}$ is the distance of configuration $i$ from its $k$-th nearest neighbor ($k=200$).

During the sampling, the number $m$ of coordinates in which the boundary is detected must be set
at each iteration, before any free energy is available. We use a heuristic: the dimension of the
explored region is estimated with the TWO-NN method~\cite{facco2017} on the DM embedding
$\{\mu_k^t\psi_k\}_{k=1}^{n_{\rm eig}}$, with diffusion time $t=2$, and smoothed over the last three
iterations. The estimate is used only once the DM contains at least 1000 points, since TWO-NN
overestimates the dimension on small samples. Its rounded value, bounded between $m_{\min}$ and
$m_{\max}$, sets $m$. This number concerns the sampling only: the number of coordinates of the
Bayesian analysis is chosen afterwards, as described in Sec.~\ref{sec:protocol}.
These are selected as in Sec.~\ref{sec:dm}: starting from $\psi_1$, the eigenvectors are scanned in order
of decreasing eigenvalue, and an eigenvector is added only if it is not a function of those already
selected, i.e., if its local-linear-regression residual on them exceeds $0.5$~\cite{dsilva2018}.
The selected coordinates are standardized (zero mean, unit variance); new configurations are mapped
onto them by the Nystr\"om extension~\cite{nystrom1930,coifman2006gh}.

\paragraph{Boundary of the explored region.}
The boundary of the explored region is identified with the vertices of the convex hull of the
configurations in the $m$ selected coordinates. Hull vertices are the configurations from which
exploration trajectories are launched.

\paragraph{Exploration: shooting beyond the boundary.}
For a boundary configuration $\mathbf Q_b$, we take its $n_{\rm nb}=5$ nearest neighbors in the
selected coordinates, superimpose them onto $\mathbf Q_b$, and compute their centroid $\mathbf Q_c$,
including $\mathbf Q_b$, and their principal components. The outward direction $\hat{\mathbf u}$ is
the projection of $\mathbf Q_b-\mathbf Q_c$ onto the plane of the two leading principal components,
normalized to unity: it points from the interior of the local neighborhood towards the boundary
configuration, along the dominant directions of structural variability. The target configuration is
\be\label{shoot}
\mathbf Y_b = \mathbf Q_b + c\,\sqrt{N_a}\;\hat{\mathbf u},
\ee
so that the parameter $c$ is the RMSD (in \AA) between the target and the boundary configuration.
The configuration $\mathbf Y_b$ is generally not physically viable: rigidly displacing all atoms
along a principal direction distorts bond lengths and creates steric clashes. In the original
IMapD~\cite{IMAPD}, $\mathbf Y_b$ is relaxed by energy minimization, which is numerically stable only
for small displacements, i.e., small values of $c$, and therefore makes the exploration slow.

\paragraph{Restriction of the shooting direction to the structured region.}
In the original IMapD, the principal components are computed on all the atoms entering the
representation of the configurations. In a protein, this choice is not optimal: disordered
segments, such as the terminal tails, undergo large-amplitude thermal fluctuations, which dominate the
variance of the local neighborhood of $\mathbf Q_b$. The leading principal components then describe
the motion of these segments, and the shooting move displaces them, without advancing the boundary
along the structural rearrangements of the folded region. For this reason, we compute the principal
components, and hence the direction $\hat{\mathbf u}$, only on the atoms of a chosen set of residues,
which excludes the unstructured parts of the chain. The configurations of the neighborhood are
superimposed onto $\mathbf Q_b$ before the analysis, as above; the components of $\hat{\mathbf u}$
on the atoms outside the selection are set to zero, so that these atoms are not displaced in
Eq.~\eqref{shoot}, and the Polar Star bias described below is likewise defined on the selected
residues only. The excluded segments are not constrained in any way: they are part of the system in
all the MD trajectories and relax freely around the new configuration of the structured region.

\paragraph{Exploration along the slowest VAMP directions.}
The principal components point along the directions of largest structural variability, which need
not be slow. Alternatively, the shooting direction can be taken along the slowest directions
identified by VAMP (Sec.~\ref{sec:dm}). At every iteration, the trajectories of the pool are rebuilt from the
frames they contributed, their frames are mapped onto the leading $P$ diffusion eigenvectors by the
Nystr\"om extension, and VAMP is computed at a lag $\tau$; the $n_{\rm s}$ slowest singular
functions $f_i$ define the slow subspace. For a boundary configuration, the outward direction in this
subspace is $\delta\boldsymbol\psi\propto\sum_{i=1}^{n_{\rm s}} \big[f_i(\mathbf Q_b)-\bar f_i\big]\,
\mathbf w_i/\sigma_{f_i}$, where $\bar f_i$ and $\sigma_{f_i}$ are the median and the standard deviation
of $f_i$ over the pool and $\mathbf w_i$ is the (normalized) direction of $f_i$ in the space of the
eigenvectors. It is mapped onto atomic displacements by a local linear model,
$\delta\mathbf Q = J\,\delta\boldsymbol\psi$, where the Jacobian $J$ is fitted by ridge regression of the
displacements of the superimposed neighbors of $\mathbf Q_b$ on their differences in diffusion
coordinates; the resulting direction replaces $\hat{\mathbf u}$ in Eq.~\eqref{shoot}. If the pool does
not contain enough time-lagged pairs, the principal-component direction is used. Since the slowest
VAMP functions are the directions along which the trajectories differ but barely move within their
length, this move pushes the exploration where it progresses most slowly by itself.

\paragraph{The Polar Star move.}
To advance the boundary with larger steps, we use the Polar Star scheme~\cite{gTPS2}: instead of
minimizing the energy of $\mathbf Y_b$, we use $\mathbf Y_b$ only to define a target, and reach a
viable configuration close to it by a short ratchet-and-pawl MD (rMD) simulation~\cite{rMD1,rMD2}
started from the boundary configuration $\mathbf Q_b$. The target is the contact map of $\mathbf Y_b$,
\be
C^0_{ij} = C_{ij}(\mathbf Y_b), \qquad
C_{ij}(\mathbf X)=\frac{1-(r_{ij}/r_0)^6}{1-(r_{ij}/r_0)^{10}},
\ee
where $r_{ij}$ is the distance between the C$_\alpha$ atoms of residues $i$ and $j$, with
$|i-j|\ge 3$, $r_0=7.5$~\AA, and $C_{ij}=0$ for $r_{ij}>12$~\AA. Among these pairs, we retain the
$N_c\le150$ pairs whose contacts differ most between $\mathbf Q_b$ and $\mathbf Y_b$. The progress
towards the target is measured by the collective variable
\be
z(\mathbf X) = \Big[\frac{1}{N_c}\sum_{(ij)}\big(C_{ij}(\mathbf X)-C^0_{ij}\big)^2\Big]^{1/2},
\ee
and the rMD biasing force acts only when the system moves back, away from the target:
\be
\mathbf F_i(\mathbf X,t) &=& -k_{\rm R}\,\nabla_i z(\mathbf X)\,\big[z(\mathbf X)-z_m(t)\big]\nonumber\\
&&\cdot \theta\big[z(\mathbf X)-z_m(t)\big],
\ee
where $z_m(t)$ is the minimum value of $z$ reached up to time $t$ and $\theta$ is the Heaviside
step function. Otherwise, the system evolves according to the unbiased dynamics. The bias is
implemented with PLUMED~\cite{PLUMED}. The ratchet constant $k_{\rm R}$ is set so that sliding back by
$10\%$ of the initial value $z(\mathbf Q_b)$ costs $5\,k_BT$. After relaxing the solvent around
$\mathbf Q_b$ by a short energy minimization, the rMD simulation is run for at most $50$~ps, and
stopped earlier once $z$ remains below $10\%$ of its initial value. The configuration with the
lowest $z$ is retained. Because the move is driven by the physical force field, with the bias acting
only on the progress along the contact map, it produces viable configurations even for large
displacements $c$. The name refers to the ancient navigation technique of steering towards a star,
a point outside the surface of the Earth, as the target lies outside the explored manifold.

\paragraph{Exploitation: balanced seeding inside the explored region.}
The remaining trajectories of each iteration are started from configurations inside the explored
region, chosen to cover it as uniformly as possible. The selected coordinates are divided into a grid
of cells, and each new starting point is taken in the occupied cell that has received the fewest
starting points so far, summed over all previous iterations. This seeding increases the number of
frame pairs, i.e., the statistics available for the inference, uniformly across the explored region,
including the sparsely visited transition regions.

\paragraph{Iteration.}
At each iteration, a fraction $f$ of the $N_{\rm traj}$ trajectories are exploration trajectories
started from Polar Star configurations, and the others are exploitation trajectories. The fraction
$f$ either is fixed, or decreases along the run from mostly exploration to mostly exploitation. All
trajectories are short unbiased MD simulations, preceded by an energy minimization, and all their
frames are stored. The frames are then used both to extend the pool, after which the DM is recomputed,
and as frame pairs for the inference described in the main text. To limit the cost of the DM, the
pool is trimmed to a maximum size by removing randomly chosen interior configurations, always
keeping the boundary configurations. The trajectory archive used for the inference is never trimmed.
The values of the parameters used in this work ($N_{\rm traj}$, trajectory length, saving interval,
$c$, $m_{\min}$, $m_{\max}$, number of iterations, schedule of $f$) are reported in
Table~\ref{tab:imapd}.

\begin{table}[!tbp]
\centering
\caption{Parameters of the IMapD simulation of Trp-cage. Upper part: settings of the algorithm.
Middle part: simulation settings. Lower part: supplementary exploitation run, started from the frames of the first run and performed with the same simulation settings. In some iterations, fewer than 40 trajectories were saved, so that the archives contain slightly fewer trajectories than the nominal number.}
\label{tab:imapd}
\footnotesize
\begin{tabular}{p{0.42\linewidth}p{0.52\linewidth}}
\hline
\multicolumn{2}{l}{\emph{Algorithm}}\\
\hline
DM distance                                  & heavy-atom RMSD after superposition\\
DM normalization $\alpha$                    & 1\\
bandwidth $\epsilon$                         & $\epsilon=2\,\mathrm{median}_i\,d^2_{i,(k)}$, $k=200$\\
eigenvectors computed $n_{\rm eig}$          & 15\\
maximum DM size                              & 2000 configurations\\
TWO-NN: diffusion time $t$, minimum DM size  & 2, 1000 configurations\\
non-redundancy threshold (LLR residual)      & 0.5\\
neighbors for the local PCA $n_{\rm nb}$     & 5\\
Polar Star: contact pairs $N_c$              & $\le 150$ (C$_\alpha$, $|i-j|\ge3$, $r_0=7.5$~\AA, cutoff 12~\AA)\\
Polar Star: ratchet constant $k_{\rm R}$     & back-slide by $10\%$ of $z(\mathbf Q_b)$ costs $5\,k_BT$\\
Polar Star: maximum duration, stop criterion & 50~ps, $z<0.1\,z(\mathbf Q_b)$\\
exploitation grid                            & $\simeq 2$ cumulative seeds per occupied cell\\
maximum pool size                            & 5000 configurations\\
\hline
\multicolumn{2}{l}{\emph{Trp-cage simulation}}\\
\hline
force field, water model                     & CHARMM36, TIP3P\\
temperature                                  & 290~K\\
integrator, time step, friction              & Langevin, 2~fs, 1~ps$^{-1}$\\
iterations       & 80\\
trajectories per iteration $N_{\rm traj}$    & 40\\
trajectory length, saving interval           & 200~ps, 1~ps\\
shooting distance $c$                        & 1.0\\
$m_{\min}$, $m_{\max}$                       & 2, 3\\
exploration fraction $f$                     & linearly decreasing from 1 to 0\\
trajectories, frames in the archive          & 3179, 635\,800\\
\hline
\multicolumn{2}{l}{\emph{Supplementary exploitation run}}\\
\hline
iterations, trajectories per iteration       & 40, 40 (exploitation only)\\
trajectory length, saving interval           & 200~ps, 1~ps\\
seeds                                        & uniform density of frames in the $m=3$ coordinates of the analysis\\
trajectories, frames in the archive          & 1591, 318\,200\\
\hline
\end{tabular}
\end{table}

\section{Likelihood of the displacements}
\label{sec:likelihood}

In this section, we derive the quadratic form of the log-likelihood, Eqs.~\eqref{M-eq:loglikq}--\eqref{M-eq:Ab} of the main text. For clarity, we first consider frames that are locally equilibrated at all ages, i.e., $\phi=0$ in Eq.~\eqref{M-eq:Feff}, for which the unknowns are the $K$ coefficients $c$ and the drift is that of Eq.~\eqref{M-eq:rp} with $c'=0$; the general case is treated in Sec.~\ref{sec:ageing}. We use the notation of the main text: $r_{p,a}=\xi^+_{p,a}-\xi_{p,a}$ is the displacement of pair $p$, $\mu_{p,a}$ the drift at its starting point, Eq.~\eqref{M-eq:rp}, $\Sigma_p=2\Delta t\,D_p$ its covariance, $G_{p,ak}$ the gradients of the basis functions, Eq.~\eqref{M-eq:Gak}, and $e_{p,a}$ the displacement corrected for the geometric drift, Eq.~\eqref{M-eq:ep}.

\paragraph{Factorization of the likelihood.}
The likelihood follows from the Markov property assumed in Eq.~\eqref{M-eq:gauss}. The probability of observing a trajectory, sampled at intervals $\Delta t$, factorizes into the probability of its first frame times the product of the short-time propagators of its consecutive pairs,
\be
P(\xi_0)\prod_n P_\xi(\xi_{n+1},\Delta t\,|\,\xi_n). \nonumber
\ee
The first factor is set by the IMapD protocol, which chooses where the trajectories start, and does not depend on the free energy; the propagators, conversely, are determined by $F$ and $D$ alone. This is why the non-equilibrium distribution of the starting points does not bias the inference, and why only non-overlapping pairs are used: they are exactly the consecutive factors of this product. As a function of the unknown coefficients $c$, the likelihood of the whole data set is therefore proportional to the product of the propagators of all the pairs,
\be
\mathcal L(c)=\prod_{p=1}^{N_{\rm p}}P_\xi(\xi^+_p,\Delta t\,|\,\xi_p),
\ee
and, since the propagators are the Gaussians of Eq.~\eqref{M-eq:rp},
\be
\ln\mathcal L(c) &=& -\frac12\sum_{p=1}^{N_{\rm p}}\ln\det\big(2\pi\Sigma_p\big)\nonumber\\
&&-\frac12\sum_{p=1}^{N_{\rm p}}\sum_{a,b=1}^{m}\big(r_{p,a}-\Delta t\,\mu_{p,a}\big)\,(\Sigma_p^{-1})_{ab}\nonumber\\
&&\qquad\qquad\times\big(r_{p,b}-\Delta t\,\mu_{p,b}\big). \label{eq:lnL_full}
\ee
Since $D$ is held fixed, the first sum does not depend on $c$. The second sum is the exponent of the Gaussians: for each pair it contains the residual $r_{p,a}-\Delta t\,\mu_{p,a}$, i.e., the difference between the observed displacement and the one predicted by the drift, which the model attributes to the thermal noise.

\paragraph{Quadratic form in the coefficients.}
By Eqs.~\eqref{M-eq:rp} and \eqref{M-eq:ep}, the residual is linear in the coefficients,
\be
r_{p,a}-\Delta t\,\mu_{p,a}&=&e_{p,a}\nonumber\\
&&+\Delta t\sum_{b=1}^{m}\sum_{k=1}^{K}D_{p,ab}\,G_{p,bk}\,c_k,
\ee
where $e_{p,a}$ depends only on the data. Inserting this expression into the exponent of Eq.~\eqref{eq:lnL_full} and using $\sum_{c}(\Sigma_p^{-1})_{ac}D_{p,cb}=\delta_{ab}/(2\Delta t)$, each pair contributes three terms:
\be
&&-\frac12\sum_{a,b}e_{p,a}(\Sigma_p^{-1})_{ab}\,e_{p,b}
\;-\;\frac12\sum_{a,k}e_{p,a}\,G_{p,ak}\,c_k \nonumber\\
&&-\;\frac{\Delta t}{4}\sum_{a,b,k,l}c_k\,G_{p,ak}\,D_{p,ab}\,G_{p,bl}\,c_l.
\ee
The first term does not depend on $c$, the second is linear and the third quadratic in the coefficients. Summing over the pairs, and collecting in a constant all the terms that do not depend on $c$ (the normalization of the Gaussians and the first term), one obtains
\be
\ln\mathcal L(c) &=& \sum_{k=1}^{K}h_k\,c_k - \frac12\sum_{k,l=1}^{K}c_k\,(A_{\mathcal L})_{kl}\,c_l\nonumber\\
&&+\,{\rm const},
\ee
with
\be
(A_{\mathcal L})_{kl} &=& \frac{\Delta t}{2}\sum_{p=1}^{N_{\rm p}}\sum_{a,b=1}^{m}G_{p,ak}\,D_{p,ab}\,G_{p,bl}, \nonumber\\
h_k &=& -\frac12\sum_{p=1}^{N_{\rm p}}\sum_{a=1}^{m}G_{p,ak}\,e_{p,a},
\ee
i.e., the blocks $A^{(0)}$ and $h^{(0)}$ of Eqs.~\eqref{M-eq:Ahat} and \eqref{M-eq:Ab} of the main text.

\section{Ageing of the trajectories}
\label{sec:ageing}

The fluctuation relation~\eqref{M-eq:split}, and hence the identification of the drift with the gradient of the free energy, requires that the starting configuration of each pair of frames be distributed according to the equilibrium conditional distribution within its slice of $\xi$. The first frames of a trajectory do not satisfy this condition in general: they keep memory of the configuration selected, or generated by shooting, by the sampling algorithm, until the degrees of freedom not resolved by $\xi$ have relaxed. In this section we give the details of the phenomenological model introduced in the main text to account for this effect, Eq.~\eqref{M-eq:Feff}, and derive the corresponding likelihood.

\paragraph{Model.}
Let $s_p$ be the age of pair $p$, i.e., the time elapsed between the start of its trajectory and its first frame. We assume that the displacement of the pair is distributed according to the age-dependent propagator of Eq.~\eqref{M-eq:gauss_age}, i.e., with the drift generated by the effective free energy of Eq.~\eqref{M-eq:Feff} and the same diffusion tensor $D(\xi)$ at all ages. Expanding the transient part on the basis of Eq.~\eqref{M-eq:Fbasis}, as in Eq.~\eqref{M-eq:phibasis}, the residual of each pair is
\be
r_{p,a}-\Delta t\,\mu_{p,a}&=&e_{p,a}+\Delta t\sum_{b=1}^{m}\sum_{k=1}^{K}D_{p,ab}\,G_{p,bk}\nonumber\\
&&\qquad\qquad\times\big(c_k+g_p\,c'_k\big),
\ee
with $g_p=e^{-s_p/\tau_h}$ and $e_{p,a}$ defined in Eq.~\eqref{M-eq:ep}. The likelihood is conditional on the starting point and on the age of each pair, so that, as in Sec.~\ref{sec:likelihood}, the distribution of the starting points does not enter.

\paragraph{Posterior.}
For a fixed $\tau_h$ the residual is linear in the $2K$ coefficients $\hat c=(c,c')$. Repeating the steps of Sec.~\ref{sec:likelihood}, each pair contributes to the exponent of the likelihood the terms found there, with $c_k$ replaced by $c_k+g_p\,c'_k$. The term linear in the coefficients thus acquires a factor $g_p$ when it multiplies $c'$, and the quadratic term a factor $g_p$ for each coefficient $c'$ it contains. Summing over the pairs, the log-likelihood is the quadratic form $\ln\mathcal L=\hat h^{\mathsf T}\hat c-\frac12\,\hat c^{\mathsf T}\hat A_{\mathcal L}\,\hat c+{\rm const}$, with the blocks $A^{(n)}$, $n=0,1,2$, and $h^{(n)}$, $n=0,1$, of Eqs.~\eqref{M-eq:Ahat} and \eqref{M-eq:Ab} of the main text. Both sets of coefficients are given the Gaussian prior of the main text, and the posterior is the Gaussian with $\hat A=\hat A_{\mathcal L}+\sigma_{\rm pr}^{-2}\,\mathbb I$: its mean solves the $2K\times2K$ linear system $\hat A\,\hat c^\star=\hat h$, and its samples are drawn as in Eq.~\eqref{M-eq:samples}. The diffusion tensor, the pairs and the basis are the same with and without the transient, and the additional cost is that of accumulating two more $K\times K$ matrices in the same pass over the pairs.

\paragraph{Relaxation time.}
The inference is repeated for a few values of $\tau_h$, and each is scored by the gain in the logarithm of the posterior probability at its maximum with respect to the inference without the transient,
\be
\Delta(\tau_h)=\frac12\,\hat h^{\mathsf T}\hat A^{-1}\hat h-\frac12\,h^{(0)\mathsf T}\big[A^{(0)}+\sigma_{\rm pr}^{-2}\mathbb I\big]^{-1}h^{(0)}\;\ge\;0. \label{eq:gain_age}
\ee
We retain the value of $\tau_h$ that maximizes $\Delta$. Since the model with the transient has twice as many coefficients, $\Delta$ is positive even if the frames are locally equilibrated at all ages: each additional coefficient determined by the data contributes about $1/2$ to it. The significance of the gain is therefore assessed with a permutation test, in which the inference is repeated after reassigning the ages $s_p$ at random among the pairs. This destroys any dependence of the displacements on the age, while the pairs, the basis, the diffusion tensor and the distribution of the ages are unchanged. A transient is detected only if $\Delta$ exceeds the gain of the permuted data by much more than its expected fluctuation, of the order of the square root of the number of additional coefficients; otherwise the inference without the transient is used. An application to Trp-cage is discussed in Sec.~\ref{sec:ageing_trp}.

\paragraph{Free energy and weights.}
The equilibrium free energy is the large-age limit of Eq.~\eqref{M-eq:Feff}, $\beta F(\xi)=\sum_kc^\star_k\,b_k(\xi)$, and the weights of the frames are those of Eq.~\eqref{M-eq:wxi}, computed from $F$ alone. The young frames, which are not yet equilibrated within their slice, are suppressed in the averages by the factor $a(s)=1-e^{-s/\tau_h}$ of Eq.~\eqref{M-eq:age_factor}, i.e., in proportion to the transient they still carry. This factor is a practical choice, not a consequence of the model, and it leaves in the averages of observables that are not functions of $\xi$ the residue of Eq.~\eqref{M-eq:eps_age}; the density in the denominator of the weights is computed with the same factor, so that the reweighted distribution of $\xi$ is $e^{-\beta F(\xi)}$ for any choice of $a(s)$, and only the distribution within the slices is affected. The function $\beta F+\phi$ describes instead the apparent landscape felt by the frames at the start of the trajectories.

\paragraph{Assumptions and limitations.}
The model describes the relaxation with a single time $\tau_h$, the same in all regions of the manifold, and represents the transient force as the gradient of a potential, with the same mobility as the thermodynamic force. When $\tau_h$ is comparable with the length of the trajectories, the transient has not decayed at their end, and $F$ relies on the exponential form of Eq.~\eqref{M-eq:Feff} to extrapolate to large ages; in this case trajectories longer than $\tau_h$ are needed for $F$ to be determined by the data alone. Finally, the model removes only the part of the deviation from local equilibrium that decays with the age. A deviation that persists over the whole length of the trajectories, e.g., one due to an unresolved coordinate that relaxes more slowly than they last, is not detected by this analysis, and remains a source of systematic error to be assessed with the lag test of Sec.~\ref{sec:diagnostics}.

\section{Relation to previous approaches}
\label{sec:related}

In this section, we discuss the analogies and the differences between the Bayesian reconstruction of the main text and two related approaches.

\paragraph{Bayesian inference of free energies and diffusion coefficients.}
Our reconstruction is closely related to the Bayesian approach introduced by Hummer~\cite{hummer2005}, in which the free energy and a position-dependent diffusion coefficient are inferred from the transitions observed in MD trajectories. The two schemes share the underlying model, a diffusive (Smoluchowski) dynamics along the coarse coordinate, and the property that only conditional transition probabilities enter the likelihood, so that short trajectories that are not started from the equilibrium distribution can be used, provided that their starting configurations are locally equilibrated. They differ in three respects. First, in Ref.~\cite{hummer2005} the coordinate is one-dimensional and chosen in advance, whereas here the coordinates are identified from the data and the inference is performed in several dimensions, with a diffusion tensor $D(\xi)$. Second, in Ref.~\cite{hummer2005} the coordinate is discretized, the propagator of the diffusive model is computed exactly at the lag time of the analysis, and the free energy and the diffusion coefficient are inferred jointly, by sampling the posterior with a Monte Carlo procedure. Here we use the short-time Gaussian form of the propagator, Eq.~\eqref{M-eq:gauss} of the main text, and estimate the diffusion tensor beforehand: the likelihood is then quadratic in the coefficients of a smooth basis (Sec.~\ref{sec:likelihood}), and the posterior is an explicit Gaussian, obtained by solving a linear system. This makes the inference feasible in several dimensions and with hundreds of thousands of frame pairs; the price is that the lag must be short enough for the Gaussian form to hold, and that the uncertainty of $D(\xi)$ is not propagated into the posterior of $F(\xi)$. Third, the data of Ref.~\cite{hummer2005} are equilibrium trajectories, or short replica simulations initialized along the chosen coordinate, while here the starting points are generated by IMapD, which explores the intrinsic manifold without prior knowledge of the relevant coordinates. We note that the use of short-time propagators, the expansion of the free energy and of the diffusion coefficient on smooth functions, and the extension to several dimensions were indicated in Ref.~\cite{hummer2005} as possible developments.

\paragraph{Learning effective stochastic differential equations.}
More recently, the same Gaussian likelihood of pairs of snapshots, based on the Euler--Maruyama scheme, has been used to learn the drift and the diffusivity of effective stochastic differential equations with neural networks, also in diffusion-map coordinates~\cite{dietrich2021sde}. In that approach the drift is an unconstrained function, and the equilibrium distribution is not addressed. Here the drift derives from a free energy through Eq.~\eqref{M-eq:driftxi} of the main text, which enforces detailed balance and gives access to the equilibrium distribution; moreover, since the model is linear in the coefficients of the free energy, the inference yields its posterior uncertainty in closed form.

\section{Validation on model systems}
\label{sec:validation}

Before applying the method to the proteins discussed in the main text, we tested it on model systems of increasing complexity, each designed to probe one aspect of the theory and of its implementation in isolation from the others. These tests also led to the simulation protocol and to the diagnostics summarized in Sec.~\ref{sec:protocoldiag}.

\subsection{Illustration of the Bayesian reconstruction}
\label{sec:bayes_illustration}
\begin{figure*}[t]
\includegraphics[width=\textwidth]{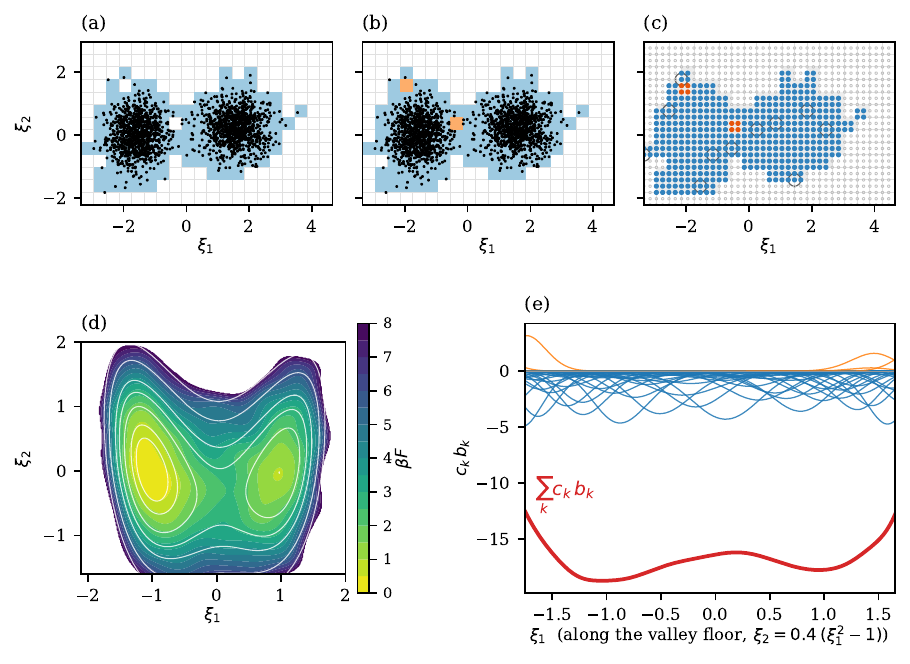}
\caption{Bayesian reconstruction. (a)--(c) Construction of the basis, illustrated on a two-dimensional set of frames with two densely sampled basins and a sparsely sampled barrier region. (a) Cells of side $2s$ containing at least one frame are marked as occupied (blue). (b) Empty cells enclosed by occupied ones are also marked as occupied (orange). (c) Gaussian basis functions are centered on the nodes of a grid with spacing $s$ that fall in occupied cells (filled symbols; orange: nodes in the filled cells), while the other nodes are discarded (open symbols); circles of radius $s$ show the width of some of the basis functions. (d) Free energy inferred from the pairs of consecutive frames of the IMapD trajectories of Fig.~\ref{M-fig:imapd}(a) of the main text, by solving the linear system~\eqref{M-eq:linsys} of the main text; white contours: exact $\beta U$. (e) Along the valley floor, $\xi_2=0.4\,(\xi_1^2-1)$: the Gaussian terms $c_k b_k$ of Eq.~\eqref{M-eq:Fbasis} of the main text (thin lines; orange: $c_k>0$, blue: $c_k<0$) and their sum (thick red line), i.e., the inferred $\beta F$. Since neighboring Gaussians overlap, each point receives contributions from several terms. Only differences of $\beta F$ are determined by the data; the overall level of the sum, here negative, is set by the prior, and is irrelevant [in (d), $\beta F$ is shifted so that its minimum is zero].}
\label{fig:bayes}
\end{figure*}

Figure~\ref{fig:bayes} illustrates the Bayesian reconstruction of the main text on the two-dimensional
model of Fig.~\ref{M-fig:imapd}(a) of the main text. Panels (a)--(c) show how the Gaussian basis is
built on the region visited by the data, including the cells that fill the holes inside it; panels (d)
and (e) show the free energy inferred from the pairs of consecutive frames of the IMapD trajectories,
and how it results from the optimal linear combination of the Gaussian terms.

\subsection{One-dimensional double well} \label{sec:1d}

We first tested the Bayesian inference of the free energy on a simple one-dimensional toy system, to exclude the errors associated with the dimensionality reduction, with the integration of the stochastic equation of motion, and with finite statistics.

We consider the tilted double well
\be
\beta U(x) = \frac{u_0}{2}\,(x^2-1)^2 + 0.5\,x, \qquad D_0=1, \label{eq:toy1d}
\ee
with $u_0=4$, i.e., a barrier of $2\,k_BT$. The basins $A$ ($x<0$) and $B$ ($x>0$) have populations $\ln(p_A/p_B)=0.867$, and the slowest relaxation rate is $\lambda_1=0.491$.

To mimic the data produced by an adaptive sampling scheme, we consider $N$ starting configurations, from each of which $M$ short trajectories of length $\Delta t$ are run. In practice, however, no integration is actually performed: the transition probability $P(y,\Delta t|x)$ was computed exactly, by diagonalizing a master-equation discretization of the FP operator on a grid with spacing $2\times10^{-3}$, and the end points of the $M$ trajectories were drawn from it, so that the data are statistically identical to those of $M$ exact short trajectories, without integration errors.

Since the Gaussian likelihood depends on the data only through the number of pairs starting at each configuration $x$ and the sums of their displacements and squared displacements, the limit of infinite data is obtained by replacing these sums with $M$ times the exact moments of the propagator,
\be
\langle\Delta x\rangle_x &=& \int dy\,P(y,\Delta t|x)\,(y-x),\\
\langle\Delta x^2\rangle_x &=& \int dy\,P(y,\Delta t|x)\,(y-x)^2,
\ee
for $M\to\infty$. This limit is free of statistical errors, and isolates the systematic error of the method. The free energy was represented with Gaussian basis functions of width $0.15$ on a grid of spacing $0.15$, and inferred with a position-dependent $D(x)$, including the term $dD/dx$ in the drift.

\paragraph{Systematic error.}
In the limit of infinite data, i.e., with the exact first two moments of the displacements, computed from the exact propagator for $N=201$ starting configurations on a regular grid, we compared two forms of the likelihood of a pair $(x,x')$. First, we used the conventional Onsager--Machlup expression with constant diffusion coefficient,
\be
\ln P_{\rm a}(x'|x) = -\frac{\big[x'-x+\beta D\Delta t\,F'(x)\big]^2}{4D\Delta t}+{\rm const}, \label{eq:likeA}
\ee
in which the free energy enters only through its gradient at the starting point of the pair.
Next, we generalized the Gaussian form to include a position-dependent diffusion coefficient and the corresponding It\^o drift,
\be
\ln P_{\rm b}(x'|x) &=& -\frac{\big[x'-x-\Delta t\,\big(D'(x)-\beta D(x)F'(x)\big)\big]^2}{4D(x)\Delta t}\nonumber\\
&&-\frac12\ln D(x)+{\rm const}. \label{eq:likeC}
\ee
In Eq.~\eqref{eq:likeA}, the constant $D$ is estimated from the residuals of the displacements around the drift; in Eq.~\eqref{eq:likeC}, $D(x)$ is expanded on the same basis as $F$ and fitted to the local variance of the residuals.

With the position-dependent diffusion coefficient, Eq.~\eqref{eq:likeC}, the method yields $\ln(p_A/p_B)=0.870$, $0.882$, and $0.967$ for $\Delta t=2.5\times10^{-3}$, $10^{-2}$, and $4\times10^{-2}$, respectively, to be compared with the exact value $0.867$.
With a constant diffusion coefficient, Eq.~\eqref{eq:likeA}, the same data yield $0.918$, $1.031$, and $1.222$. The discrepancy is explained by the fact that, in the stiff regions of the potential, the confinement of the motion within $\Delta t$ reduces the apparent diffusion coefficient, down to $D(x)\simeq0.4$ in the wells for $\Delta t=4\times10^{-2}$. A position-dependent $D(x)$ absorbs this effect, while $F$ remains essentially independent of the resolution, as expected for a running coupling.

The systematic error obtained with a constant diffusion coefficient does not originate from the pre-point form of Eq.~\eqref{eq:likeA}. With the same constant $D$, a likelihood in which the free energy enters through the antisymmetric term $-\beta[F(x')-F(x)]/2$ [cf. Eq.~\eqref{M-eq:split} of the main text] gives $\ln(p_A/p_B)=0.921$, $1.042$, and $1.255$ for the three values of $\Delta t$, within $0.03$ of the results of Eq.~\eqref{eq:likeA}: the error is removed by the position dependence of the diffusion coefficient, not by a more accurate discretization of the propagator.

\begin{figure}[t]
\includegraphics[width=\columnwidth]{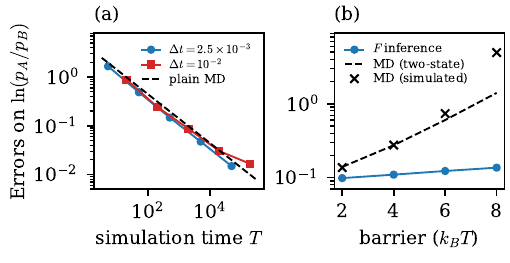}
\caption{One-dimensional double well~\eqref{eq:toy1d}. (a) Error of $\ln(p_A/p_B)$ as a function of the aggregate simulation time, for two resolutions $\Delta t$ (symbols), compared with plain MD (dashed line, two-state estimate). (b) Error at fixed aggregate simulation time $T\simeq10^3$ as a function of the barrier height (symbols), compared with plain MD from the two-state estimate (dashed line) and from simulated trajectories (crosses).}
\label{fig:1d}
\end{figure}

\paragraph{Statistical errors.}
Figure~\ref{fig:1d}(a) shows the error on $\ln(p_A/p_B)$ as a function of the aggregate simulation time $T=NM\Delta t$, for $N=201$ and 100 independent replicas, together with the error of a single plain MD trajectory of length $T$. The error decreases as $T^{-1/2}$, is essentially independent of $\Delta t$, and is slightly smaller than that of plain MD, until it becomes comparable with the systematic error (for $\Delta t=10^{-2}$ and $T=2\times10^5$, the error is $0.017$, of which $0.014$ is systematic, against $0.010$ for plain MD). Its magnitude agrees with Eq.~\eqref{M-eq:varF2} of the main text: for a path of length $\ell\simeq2$ between the two minima, $(2\ell^2/DT)^{1/2}=0.040$ for $T=5025$, against the measured $0.047$.

\paragraph{Positions of the configurations.}
With infinite data, $N$ configurations at random, uniformly distributed positions give the same result as a regular grid, within $10^{-4}$, for $N$ between $80$ and $3200$; with finite data ($N=201$, $M=10^4$), random and regular placements give the same statistical error, $0.050$ and $0.049$. The only requirement is coverage: for $N\le40$, gaps wider than the basis functions occur, and the free-energy difference across a gap is not determined by the data.

\paragraph{Dependence on the barrier height.}
Figure~\ref{fig:1d}(b) compares the error with that of plain MD at fixed aggregate simulation time, $T\simeq10^3$, for $u_0=4$, $8$, $12$, and $16$, i.e., barriers of $2$, $4$, $6$, and $8\,k_BT$, and $\lambda_1=0.491$, $0.131$, $0.0275$, and $0.0051$. For plain MD, we report both the two-state estimate $[2/(\lambda_1Tp_Ap_B)]^{1/2}$ (dashed line) and the error of 40 simulated trajectories started from equilibrium (crosses). 

The error of our construction grows only from $0.10$ to $0.14$, whereas that of plain MD grows from $0.14$ to $1.4$ (two-state estimate) and to $4.9$ (MD simulation). As anticipated by Eq.~\eqref{M-eq:varF2} of the main text, the computational gain grows exponentially with the barrier height.

\subsection{Ten-dimensional model with a curved slow manifold}
\label{sec:10d}

This toy model tests the projection onto the diffusion coordinates in a setting where the slow coordinates and the equilibrium distribution are known. It was used to identify the difficulties that arise in a high-dimensional configuration space, and to develop the protocol and the diagnostics of Sec.~\ref{sec:protocoldiag}.

\paragraph{Model.}
We consider the overdamped dynamics ($D_0=1$, time step $10^{-4}$, frames saved every $2.5\times10^{-3}$) of a point $q=(x_1,x_2,y_1,\ldots,y_8)$ in the potential
\be\label{U10}
\beta U(q) &=& U_1(x_1) + \frac{k_1}{2}\,x_2^2 \nonumber\\
&&+ \frac{k_2}{2}\sum_{j=1}^{8}\big[y_j-f_j(x_1,x_2)\big]^2, \label{eq:U10d}\\
U_1(x_1) &=& \alpha_1\,(x_1^2-1)^2+\alpha_2\,x_1, \nonumber\\
f_j(x_1,x_2) &=& A_j\sin(W_jx_1+P_j)+B_jx_2^2 \nonumber\\
&&+k_3\,x_2\cos(W_jx_1), \nonumber
\ee
with the parameters of Table~\ref{tab:params10d}. The slow dynamics takes place on the curved two-dimensional manifold defined by the functions $f_j$, around which the stiff coordinates $y_j$ fluctuate with amplitude $k_2^{-1/2}=0.1$ and relax in a time $1/k_2=10^{-2}$. Since the Gaussian integral over the $y_j$ does not depend on $(x_1,x_2)$, the marginal distribution of the slow coordinates is exactly $p(x_1,x_2)\propto e^{-U_1(x_1)-k_1x_2^2/2}$, and the populations of the basins $A$ ($x_1<0$) and $B$ ($x_1>0$) are those of the one-dimensional model of Sec.~\ref{sec:1d}, $\ln(p_A/p_B)=0.867$.

\begin{figure}[t]
\includegraphics[width=\columnwidth]{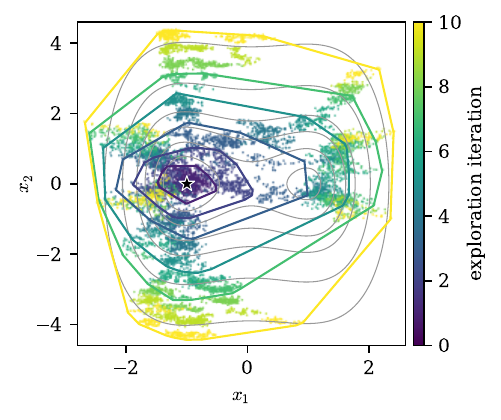}
\caption{Expansion of the explored region during the exploration stage of dataset 1, in the plane of the slow coordinates. Frames are colored by the iteration at which they were added, and lines mark the boundary (convex hull) of the explored region after iterations 1, 2, 3, 5, 7, and 10; the star is the initial configuration, in basin $A$. Gray lines are contours of $\beta U$ at $1$, $3$, $6$, $10$, $20$, and $40$.}
\label{fig:explore}
\end{figure}

\paragraph{Sampling and analysis.}
The datasets were generated by an IMapD-like protocol (Sec.~\ref{sec:imapd}) starting from a configuration in basin $A$: 10 exploration iterations, in which trajectories of 20 frames are shot beyond the boundary of the visited region, followed by 10 exploitation iterations of 40 trajectories of 100 frames, started uniformly over the occupied region. To separate the errors of the projection from those of the exploration, the boundary was defined in the plane of the true slow coordinates $(x_1,x_2)$. The explored region reaches basin $B$ after about four iterations, and extends well beyond the thermally accessible region, up to $|x_2|\simeq4.4$ (Fig.~\ref{fig:explore}). The analysis uses the exploitation trajectories. The diffusion map was built with the $\alpha=1$ normalization on 2500 frames, with the bandwidth rule of Sec.~\ref{sec:imapd}, and extended to all the frames by the Nystr\"om formula, Eq.~\eqref{M-eq:nystrom} of the main text. The free energy was inferred from non-overlapping pairs at the lag $\Delta t=10^{-2}$ (four frames), longer than the relaxation time of the stiff coordinates, which gives $9600$ pairs, with basis functions of width $s=0.3$; the frames were reweighted according to Eq.~\eqref{M-eq:wxi} of the main text, which excluded about $0.8\%$ of them, at the edge of the sampled region.

\begin{figure*}[t!]
\includegraphics[width=\textwidth]{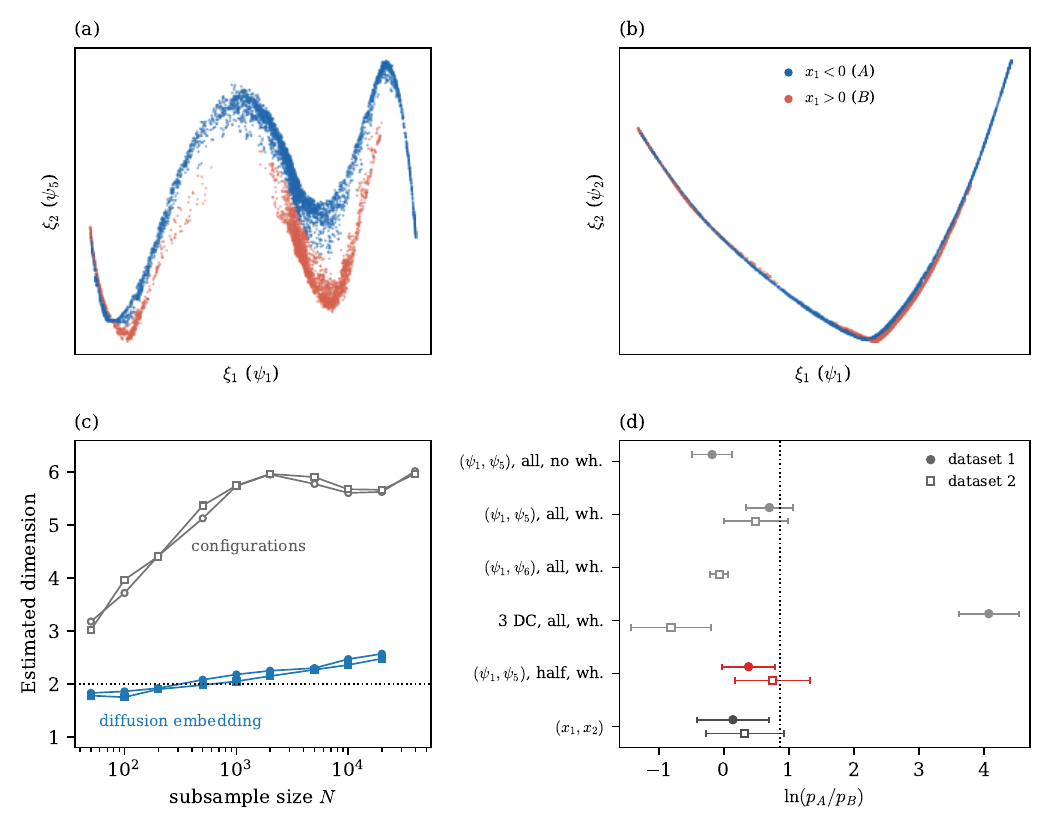}
\caption{Ten-dimensional model~\eqref{eq:U10d}. (a), (b) Whitened diffusion coordinates of dataset 2, from the diffusion map built on all the frames, colored by basin ($x_1<0$, blue; $x_1>0$, red): (a) the faithful pair $(\psi_1,\psi_5)$ separates the two basins; (b) the pair $(\psi_1,\psi_6)$ returned by the non-redundancy criterion does not. (c) TWO-NN estimate of the intrinsic dimension versus the subsample size, for the configurations (gray, open symbols) and for the diffusion embedding with $t=1$ (blue, filled symbols), for datasets 1 (circles) and 2 (squares); the dotted line marks the dimension of the slow manifold. (d) $\ln(p_A/p_B)$ for the variants of Table~\ref{tab:10d}; the dotted line is the exact value.}
\label{fig:10d}
\end{figure*}

\paragraph{Choice of the diffusion coordinates.}
The ordering of the diffusion-map eigenvalues does not identify the slow coordinates. In the diffusion maps of the two datasets, $\psi_1$ follows $x_2$, $\psi_2$--$\psi_4$ are harmonics of it, and $x_1$ appears only in $\psi_5$; the eigenvalues decay smoothly, without a gap that would indicate the dimension. The coordinates were therefore identified in two steps. The number of coordinates was obtained from the TWO-NN estimator~\cite{facco2017} applied to the diffusion embedding, which yields $1.9$--$2.3$ for subsamples of $200$--$5000$ points and diffusion times $t=1$--$4$ [Fig.~\ref{fig:10d}(c)]. Applied to the ten-dimensional configurations, instead, the estimate grows from $3$ to $6$ without a plateau: the stiff fluctuations are genuine directions from a geometric point of view, while the relevant notion is dynamical, i.e., the directions that are not equilibrated within $\Delta t$, and the diffusion map suppresses the fast ones. The second coordinate was then selected as the first eigenvector whose local linear regression on $\psi_1$ leaves a residual larger than $0.5$~\cite{dsilva2018}, which returns $\psi_5$, except in the all-frames map of dataset 2, where it returns $\psi_6$.

\paragraph{Results.}
Table~\ref{tab:10d} and Fig.~\ref{fig:10d}(d) report $\ln(p_A/p_B)$ for the different choices. Without whitening, the fitted diffusion tensor is strongly anisotropic (median ratio between its largest and smallest eigenvalues of $56$ and $73$), the isotropic basis resolves the free energy too coarsely along the double-well direction, and the results are off by up to three standard deviations. With the faithful pair $(\psi_1,\psi_5)$ and whitening, the populations are recovered within $1.2$ and $0.2$ posterior standard deviations, with the diffusion map built on all the frames or on the second half of each trajectory, and with an accuracy comparable to that obtained in the true coordinates $(x_1,x_2)$. Three coordinates make the diffusion tensor nearly singular, since there is almost no diffusion across the slow manifold, and yield strongly biased results. The unfaithful pair $(\psi_1,\psi_6)$ is the most instructive case: its posterior standard deviation is the smallest of all the variants ($0.14$), and its anisotropy is similar to that of the faithful pair ($20$ against $16$), yet the result is wrong. It is detected by the lag test: at lags of $4$, $8$, and $16$ frames, it yields $-0.07$, $0.45$, and $0.51$, a drift of several standard deviations, while the faithful pair remains within its uncertainty.

\begin{figure}[t]
\includegraphics[width=\columnwidth]{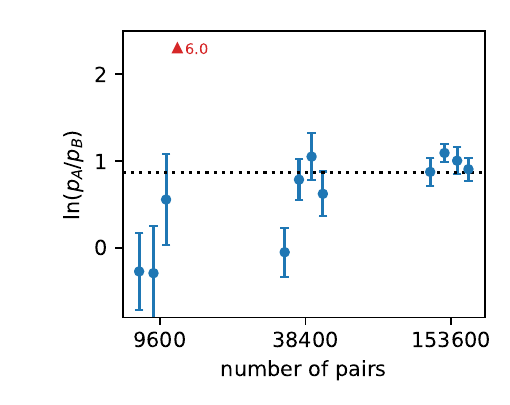}
\caption{Ten-dimensional model: $\ln(p_A/p_B)$ with posterior standard deviation versus the number of pairs, for four independent datasets per amount of data (offset horizontally), analyzed in the diffusion coordinates selected by the protocol. The red triangle marks a failed selection of the coordinates, flagged by the diagnostics (its value is off scale). The dotted line is the exact value.}
\label{fig:10d_stat}
\end{figure}

\paragraph{Accuracy versus statistics.}
To assess whether the residual errors are statistical, we repeated the test with four independent datasets for each of three amounts of data, obtained by multiplying the number of exploitation trajectories by $1$, $4$, and $16$ ($9600$, $38400$, and $153600$ pairs), and analyzed them with the protocol of Sec.~\ref{sec:protocol}, without using any information on the true coordinates. Since these datasets were generated with an independent implementation of the exploration, the eigenvector selected as second coordinate differs from that of the two datasets above ($\psi_2$--$\psi_4$ instead of $\psi_5$); in all cases but one, the selected pair is faithful ($R^2\ge0.99$ for both slow coordinates). The results are shown in Fig.~\ref{fig:10d_stat}. Averaged over the datasets, $\ln(p_A/p_B)=0.00$, $0.60$, and $0.97$ for the three amounts of data, while the posterior standard deviation decreases as $N_{\rm p}^{-1/2}$, from about $0.47$ to $0.14$: the error is dominated by a bias that decreases with the statistics, rather than by a systematic error of the method. With $153600$ pairs, all four datasets agree with the exact value within their error bars (root-mean-square deviation of $1.2$ posterior standard deviations), while with fewer pairs the error bars underestimate the actual error. Reweighting the same frames with the exact free energy gives $0.86$--$0.89$ for every dataset, which shows that the sampling and the reweighting are unbiased, and that the error originates from the inferred free energy, presumably from its limited resolution in the sparsely sampled barrier region. Finally, one of the smallest datasets yielded $5.96\pm0.41$, with an error bar that gives no warning. This is the dataset whose selected pair is least faithful ($R^2=0.97$ for $x_1$), and the failure is flagged by three of the diagnostics of Sec.~\ref{sec:diagnostics}: the lag test drifts by about $3$ between lags $4$ and $16$, i.e., by seven standard deviations; the lower bound on the eigenvalues of the diffusion tensor is active at $42\%$ of the pairs; and the anisotropy of the diffusion tensor, $25$, is above the range of the other datasets.

In summary, with faithful, non-redundant, and whitened diffusion coordinates, the equilibrium populations are recovered from IMapD-like data without any knowledge of the slow coordinates, with an accuracy that improves with the amount of data; unfaithful projections are not revealed by the posterior uncertainty, but by the lag test and by the diffusion tensor.

\begin{table}[tb]
\small\setlength{\tabcolsep}{3pt}
\caption{Parameters of the ten-dimensional model, Eq.~\eqref{U10}, and of its dynamics. The potential energy is in units of $k_BT$.}
\label{tab:params10d}
\begin{tabular}{l|l|l}
\hline
\multicolumn{3}{l}{\emph{Slow coordinates}} \\
$\alpha_1$ & 2 & double-well height (barrier $\simeq2\,k_BT$) \\
$\alpha_2$ & 0.5 & tilt of the double well \\
$k_1$ & 5 & stiffness of $x_2$ \\
\hline
\multicolumn{3}{l}{\emph{Stiff coordinates}} \\
$k_2$ & 100 & stiffness of $y_j$ about the manifold \\
$k_3$ & 0.12 & coupling $x_2\cos(W_jx_1)$ in $f_j$ \\
\hline
\multicolumn{3}{l}{\emph{Dynamics}} \\
$D_0$ & 1 & diffusion coefficient \\
$\delta t$ & $10^{-4}$ & integration time step \\
$\tau_{\rm s}$ & $2.5\times10^{-3}$ & interval between saved frames \\
\hline
\end{tabular}

\vspace{2mm}
\begin{tabular}{c|cccccccc}
\hline
$j$ & 1 & 2 & 3 & 4 & 5 & 6 & 7 & 8 \\
\hline
$A_j$ & 0.32 & 0.24 & 0.28 & 0.20 & 0.16 & 0.24 & 0.20 & 0.28 \\
$W_j$ & 0.91 & 1.33 & 0.63 & 1.61 & 1.12 & 0.77 & 1.40 & 0.98 \\
$P_j$ & 0.0 & 1.1 & 2.0 & 0.5 & 2.7 & 1.6 & 0.3 & 2.2 \\
$B_j$ & 0.20 & $-0.16$ & 0.12 & 0.24 & $-0.20$ & 0.16 & $-0.12$ & 0.20 \\
\hline
\end{tabular}
\end{table}

\begin{table}[t]
\small
\begin{tabular}{l|c|c}
\hline
coordinates & dataset 1 & dataset 2 \\
\hline
($\psi_1,\psi_5$), all frames, no whit. & $-0.18\pm0.31$ & $1.33\pm0.39$ \\
($\psi_1,\psi_6$), all frames, whit. & -- & $-0.07\pm0.14$ \\
$(\psi_1,\psi_5,\psi_8)$, all frames, whit. & $4.07\pm0.46$ & -- \\
$(\psi_1,\psi_7,\psi_9)$, all frames, whit. & -- & $-0.81\pm0.61$ \\
 \textcolor{blue}{($\psi_1,\psi_5$), all frames, whit.} &\textcolor{blue}{ $0.70\pm0.36$} & \textcolor{blue}{$0.49\pm0.49$} \\
 \textcolor{red}{($\psi_1,\psi_5$), second half, whit.} &\textcolor{red}{ $0.38\pm0.41$} & \textcolor{red}{$0.75\pm0.58$} \\
$(x_1,x_2)$, all frames, whit. & $0.14\pm0.55$ & $0.32\pm0.60$\\
\hline
\end{tabular}
\caption{Ten-dimensional model~\eqref{eq:U10d}: $\ln(p_A/p_B)$ with posterior standard deviation for the two datasets of Fig.~\ref{fig:10d} (exact value: $0.867$). The non-redundancy criterion selects $\psi_5$, except for the all-frames map of dataset 2, where it selects $\psi_6$; empty entries correspond to choices that the criterion does not return for that dataset. ``All frames'' and ``second half'': diffusion map built on all the exploitation frames or on the second half of each trajectory. Basis functions of width $0.3$ ($0.4$ for three coordinates).}
\label{tab:10d}
\end{table}

\section{Protocol and internal diagnostics}
\label{sec:protocoldiag}

The tests of Sec.~\ref{sec:validation} identify the choices that are critical for the reconstruction. Here we summarize the resulting protocol, which is the one applied to the molecular systems, and the internal diagnostics on which a reconstruction is accepted or rejected.

\subsection{Protocol}
\label{sec:protocol}

\paragraph{Sampling with adaptive projection.}
In the ten-dimensional test, the boundary of the explored region was defined in the plane of the true slow coordinates, to separate the errors of the projection from those of the exploration. In general, neither the dimension of the slow manifold nor the relevant diffusion coordinates are known \emph{a priori}, and the projection must be recomputed at each iteration of the IMapD sampling: the number of coordinates is set by the TWO-NN estimate of the dimension, within preset bounds, and is followed by the selection of the non-redundant eigenvectors (see Sec.~\ref{sec:imapd}).

\paragraph{Balancing the starting points.}
The inference does not depend on the distribution of the starting points of the trajectories, because the likelihood is conditional on the initial configuration of each pair (Sec.~\ref{sec:likelihood}). The sampling density nevertheless enters the analysis in two places, where it is corrected for: the $\alpha=1$ normalization of the kernel divides it out of the diffusion coordinates (Sec.~\ref{sec:dm}), and the factor $1/\rho(\xi)$ divides it out of the weights, Eq.~\eqref{M-eq:wxi} of the main text. Both corrections are exact only asymptotically. The kernel sums that estimate the density in the diffusion map and the $k$-nearest-neighbor estimate of $\rho(\xi)$ assume that the density varies little over the kernel width and over the distance to the $k$-th neighbor, respectively, and their errors grow where the density changes rapidly. This is the situation produced by IMapD, in which the first iterations and the exploration trajectories concentrate many starting points near the initial structure, while the regions reached later are covered more sparsely.

To minimize this bias, the trajectories are downsampled before the final analysis. A preliminary analysis of all the data provides the $m$ coordinates, in which the first frame of each trajectory marks its starting point. The coordinates are divided into a grid of cells, and in each cell at most $C$ trajectories are retained, drawn at random; the others are discarded. We set $C$ to a few times the median number of starting points per occupied cell, so that the densely populated cells are thinned and the sparsely populated ones are left intact, and we verify that the results do not change, within the statistical errors, when $C$ is lowered to the median: a smaller $C$ gives a more uniform set, at the price of a larger statistical error. The diffusion map, the coordinates, $F(\xi)$, $D(\xi)$ and the weights are then recomputed from the retained trajectories only. Since trajectories are retained or discarded as a whole, and the choice depends only on their starting point, the retained set is a valid data set for the likelihood of Sec.~\ref{sec:likelihood}. The price is a larger statistical error, because part of the data is not used; the balanced seeding of the exploitation stage (Sec.~\ref{sec:imapd}) reduces the fraction of trajectories that must be discarded.

\paragraph{Diffusion map for the analysis.}
The diffusion map used for the inference is built with the $\alpha=1$ normalization (Sec.~\ref{sec:dm}) on a random subset of the frames, and extended to all the frames by the Nystr\"om formula, Eq.~\eqref{M-eq:nystrom} of the main text. It may be built on all the frames or on the second half of each trajectory: the two choices give equivalent results when the selected coordinates are faithful (Table~\ref{tab:10d}).

\paragraph{Number of coordinates.}
The number $m$ of coordinates of the analysis is a compromise. With too few coordinates, slow directions are left out of the projection and the projected dynamics is not Markovian at the lag $\Delta t$; with too many, the statistical resolution of the free energy degrades (Sec.~\ref{si:dimensionality}). The ordering and the spectrum of the diffusion map do not determine $m$: the leading eigenvectors may be harmonics of each other, and the eigenvalues decay without a gap. In practice, the analysis is repeated with consecutive values of $m$ and otherwise identical settings, and we retain the value that gives the weakest dependence of the results on the lag, provided that the statistical diagnostics of Sec.~\ref{sec:diagnostics} do not deteriorate. The TWO-NN estimate of the intrinsic dimension, applied to the diffusion embedding $\{\mu_k^t\psi_k\}$ (with $t\simeq2$--$4$) and not to the configurations, indicates where to start; it is meaningful only if it does not grow with the number of eigenvectors included in the embedding, nor appreciably with the size of the subsample. When the dimension of the slow manifold is well defined, as in the ten-dimensional test, the estimate gives it directly [Fig.~\ref{fig:10d}(c)].

\paragraph{Selection of the coordinates.}
Starting from $\psi_1$, the eigenvectors are added in diffusion-map order if their local-linear-regression residual on those already selected exceeds $0.5$~\cite{dsilva2018}, until $m$ coordinates are selected. Alternatively, the $m$ slowest VAMP singular functions of the leading diffusion coordinates (Sec.~\ref{sec:dm}) are used; the singular values and the implied time scales at several lags indicate how many slow components the data resolve.

\paragraph{Whitening.}
The selected coordinates are linearly whitened with the average diffusion tensor, Eq.~\eqref{M-eq:whiten} of the main text, so that the isotropic basis resolves the free energy equally well in all directions. Without whitening, the anisotropy of the diffusion tensor can bias the result by several posterior standard deviations (Table~\ref{tab:10d}).

\paragraph{Inference and reweighting.}
The free energy and the diffusion tensor are inferred as described in the main text, from non-overlapping pairs at a lag $\Delta t$ longer than the relaxation time of the fast degrees of freedom, and the frames are reweighted according to Eq.~\eqref{M-eq:wxi} of the main text, excluding those outside the region covered by the pairs. The reconstruction is accepted only if it passes the checks of Sec.~\ref{sec:diagnostics}; a failed check indicates which step must be revised: the lag $\Delta t$, the number $m$ of coordinates, or the choice among the candidate coordinates.

\subsection{Internal diagnostics}
\label{sec:diagnostics}

In applications to molecular systems, no reference result is available, and the quality of the reconstruction must be assessed from the data themselves. We rely on four diagnostics, which are computed by the analysis code and reported with every reconstruction (Table~\ref{tab:diagnostics}). The first detects the systematic error of the projection, the second tests whether the posterior uncertainty can be trusted, and the last two concern the resolution of the free energy and the reweighting. Their interpretation rests on the ten-dimensional test of Sec.~\ref{sec:10d} and on the tests of Sec.~\ref{si:dimensionality}.

\paragraph{Lag test.}
The free energy is inferred at several lags ($\Delta t$, $2\Delta t$, $4\Delta t$, \ldots) and compared at the sampled configurations, after removing the additive constant, or through a derived quantity such as a population. This is the test of the Chapman--Kolmogorov relation,
\begin{equation}
P_\xi(\xi',2\Delta t\,|\,\xi)=\int d\xi''\,P_\xi(\xi',\Delta t\,|\,\xi'')\,P_\xi(\xi'',\Delta t\,|\,\xi),
\label{eq:CK}
\end{equation}
where $P_\xi$ is the propagator of Eq.~\eqref{M-eq:Jxi} of the main text. This relation holds if the projected dynamics is Markovian at the lag $\Delta t$: the propagator at the longer lag is then fixed by the one at the shorter lag, and the free energies inferred from the two must coincide. Differences comparable with the posterior uncertainty indicate a consistent reconstruction; differences that decrease with the lag indicate that the lag of the analysis is too short; differences that grow with the lag signal slow directions missing from the coordinates, i.e., the systematic error of the projection. In the ten-dimensional model, this is the diagnostic that detects the unfaithful pair of coordinates.

\paragraph{Split-half test.}
The posterior standard deviation accounts for the statistical uncertainty of the coefficients for a given basis and a given $D(\xi)$, not for systematic errors. To test it, the trajectories are divided into two halves $A$ and $B$, which are analyzed independently. The data are split by trajectory, never by pair, because pairs from the same trajectory are correlated. For every frame,
\begin{equation}
z = \frac{\beta F_A(\xi) - \beta F_B(\xi) - \text{const}}{\sqrt{\sigma_A^2(\xi) + \sigma_B^2(\xi)}} ,
\label{eq:si_z}
\end{equation}
where $\sigma_{A,B}$ are the posterior standard deviations. If the error bars are correct, $z$ is distributed as $\mathcal N(0,1)$: its root mean square (RMS) is $1$, and $|z|>2$ for about $5\%$ of the frames. The code issues a warning when the RMS of $z$ exceeds $1.5$, or when $|z|>2$ for more than $15\%$ of the frames. Error bars that are too small for the observed spread signal a systematic error, typically a redundant or a fast coordinate. In this case the fitted diffusion tensor is usually not positive definite at a large fraction of the pairs (above about $20\%$), where its eigenvalues must be raised to a lower bound.

\paragraph{Resolution of the basis.}
This diagnostic reports the width $s$ of the Gaussian basis functions, in whitened units, and whether the maximum number $K_{\max}$ of functions was reached. When this cap is reached, the width is enlarged automatically, and the free energy is resolved only down to the scale $s$. This scale should be compared with that of the features of interest, e.g., the width of a barrier in whitened coordinates. A loss of resolution cannot be detected by tests that split the data: all the subsets share the same basis, so that features narrower than $s$ are missing from every fit in the same way.

\paragraph{Reweighting.}
This diagnostic reports the fraction of frames excluded because they lie outside the region covered by the pairs (about $1\%$ in the ten-dimensional model), and the effective sample size of the reweighted ensemble, $1/\sum_i w_i^2$ for normalized weights. A collapse of the effective sample size indicates that a few frames dominate the reweighted averages.

\begin{table}[tb]
\caption{Internal diagnostics of the reconstruction, with the values expected for a reliable reconstruction and the meaning of a failure.}
\label{tab:diagnostics}
\footnotesize
\begin{tabular}{p{0.24\linewidth}p{0.28\linewidth}p{0.38\linewidth}}
\hline
diagnostic & reliable & failure signals\\
\hline
lag test & change $\lesssim$ posterior s.d. & grows with the lag: missing slow direction; decreases: lag too short\\
split-half test & RMS $z\simeq1$ & RMS $z>1.5$: error bars too small (redundant or fast coordinate)\\
resolution of the basis & $s$ below the scale of the features of interest & cap $K_{\max}$ reached: resolution limited by the basis\\
reweighting & $\sim1\%$ excluded; effective sample size $>10\%$ of the frames & extrapolation; averages dominated by a few frames\\
\hline
\end{tabular}
\end{table}

\section{Cost of increasing the number of coordinates}
\label{si:dimensionality}

The free energy is inferred in a space of $m$ diffusion coordinates. In applications to
molecular systems, the usual concern is that $m$ is too small: slow directions are then left
out of the projection, the projected dynamics is not Markovian at the lag of the analysis,
and the results depend on the lag. This is detected by the lag test (main text and
Sec.~\ref{sec:diagnostics}). The natural remedy is to increase $m$. The purpose of this
section is to show that this remedy has a cost, which is the reason why the choice of $m$ is
a compromise and why a residual dependence on the lag cannot always be removed by adding
coordinates. This is what we found for Trp-cage: with $m=4$ the basis functions were
wider than with $m=3$, even with a larger $K_{\max}$, and the dependence of the populations
on the lag was stronger.

The likelihood itself is local, since each pair of frames
constrains the drift only at its starting point, but three steps of the analysis are
nonparametric estimates in $m$ dimensions and degrade as $m$ grows.

\begin{enumerate}
\item \emph{Basis for $\beta F$.} The Gaussian basis covers the occupied region with a
grid of spacing $s$, so the number of functions grows as $K \propto (L/s)^m$, where $L$
is the linear size of the region. With at most $K_{\max}$ functions, the width must grow
as $s \propto K_{\max}^{-1/m}$ once the cap is reached. The resolution is then set by
$K_{\max}$, not by the data.
\item \emph{Position-dependent diffusion tensor.} $D(\xi)$ is a ridge regression on the
same basis, with $K\,m(m+1)/2$ coefficients estimated from the same pairs.
\item \emph{Density in the weights.} The density $\rho(\xi)$ entering
$w_i \propto e^{-\beta F(\xi_i)}/\rho(\xi_i)$ is estimated from the distance $r_k$ to the
$k$-th neighbor, $\ln\rho = -m \ln r_k + \text{const}$. The bias of this estimate
decreases only as $(k/N)^{2/m}$.
\end{enumerate}

The danger as $m$ grows is therefore twofold: the estimate may become imprecise, which the
posterior reports, or it may become precise but wrong, which the posterior cannot report.

\begin{figure*}[t]
\centering
\includegraphics[width=\textwidth]{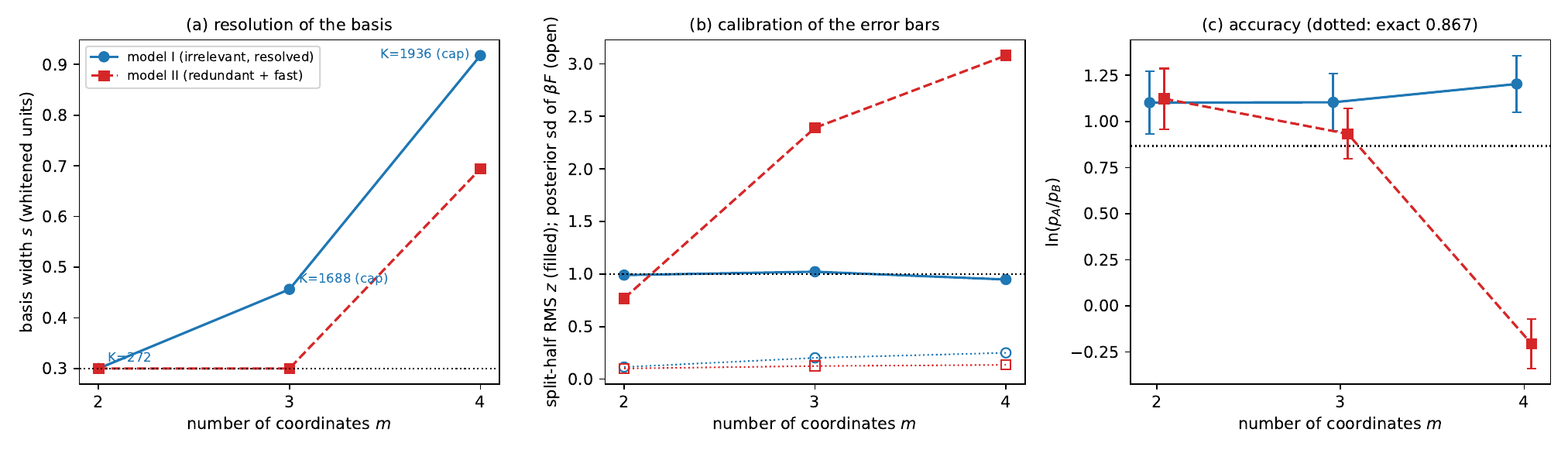}
\caption{Dependence of the diagnostics on the number of coordinates $m$, for model~I
(irrelevant, well-resolved coordinates; blue) and model~II (redundant and fast
coordinates; red).
(a) Basis width $s$; the dotted line is the initial width, and the labels give the
number of basis functions for model~I.
(b) RMS of the split-half statistic $z$ (filled symbols; $1$ for calibrated error bars)
and posterior standard deviation of $\beta F$ (open symbols).
(c) $\ln(p_A/p_B)$ with posterior standard deviations; dotted: exact value.}
\label{fig:si_dimdiag_vs_m}
\end{figure*}

We illustrate the two cases with two test models, and show that the diagnostics of
Sec.~\ref{sec:diagnostics} tell them apart without a reference result. The results are
summarized in Table~\ref{tab:si_dim} and Fig.~\ref{fig:si_dimdiag_vs_m}.

In both models, we assume overdamped Langevin dynamics with $\beta = 1$ and $D = 1$ in
ten dimensions, and a potential in the form:
\begin{equation}
\beta U = U_1(x_1) + \frac{5}{2}x_2^2 + \sum_{j=1}^{8}\frac{\kappa_j}{2}\,y_j^2 ,
\label{eq:si_dim_model}
\end{equation}
where $U_1(x) = 2(x^2-1)^2 + 0.5\,x$ is the one-dimensional potential of Eq.~\eqref{eq:toy1d}. The coordinates
are independent, so the marginal distribution of $x_1$, and hence
$\ln(p_A/p_B) = 0.867$ with $A = \{x_1<0\}$, is exact in every projection that contains
$x_1$. In each model, 600 trajectories of 120 frames were integrated with the Euler scheme
(time step $10^{-3}$, frames saved every $10$ steps, $\Delta t = 10^{-2}$). They start from
$x_1$ uniform in $[-1.8,1.8]$ and $x_2$ uniform in $[-1,1]$, so the ensemble is far from
equilibrium (unweighted estimate $\ln(p_A/p_B) = 0.23$ in model~I). The analysis used
Euclidean distances and the default settings: diffusion map on 2000 frames, initial basis
width $s_0 = 0.3$ in whitened units, $K_{\max} = 2000$, prior width $\sigma_{\mathrm{pr}} = 10$,
$k = 30$, lag $1$, and lag test at lags $2$ and $4$.

\paragraph{Model I: irrelevant, well-resolved coordinates.}
Here $\kappa_{1\ldots 4} = 3,\,3.5,\,4,\,4.5$ and $\kappa_{5\ldots 8} = 40$. The selected
diffusion coordinates are $\psi_1 \simeq x_1$ (correlation $1.00$),
$\psi_2 \simeq y_1$ ($0.96$), $\psi_3 \simeq y_2$ ($0.91$) and $\psi_4 \simeq y_3$
($0.92$). The relaxation times of $y_{1,2,3}$ ($0.22$--$0.33$) are much longer than the
largest lag ($0.04$). For every $m$ the projected dynamics is therefore Markovian and well resolved. The added coordinates are non-redundant, but they are statistically independent of $x_1$ and uncoupled from its dynamics: including them changes neither the exact value of $\ln(p_A/p_B)$ nor the Markovianity of the projection. Therefore, any degradation with $m$ is due to the dimensionality alone, not to the loss of Markovianity.

\paragraph{Model II: redundant and fast coordinates.}
Here all $\kappa_j = 40$ (relaxation time $0.025$, comparable to $\Delta t$). The selected
coordinates are $\psi_1 \simeq x_1$ and $\psi_2 \simeq x_2$. At $m=3$ the procedure
adds $\psi_8$, a nonlinear function of $(x_1, x_2)$ that is not recognized as redundant
by the local-linear-regression criterion at threshold $0.5$ (a cubic polynomial in $x_1$
and $x_2$ explains $94\%$ of its variance). At $m=4$ it adds $\psi_{10}$, which is
dominated by the fast coordinates ($55\%$ of its variance explained by $y_j$ and $y_j^2$).
This model represents what increasing $m$ often brings in practice: higher diffusion
coordinates are increasingly likely to be harmonics or nonlinear functions of those
already chosen, or fast directions. 

\begin{table*}[t]
\centering
\caption{Diagnostics of Sec.~\ref{sec:diagnostics} for the two test models. $K$: number of basis
functions (* = cap $K_{\max}=2000$ reached, width enlarged automatically).
$\sigma_{\beta F}$: posterior standard deviation of $\beta F$. RMS $z$: split-half test,
Eq.~\eqref{eq:si_z}, with the fraction of frames with $|z|>2$ in parentheses. Lag test: RMS change of
$\beta F$ between lags $1$ and $4$. Floored $D$: fraction of pairs at which an eigenvalue of the
diffusion tensor was raised to the lower bound. The values of $\beta F$ are compared on $5000$
frames resampled with the weights. Exact $\ln(p_A/p_B) = 0.867$.}
\label{tab:si_dim}
\small
\setlength{\tabcolsep}{4.5pt}
\begin{tabular}{l ccc ccc}
\toprule
 & \multicolumn{3}{c}{model I} & \multicolumn{3}{c}{model II} \\
\cmidrule(lr){2-4}\cmidrule(lr){5-7}
$m$ & 2 & 3 & 4 & 2 & 3 & 4 \\
\midrule
basis width $s$ ($K$)          & 0.30 (272) & 0.46 (1688*) & 0.92 (1936*) & 0.30 (212) & 0.30 (1120) & 0.69 (1180*) \\
$\sigma_{\beta F}$             & 0.11 & 0.20 & 0.25 & 0.10 & 0.12 & 0.14 \\
RMS $z$ ($|z|>2$)              & 0.99 (3\%) & 1.02 (5\%) & 0.95 (3\%) & 0.77 (2\%) & 2.39 (35\%) & 3.08 (44\%) \\
lag test                       & 0.16 & 0.36 & 0.26 & 0.20 & 1.50 & 1.28 \\
floored $D$                    & 0\% & 0\% & 1\% & 0\% & 40\% & 38\% \\
$\ln(p_A/p_B)$                 & $1.10\pm0.17$ & $1.10\pm0.15$ & $1.20\pm0.15$ & $1.12\pm0.16$ & $0.93\pm0.14$ & $-0.21\pm0.13$ \\
\bottomrule
\end{tabular}
\end{table*}

\paragraph{Too many coordinates: loss of resolution.}
In model~I, each added coordinate is legitimate: it is non-redundant, well resolved and
Markovian. The analysis nevertheless deteriorates, in the way anticipated above. From $m=3$ on,
the cap $K_{\max}$ is reached and the basis width grows from $0.30$ to $0.46$ and $0.92$
[Fig.~\ref{fig:si_dimdiag_vs_m}(a)], and the posterior standard deviation of $\beta F$ more than
doubles [open symbols in panel~(b)]. The error bars nevertheless remain honest: the split-half
statistic is calibrated at every $m$ (RMS $z = 0.95$--$1.02$), and the lag test does not grow. The
coarse observable $\ln(p_A/p_B)$ is insensitive to the loss of resolution: its posterior standard
deviation stays near $0.15$ [panel~(c)]. At $m=2$, both models give $\ln(p_A/p_B) \approx 1.1$,
$1.4$--$1.6$ posterior standard deviations above the exact value; this offset does not change from
$m=2$ to $m=3$ in model~I, so it is not related to the dimensionality.

\paragraph{Redundant and fast coordinates: loss of calibration.}
In model~II the failure is of a different kind. At $m=3$, the redundant coordinate makes $D(\xi)$
nearly singular, and it is floored at $40\%$ of the pairs. The posterior standard deviation hardly
changes ($0.10$ to $0.12$), but the two halves of the data disagree far beyond it (RMS $z = 2.4$,
with $35\%$ of the frames beyond $|z|=2$), and the lag test changes by $1.5$. $\ln(p_A/p_B)$ is still
correct within its error ($0.93\pm0.14$), but $\beta F$ as a function of the coordinates is not. At
$m=4$, the fast coordinate is added, and the result is precise but wrong: $\ln(p_A/p_B) =
-0.21\pm0.13$, eight standard deviations from the exact value. It is flagged by the split-half
test (RMS $z = 3.1$) and by the lag test.

\paragraph{Practical rule.}
The diagnostics separate two regimes. When the cap is reached and the posterior uncertainty grows
with $m$, while the split-half test stays calibrated, the results are trustworthy within their
error bars, at the resolution $s$; they can be improved with more trajectories, a larger
$K_{\max}$, or a smaller $m$. When RMS $z \gg 1$, usually together with a drifting lag test and a
large fraction of floored $D$ eigenvalues, the error bars underestimate the error, and $m$ or the
choice of coordinates must be changed. Combined with the lag test, which detects missing slow
directions, this gives a window for $m$: the appropriate choice is the largest $m$ for which the
split-half test remains calibrated and the basis width is below the scale of the features of
interest. Note that in model~I no warning is issued at $m=4$, even though the resolution has
degraded threefold: the split-half test flags error bars that are wrong, not error bars that are
wide, and the loss of resolution has to be read from the basis width.

\section{Path-similarity analysis of folding mechanisms}
\label{sec:pathsim}

To compare the folding mechanisms predicted by different methods, we use the path-similarity
analysis introduced in Ref.~\cite{tiana2012ratcheted} and later applied in the context of
Self-Consistent Path Sampling (SCPS)~\cite{SCPS} and in Ref.~\cite{Het-s}. Its idea is to characterize each folding path by the order in
which the native contacts are formed, and to compare ensembles of paths through the statistical
distribution of the similarity between pairs of paths, rather than through single representative
trajectories.

\paragraph{Order of contact formation.}
The native contacts are the pairs of C$_\alpha$ atoms of residues with $|i-j|\geq3$ whose distance
in the native structure is smaller than $7.5$~\AA. Let $N_c$ be their number. Along a folding path
$k$, the formation time $t_a(k)$ of contact $a$ is the first frame of the first stretch of at least
five consecutive frames in which the C$_\alpha$ distance is below the cutoff; the persistence
condition prevents transient, non-native encounters from being counted as formation events.
Contacts that are never formed are assigned $t_a(k)=\infty$. The order of formation is encoded in the
matrix~\cite{SCPS}
\be
M_{ab}(k)=\begin{cases}1 & t_a(k)<t_b(k)\\ 1/2 & t_a(k)=t_b(k)\\ 0 & t_a(k)>t_b(k)\end{cases}.
\label{eq:Mab}
\ee
Only the reactive part of each path is considered: the stretch between the last frame with
$Q<0.1$ and the first subsequent frame with $Q>0.9$, where $Q$ is the fraction of the native contacts
defined above that are formed.

\paragraph{Path similarity.}
The similarity between two paths $k$ and $k'$ is the fraction of contact pairs formed in the same order,
\be
s(k,k')&=&\frac{1}{N_c(N_c-1)}\nonumber\\
&&\times\sum_{a\neq b}\delta\big(M_{ab}(k)-M_{ab}(k')\big),
\label{eq:skk}
\ee
so that $s=1$ if all native contacts are formed in the same order in the two paths. Since
$M_{ba}=1-M_{ab}$, the sum can be restricted to $a<b$ with the normalization $2/[N_c(N_c-1)]$.
For two independent random orders of contact formation, $s$ takes small values, which provide the
reference for the absence of any mechanistic information~\cite{SCPS}.

\paragraph{Comparison of ensembles of paths.}
Folding is stochastic, and the paths of the same ensemble are not identical. The heterogeneity
of the reference mechanism (here, the folding events of the Anton trajectory~\cite{LL2011}) is
measured by the self-similarity distribution $P_{\rm A}(s)$, collected over all pairs of reference
paths. The cross-similarity distribution $P_{\rm R}(s)$ is collected over all pairs formed by a test
path (here, a folding path of the Langevin dynamics on the intrinsic manifold) and a reference path.
If the two methods generate the same mechanism, $P_{\rm R}(s)$ coincides with $P_{\rm A}(s)$; a systematic
difference shifts $P_{\rm R}(s)$ towards lower similarities~\cite{SCPS,Het-s}. The distance between the
two distributions is quantified by the Kullback--Leibler divergence
\be
D_{\rm KL}(P_{\rm A}\Vert P_{\rm R})=\sum_{n}P_{\rm A}(s_n)\,\log_2\frac{P_{\rm A}(s_n)}{P_{\rm R}(s_n)},
\label{eq:dkl}
\ee
computed from histograms of $s$ on $[0,1]$ (20 bins). To keep the divergence finite when a bin of
$P_{\rm R}$ is empty, half a count is added to every bin of both histograms (Krichevsky--Trofimov
estimator).

\paragraph{Reference values and errors.}
The value of $D_{\rm KL}$ is compared with two baselines, both computed with the same number of
paths. In the \emph{random-order} baseline, the test paths are replaced by random permutations of
the $N_c$ formation times, and $D_{\rm KL}(P_{\rm A}\Vert P_{\rm Rr})$ is averaged over 500 random
sets: this is the divergence of a test set without any information on the mechanism. In the
\emph{split-half} baseline, the reference paths are divided at random into two halves, and the
self-similarity of one half is compared with the cross-similarity between the two halves: this is
the divergence expected for a test set that is statistically indistinguishable from the reference,
which is not zero with a few tens of reference paths.
A test set whose $D_{\rm KL}$ is close to the split-half value and well below the random value
reproduces the reference mechanism within its intrinsic heterogeneity. Statistical errors are
estimated by bootstrap resampling of both the reference and the test paths (200 resamplings).
As a complementary, more direct comparison, we also report the Spearman correlation between the
consensus orders of contact formation (mean formation rank of each contact) in the two ensembles.

\paragraph{Remarks on the Langevin paths.}
The configurations along a Langevin path are frames of the IMapD data set selected according to
the position in the diffusion coordinates [Eq.~\eqref{M-eq:embed} of the main text], not a continuous
evolution in configuration space. The order of formation of the contacts is therefore resolved only
to the extent that it is encoded in the diffusion coordinates, while the remaining structural details
are drawn from the local equilibrium within the slices. The persistence criterion (five consecutive
frames) is applied to the paths of both methods.

\section{Loss of Markovianity: time scales and free-energy reconstruction}
\label{sec:markov}

The mean first-passage times of the folding and unfolding transitions of Trp-cage obtained by integrating the effective Langevin equation, Eq.~\eqref{M-eq:EM} of the main text, are almost three orders of magnitude shorter than those of the reference plain MD simulation. In this section, we discuss the origin of this discrepancy, we show why it does not affect the reconstruction of the free energy, and we argue that it has a minor effect on the order of the events along the folding pathways.

\subsection{Breaking of Markovianity}
We explain this discrepancy by the fact that the projected dynamics is not yet Markovian at the lag of the analysis, $\Delta t=2$~ps: the diffusion tensor inferred at this scale correctly describes the displacements over $2$~ps, but it is much larger than the one measured at longer lags, which controls the transport on long time scales. As discussed in the main text, $D(\xi)$ is a running coupling, which absorbs the motions that are not resolved at the scale $\Delta t$. Its dependence on the scale can be measured directly on the IMapD trajectories, by evaluating the second moments of the displacements, Eq.~\eqref{M-diffT}, at increasing lags. Between $2$~ps and $200$~ps, the length of the trajectories, $\langle|\Delta\xi|^2\rangle_\xi/2\Delta t$ decreases by a factor $3$ in the unfolded state, $5$ in the barrier region and $9$ in the folded state, implying that the projected dynamics is subdiffusive at short times. At the picosecond scale, the displacements are dominated by fast local fluctuations, which do not contribute to the transport over long distances. Integrating Eq.~\eqref{M-eq:EM} with the tensor inferred at $2$~ps amounts to treating these fluctuations as uncorrelated in time, and therefore overestimates the rate of all the slow processes.

\subsection{Validity of the free-energy reconstruction when Markovianity is broken}
One may then ask how the equilibrium distribution can be quite accurate, if the projected dynamics is not Markovian at the lag of the analysis. The reason is that the free energy and the kinetics rely on different properties of the projected dynamics. The inference uses each pair of frames separately: the only quantity that enters the likelihood is the propagator over a single lag, $P_\xi(\xi',\Delta t\,|\,\xi)$, which specifies where the system is found after a time $\Delta t$, given that it is at $\xi$ now. Markovianity concerns a different question, namely how consecutive displacements are correlated with each other: it states that, given $\xi$, the next displacement is independent of the previous ones, so that the propagator over $n\Delta t$ is obtained by iterating the one over $\Delta t$. The free energy is encoded in the single-lag propagator alone, through its asymmetry: a displacement from $\xi$ to $\xi'$ and the reverse one occur with probabilities whose ratio is $e^{-\beta[F(\xi')-F(\xi)]}$, Eq.~\eqref{M-eq:split}. This relation follows from the reversibility of the microscopic dynamics, by summing the detailed-balance condition~\eqref{M-eq:detailed} over the configurations of the two slices. It is therefore exact at any lag, and it involves no assumption on the time that the remaining degrees of freedom need to relax: memory changes how the displacements combine over longer times, not their asymmetry.

Multiplying Eq.~\eqref{M-eq:split} by the displacement $r=\xi'-\xi$, integrating over $r$ and expanding for small displacements, one finds that the first two moments of the single-lag propagator are related by
\be
\frac{\langle r_a\rangle_\xi}{\Delta t}&=&\sum_{b}\Big[\frac{\partial D_{ab}}{\partial\xi_b}-\beta D_{ab}\frac{\partial F}{\partial\xi_b}\Big],\label{eq:FDrel}\\
D_{ab}&\equiv&\frac{\langle r_a r_b\rangle_\xi}{2\Delta t},\nonumber
\ee
up to terms that involve the third and higher moments. Here $D_{ab}$ is defined as the second moment of the displacements at the lag $\Delta t$; it coincides with the diffusion tensor of a Smoluchowski equation only if the projected dynamics is Markovian at that lag, but the relation holds in either case.
The fast fluctuations that inflate the second moments at short lags are subject to the same thermodynamic force, and inflate the mean displacements by the same factor: the drift and the diffusion tensor are renormalized together, while their ratio, which defines the gradient of $F$, is not. Markovianity enters only when single steps are chained together, i.e., when the propagator over $\Delta t$ is iterated to predict the evolution over longer times: this is the role of the diffusion tensor in the Langevin dynamics, and it is where the memory of the projected dynamics matters.

In place of Markovianity, the inference of $F(\xi)$ relies on a weaker condition: at the starting point of each pair of frames, the degrees of freedom that are not resolved by $\xi$ must be distributed as at equilibrium within the slice, irrespective of how fast they relax. The residual dependence of $F(\xi)$ on the lag, measured by the lag test, quantifies the violations of this condition and the corrections to Eq.~\eqref{eq:FDrel}. For Trp-cage, this dependence, and its reduction by the ageing correction, are discussed in Sec.~\ref{sec:ageing_trp}.

Finally, for any positive-definite $D(\xi)$, the stationary distribution of the Langevin equation~\eqref{M-eq:EM} with the drift~\eqref{M-eq:driftxi} is $e^{-\beta F(\xi)}$: the diffusion tensor sets the time scales and the way in which the system relaxes, not the populations.

At the lag of the analysis, the diffusion tensor is nearly uniform in the whitened coordinates: its mean eigenvalue in the unfolded, barrier and folded regions is $0.94$, $1.28$ and $1.08$ times its average, respectively. To a first approximation, $D$ thus only sets the unit of time of the Langevin dynamics.

Its decrease with the lag, however, is not uniform, being three times larger in the folded than in the unfolded state: a quantitative prediction of the rates requires estimating $D(\xi)$ at lags longer than the relaxation time of the fast local fluctuations, while retaining the free energy inferred at short lag. The order in which the native contacts form depends on the sequence of the events and not on their duration, and is much less sensitive to this limitation. This explains the agreement, found in the path-similarity analysis, between the folding mechanism predicted by the effective Langevin dynamics and the one observed in the Anton trajectories.

\subsection{Ageing of the trajectories and lag dependence in Trp-cage}
\label{sec:ageing_trp}

Here we apply the model of Sec.~\ref{sec:ageing} to the Trp-cage data set of the main text ($4374$ trajectories of $200$~ps, $m=3$) and show that most of the dependence of the reconstructed free energy on the lag is due to the ageing of the trajectories.

\paragraph{Detection of the transient and relaxation time.}
At the lag of the analysis, $\Delta t=2$~ps, the gain~\eqref{eq:gain_age} is $\Delta=512$, $631$, $685$, $688$, $680$ and $628$ for $\tau_h=25$, $50$, $100$, $150$, $200$ and $400$~ps. After permuting the ages among the pairs, we find $329$, $370$ and $393$ for $\tau_h=25$, $100$ and $200$~ps. The gain of the data thus exceeds that of the permuted data by about $300$, i.e., by many times its expected fluctuation: the dependence of the drift on the age is statistically significant. With the permuted ages, moreover, the populations of the folded and unfolded states remain those of the inference without the transient ($P_f=0.18$), while with the true ages the folded population is lowered to $0.14$. The gain has a broad maximum between $\tau_h=100$ and $200$~ps, over which the folded population varies between $0.14$ and $0.11$ and the unfolded one between $0.61$ and $0.62$ (plain MD: $0.13$ and $0.58$). The relaxation time is thus determined only within a factor of two, and it is comparable with the length of the trajectories, so that the caveat on the extrapolation to large ages discussed in Sec.~\ref{sec:ageing} applies. We use $\tau_h=100$~ps.

\begin{figure*}[tb]
\centering
\includegraphics[width=0.8\textwidth]{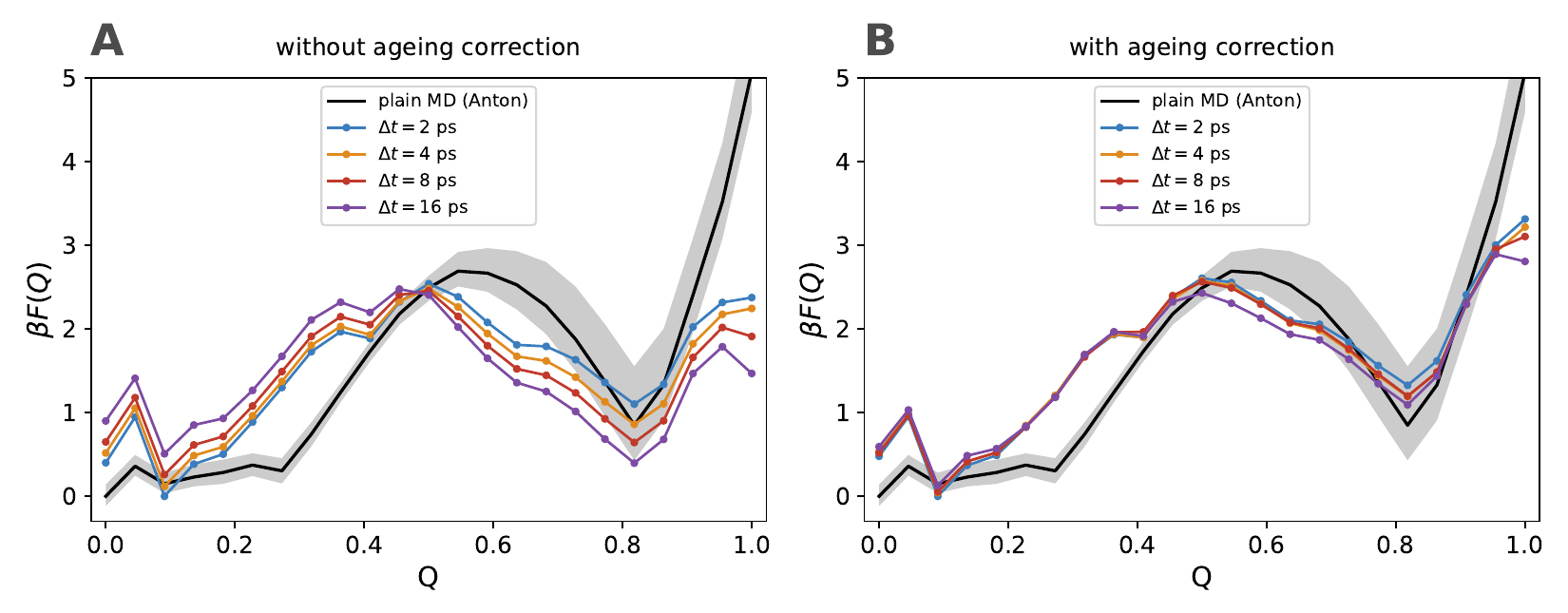}
\caption{Lag dependence of the free energy of Trp-cage without (A) and with (B) the ageing correction of Sec.~\ref{sec:ageing} ($\tau_h=100$~ps). $\beta F(Q)=-\ln P(Q)$ as a function of the fraction of native contacts, obtained by reweighting the IMapD frames with the free energy $F(\xi)$ inferred at $\Delta t=2$, $4$, $8$ and $16$~ps. The black line is the result of the plain MD simulation of Ref.~\cite{LL2011}, with the $95\%$ interval of a block bootstrap. In each panel, the IMapD curves are normalized histograms shifted by the same constant, so that the differences between them are changes of population.}
\label{fig:fq_lags}
\end{figure*}

\paragraph{Lag dependence.}
Figure~\ref{fig:fq_lags} reports the free energy as a function of the fraction of native contacts, obtained by reweighting the same frames with the free energies $F(\xi)$ inferred at $\Delta t=2$, $4$, $8$ and $16$~ps, without and with the transient. Without it (panel A), the profiles change systematically with the lag: the free energy of the folded side, from the barrier top to the native minimum, decreases with respect to that of the unfolded side, by $0.7\,k_BT$ at the native minimum between $2$ and $16$~ps, and $-\ln(P_f/P_u)$ changes from $1.16$ to $0.84$, $0.50$ and $0.02$ (plain MD: $1.50\pm0.33$). No plateau is reached. With the transient (panel B), the four profiles nearly coincide: they differ by at most $0.1\,k_BT$ for $Q\le0.45$ and by $0.2\,k_BT$ at the native minimum, and $-\ln(P_f/P_u)=1.48$, $1.32$, $1.33$ and $1.18$, with a posterior uncertainty of $0.4$ at $\Delta t=2$~ps. The ageing correction therefore removes most of the lag dependence, and brings the relative stability of the two states into agreement with plain MD.

The interpretation is the following. The frames of young trajectories, which are not yet equilibrated within the slices of $\xi$, drift on average toward the folded side. In the inference without the transient this systematic drift is attributed to the thermodynamic force, and stabilizes the folded state. Its weight in the likelihood grows with the lag, because the mean displacement accumulated over a lag grows linearly with $\Delta t$, and the noise only as $\Delta t^{1/2}$. A residual dependence on the lag remains in panel B, of about $0.3\,k_BT$ on $-\ln(P_f/P_u)$: it may be due to the deviations from the single-exponential form of Eq.~\eqref{M-eq:Feff}, or to unresolved degrees of freedom that do not relax within the length of the trajectories, which the model cannot detect.

\section{Steep barriers and the composition of the transition region}
\label{sec:steep}

The inference of $F(\xi)$ requires that, at the starting point of each pair of frames, the degrees of freedom not resolved by $\xi$ are distributed as at equilibrium within the slice (Sec.~\ref{sec:markov}). Here we use a solvable model to show how this condition fails in the region of a steep free-energy barrier, and why the failure leaves the height of the barrier undetermined.

\paragraph{Model.}
Let $x$ be the resolved coordinate and $y\in\{N,U\}$ a hidden variable with two values, which label, e.g., a compact and an expanded arrangement of the chain at the same value of $x$. For a given $y$, the system diffuses in $x$ with constant $D$ on the surface
\begin{equation}
U_N(x)=\tfrac12 k_N x^2, \qquad U_U(x)=\Delta G+\tfrac12 k_U (x-x_U)^2 ,
\end{equation}
with $k_N\gg k_U$: a narrow native well and a broad unfolded one. The hidden variable switches at a rate that satisfies detailed balance. The free energy of $x$ and its derivative are
\begin{eqnarray}
&&\beta F(x)=-\ln\left[e^{-\beta U_N(x)}+e^{-\beta U_U(x)}\right],\\
&&F'(x)=p_{\rm eq}(x)\,U_N'(x)+\left[1-p_{\rm eq}(x)\right]U_U'(x),
\label{eq:F_toy}
\end{eqnarray}
where $p_{\rm eq}(x)=[1+e^{\beta(U_N-U_U)}]^{-1}$ is the equilibrium fraction of configurations with $y=N$ at $x$. $F(x)$ has a barrier close to the point $x^*$ where the two surfaces cross, of height $\simeq U_N(x^*)$ from the native minimum; on its native side $p_{\rm eq}\simeq 1$ and on the other side $p_{\rm eq}\simeq 0$.

\paragraph{Inferred free energy.}
The maximum of the Gaussian likelihood of the main text assigns to each $x$ the drift given by the mean displacement of the pairs that start there. If a fraction $s(x)$ of these pairs has $y=N$, then, for a lag shorter than the relaxation times in the two wells,
\begin{eqnarray}
&&F_{\rm fit}'(x)=s(x)\,U_N'(x)+\left[1-s(x)\right]U_U'(x), \nonumber\\
&&F_{\rm fit}'(x)-F'(x)=\left[s(x)-p_{\rm eq}(x)\right]\left[U_N'(x)-U_U'(x)\right].\nonumber\\
\label{eq:Ffit_toy}
\end{eqnarray}
The inference is exact if and only if the composition of the data equals the equilibrium one, $s=p_{\rm eq}$, which is the condition of local equilibration. Its violation is weighted by the difference between the forces on the two surfaces, hence it matters most where the barrier is steep. In particular, if the composition of the data is independent of $x$, then $F_{\rm fit}=s\,U_N+(1-s)\,U_U$ up to a constant: a single parabola of stiffness $s k_N+(1-s)k_U$ with its minimum at $x_m=(1-s)k_U x_U/[s k_N+(1-s)k_U]$, and no barrier at all, for any value of $s$ and of the true barrier height. Note that the result does not depend on the distribution of the starting points along $x$, in agreement with the general property of the likelihood, but only on their composition in the hidden variable.

\paragraph{Role of the uphill fluctuations.}
At equilibrium, the configurations with $y=N$ found at a point $x$ between the native minimum and $x^*$ are those that climbed the native surface by a thermal fluctuation, which occurs with a probability of order $e^{-\beta U_N(x)}$. An ensemble of unbiased trajectories therefore attains the equilibrium composition of the barrier region only if its cumulative time in the native well is of the order of $\tau_N\, e^{\beta U_N(x^*)}$, where $\tau_N=1/(\beta D k_N)$ is the relaxation time in the well, i.e., of the order of the time needed to observe the transition. If the trajectories are much shorter, the frames found in the barrier region are not produced by such fluctuations. They descend from the starting points placed there by the sampling algorithm, and relax downhill along the surface on which they were started: their composition $s(x)$ is set by the way the starting points were generated and by the different speeds at which the two surfaces are abandoned, not by the Boltzmann weights. The same holds for the uphill fluctuations out of the unfolded well. The height of the barrier in Eq.~\eqref{eq:Ffit_toy} is then a property of the sampling protocol.

\begin{figure*}[tb]
\centering
\includegraphics[width=0.9\textwidth]{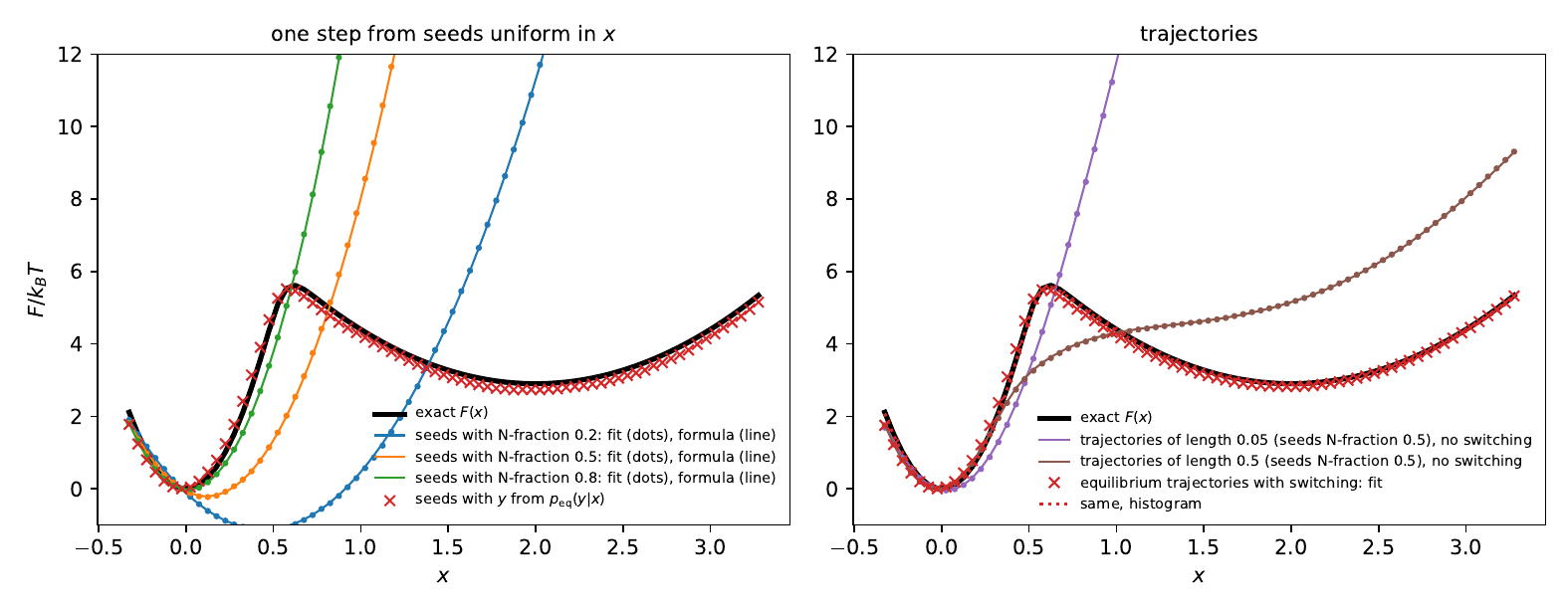}
\caption{Solvable model of Sec.~\ref{sec:steep}. Black line: exact free energy, Eq.~\eqref{eq:F_toy}. Left: free energy inferred from single pairs started uniformly in $x$, with a fraction $s$ of the starting points on the native surface independent of $x$ (dots; lines: Eq.~\eqref{eq:Ffit_toy}), and with the equilibrium composition $p_{\rm eq}(y|x)$ (crosses). Right: free energy inferred from trajectories of length $0.05$ and $0.5$ started with $s=0.5$, without switching of the hidden variable (dots; lines: Eq.~\eqref{eq:Ffit_toy} with the composition measured in the data), and from long equilibrium trajectories with switching (crosses: inference; dotted line: histogram).}
\label{fig:two_channel}
\end{figure*}

\paragraph{Numerical check.}
We simulated the model with $k_BT=D=1$, $k_N=40$, $k_U=3$, $x_U=2$ and $\Delta G=2.9$, for which the exact barrier from the native minimum is $5.6\,k_BT$ and the native population is $0.83$ (time step $10^{-4}$, lag $10^{-3}$, drift estimated from the mean displacement in bins of $x$ of width $0.05$). The results are shown in Fig.~\ref{fig:two_channel}. With single pairs started uniformly in $x$ and with a composition $s=0.2$, $0.5$ or $0.8$ independent of $x$, the inferred free energy is the parabola predicted above and has no barrier. With the same starting points and $y$ drawn from $p_{\rm eq}(y|x)$, the exact profile is recovered (barrier $5.5\,k_BT$). With trajectories of length $0.5$, i.e., $20\,\tau_N$, started with $s=0.5$ and without switching of $y$, almost half of the frames accumulate in the native well, and the inferred free energy agrees with Eq.~\eqref{eq:Ffit_toy} evaluated with the composition measured in the data: it rises monotonically from the native minimum, with a shoulder at about $4\,k_BT$ in place of the barrier and no unfolded minimum. Finally, long equilibrium trajectories in which $y$ switches, and which therefore contain the uphill fluctuations, yield the exact profile (barrier $5.5\,k_BT$).

\paragraph{Implications.}
This failure differs from the lack of Markovianity discussed in Sec.~\ref{sec:markov} in that it is not cured by more data of the same kind: adding trajectories started in the same way reduces the statistical error of a profile that is wrong. It is a violation of local equilibration on a time scale much longer than the trajectories, so that the transient of Sec.~\ref{sec:ageing}, which describes a relaxation that takes place within them, cannot account for it. It is expected whenever a high and steep barrier separates the starting structure from the rest of the explored region, and the degrees of freedom that distinguish the two sides of the barrier are not resolved by $\xi$. Signatures in the data are transitions across the putative barrier that occur in one direction only, a reconstructed free energy that depends on the resolution of the basis, and a profile that rises monotonically from the basin of the starting structure.

\bibliography{path_sampling}

@Article{Het-s,
  author          = {Terruzzi, Luca and Spagnolli, Giovanni and Boldrini, Alberto and Requena, Jesús R. and Biasini, Emiliano and Faccioli, Pietro},
  journal         = {PLoS Computational Biology},
  title           = {All-atom simulation of the HET-s prion replication.},
  year            = {2020},
  issn            = {1553-7358},
  month           = sep,
  pages           = {e1007922},
  volume          = {16},
  chemicals       = {Fungal Proteins, HET-S protein, Podospora anserina, Prions},
  citation-subset = {IM},
  completed       = {2020-10-13},
  country         = {United States},
  doi             = {10.1371/journal.pcbi.1007922},
  issn-linking    = {1553-734X},
  issue           = {9},
  nlm-id          = {101238922},
  pii             = {PCOMPBIOL-D-20-00698},
  pmc             = {PMC7526898},
  pmid            = {32946455},
  pubmodel        = {Electronic-eCollection},
  pubstate        = {epublish},
  revised         = {2020-10-13},
}

@Article{rMD1,
  author          = {Paci, E. and Karplus, M.},
  journal         = {Journal of Molecular Biology},
  title           = {Forced unfolding of fibronectin type 3 modules: an analysis by biased molecular dynamics simulations.},
  year            = {1999},
  issn            = {0022-2836},
  month           = may,
  pages           = {441--459},
  volume          = {288},
  chemicals       = {Fibronectins},
  citation-subset = {IM},
  completed       = {1999-06-11},
  country         = {England},
  doi             = {10.1006/jmbi.1999.2670},
  issn-linking    = {0022-2836},
  issue           = {3},
  nlm-id          = {2985088R},
  pii             = {S0022-2836(99)92670-0},
  pmid            = {10329153},
  pubmodel        = {Print},
  pubstate        = {ppublish},
  revised         = {2006-11-15},
}

@Article{rMD2,
  author          = {Camilloni, Carlo and Broglia, Ricardo A. and Tiana, Guido},
  journal         = {The Journal of Chemical Physics},
  title           = {Hierarchy of folding and unfolding events of protein G, CI2, and ACBP from explicit-solvent simulations.},
  year            = {2011},
  issn            = {1089-7690},
  month           = jan,
  pages           = {045105},
  volume          = {134},
  chemicals       = {Diazepam Binding Inhibitor, G-substrate, Nerve Tissue Proteins, Peptides, Plant Proteins, Solvents, chymotrypsin inhibitor 2},
  citation-subset = {IM},
  completed       = {2011-05-13},
  country         = {United States},
  doi             = {10.1063/1.3523345},
  issn-linking    = {0021-9606},
  issue           = {4},
  nlm-id          = {0375360},
  pmid            = {21280806},
  pubmodel        = {Print},
  pubstate        = {ppublish},
  revised         = {2011-02-01},
}

@Article{irMD,
  author       = {Bartolucci, G. and Orioli, S. and Faccioli, P.},
  journal      = {The Journal of Chemical Physics},
  title        = {Transition path theory from biased simulations.},
  year         = {2018},
  issn         = {1089-7690},
  month        = aug,
  pages        = {072336},
  volume       = {149},
  completed    = {2018-08-27},
  country      = {United States},
  doi          = {10.1063/1.5027253},
  issn-linking = {0021-9606},
  issue        = {7},
  nlm-id       = {0375360},
  pmid         = {30134709},
  pubmodel     = {Print},
  pubstate     = {ppublish},
  revised      = {2018-08-27},
}

@article{PPI-FIT,
  title={Pharmacological inactivation of the prion protein by targeting a folding intermediate},
  author={Spagnolli, Giovanni and Massignan, Tania and Astolfi, Andrea and Biggi, Silvia and Rigoli, Marta and Brunelli, Paolo and Libergoli, Michela and Ianeselli, Alan and Orioli, Simone and Boldrini, Alberto and others},
  journal={Communications Biology},
  volume={4},
  number={1},
  pages={1--16},
  year={2021},
  publisher={Nature Publishing Group}
}

@article{ParrinelloCV,
  title={Data-driven collective variables for enhanced sampling},
  author={Bonati, Luigi and Rizzi, Valerio and Parrinello, Michele},
  journal={The Journal of Physical Chemistry Letters},
  volume={11},
  number={8},
  pages={2998--3004},
  year={2020},
  publisher={ACS Publications}
}

@article{TPS1,
author = {Dellago, C. and Bolhuis, P. and Chandler, D.},
title = {Efficient transition path sampling: Application to Lennard-Jones cluster rearrangements},
journal = {The Journal of Chemical Physics},
volume = {108},
pages = {9236},
year = {1998},
doi = {10.1063/1.476378}
}

@article{TIS,
author = {van Erp, T. S. and Moroni, D. and Bolhuis, P.},
title = {A novel path sampling method for the calculation of rate constant},
journal ={The Journal of Chemical Physics},
volume = {118},
pages = {7762-7774},
year = {2003},
}

@article{milestoning,
author = {Elber, R.},
title = {Milestoning: An Efficient Approach for Atomically Detailed Simulations of Kinetics in Biophysics},
journal ={ Annual Review of Biophysics},
volume = {49 },
pages = {69-85},
year = {2020},
}

@article{METAD,
  doi = {10.1073/pnas.202427399},
  url = {https://doi.org/10.1073/pnas.202427399},
  year = {2002},
  month = {sep},
  publisher = {Proceedings of the National Academy of Sciences},
  volume = {99},
  number = {20},
  pages = {12562--12566},
  author = {A. Laio and M. Parrinello},
  title = {Escaping free-energy minima},
  journal = {Proceedings of the National Academy of Sciences}
}

@article{AMD,
  doi = {10.1021/ct500012b},
  url = {https://doi.org/10.1021/ct500012b},
  year = {2014},
  month = {jul},
  publisher = {American Chemical Society ({ACS})},
  volume = {10},
  number = {8},
  pages = {2975--2986},
  author = {Michel A. Cuendet and Mark E. Tuckerman},
  title = {Free Energy Reconstruction from Metadynamics or Adiabatic Free Energy Dynamics Simulations},
  journal = {Journal of Chemical Theory and Computation}
}

@article{BFA,
  year = {2015},
  volume = {114},
  number = {9},
  page={098103},
  author = {S. a Beccara and L. Fant and P. Faccioli},
  title = {Variational Scheme to Compute Protein Reaction Pathways Using Atomistic Force Fields with Explicit Solvent},
  journal = {Physical Review Letters}
}

@article{SCPS,
  doi = {10.1063/1.4997197},
  url = {https://doi.org/10.1063/1.4997197},
  year = {2017},
  month = {aug},
  publisher = {{AIP} Publishing},
  volume = {147},
  number = {6},
  pages = {064108},
  author = {S. Orioli and S. a Beccara and P. Faccioli},
  title = {Self-consistent calculation of protein folding pathways},
  journal = {The Journal of Chemical Physics}
}

@article{TPS2,
  doi = {10.1063/1.478569},
  url = {https://doi.org/10.1063/1.478569},
  year = {1999},
  month = {apr},
  publisher = {{AIP} Publishing},
  volume = {110},
  number = {14},
  pages = {6617--6625},
  author = {Christoph Dellago and Peter G. Bolhuis and David Chandler},
  title = {On the calculation of reaction rate constants in the transition path ensemble},
  journal = {The Journal of Chemical Physics}
}

@article{IMAPD,
  doi = {10.1073/pnas.1621481114},
  url = {https://doi.org/10.1073/pnas.1621481114},
  year = {2017},
  month = {jun},
  publisher = {Proceedings of the National Academy of Sciences},
  volume = {114},
  number = {28},
  pages = {E5494--E5503},
  author = {Eliodoro Chiavazzo and Roberto Covino and Ronald R. Coifman and C. William Gear and Anastasia S. Georgiou and Gerhard Hummer and Ioannis G. Kevrekidis},
  title = {Intrinsic map dynamics exploration for uncharted effective free-energy landscapes},
  journal = {Proceedings of the National Academy of Sciences}
}

@article{DMAP,
  doi = {10.1016/j.acha.2006.04.006},
  url = {https://doi.org/10.1016/j.acha.2006.04.006},
  year = {2006},
  month = {jul},
  publisher = {Elsevier {BV}},
  volume = {21},
  number = {1},
  pages = {5--30},
  author = {Ronald R. Coifman and St{\'{e}}phane Lafon},
  title = {Diffusion maps},
  journal = {Applied and Computational Harmonic Analysis}
}

@article{DM1,
  doi = {10.1016/j.cplett.2011.04.066},
  url = {https://doi.org/10.1016/j.cplett.2011.04.066},
  year = {2011},
  month = {jun},
  publisher = {Elsevier {BV}},
  volume = {509},
  number = {1-3},
  pages = {1--11},
  author = {Andrew L. Ferguson and Athanassios Z. Panagiotopoulos and Ioannis G. Kevrekidis and Pablo G. Debenedetti},
  title = {Nonlinear dimensionality reduction in molecular simulation: The diffusion map approach},
  journal = {Chemical Physics Letters}
}

@article{DM2,
  doi = {10.1021/acs.jctc.5b00749},
  url = {https://doi.org/10.1021/acs.jctc.5b00749},
  year = {2015},
  month = {nov},
  publisher = {American Chemical Society ({ACS})},
  volume = {11},
  number = {12},
  pages = {5947--5960},
  author = {Lorenzo Boninsegna and Gianpaolo Gobbo and Frank No{\'{e}} and Cecilia Clementi},
  title = {Investigating Molecular Kinetics by Variationally Optimized Diffusion Maps},
  journal = {Journal of Chemical Theory and Computation}
}

@article{DM3,
author  = {Coifman, Ronald R. and Lafon, St{\'e}phane},
  title   = {Diffusion Maps},
  journal = {Applied and Computational Harmonic Analysis},
  year    = {2006},
  volume  = {21},
  number  = {1},
  pages   = {5--30},
  doi     = {10.1016/j.acha.2006.04.006}
}

@article{NoeMSM,
  doi = {10.1063/1.5134029},
  year = {2019},
  volume = {151},
  pages = {190401},
  author = {Frank No{\'{e}} and Edina Rosta},
  title = {Markov Models of Molecular Kinetics},
  journal = {The Journal of Chemical Physics}
}

@article{PLUMED,
  year = {2014},
  volume = {185},
  pages = {604-613},
  author = {Tribello, G. A. and Bonomi, M. and Branduardi, D. and Camilloni, C. and Bussi, G. },
  title = {PLUMED 2: New feathers for an old bird.},
  journal = {Computer Physics Communications}
}

@article{laiodimred,
title={Estimating the intrinsic dimension of datasets by a minimal neighborhood information},
author ={Facco, E. and d’Errico, Maria
and Rodriguez, Alex and Laio, Alessandro},
journal ={Scientific Reports},
volume={7},
pages = {12140},
year={2017}
}

@article{You2019PMF,
  author  = {You, Wanli and Tang, Zhiye and Chang, Chia-En A.},
  title   = {Potential Mean Force from Umbrella Sampling Simulations: What Can We Learn and What Is Missed?},
  journal = {Journal of Chemical Theory and Computation},
  volume  = {15},
  number  = {4},
  pages   = {2433--2443},
  year    = {2019},
  doi     = {10.1021/acs.jctc.8b01142}
}

@article{steeredMD,
  author  = {Izrailev, Sergei and Stepaniants, Sergei and Balsera, Miguel and Oono, Yuko and Schulten, Klaus},
  title   = {Molecular Dynamics Study of Unbinding of the Avidin–Biotin Complex},
  journal = {Biophysical Journal},
  volume  = {72},
  number  = {4},
  pages   = {1568--1581},
  year    = {1997},
  doi     = {10.1016/S0006-3495(97)78804-0}
}

@article{Vendruscolo,
  author    = {L{\"o}hr, Thomas and Kohlhoff, Kai and Heller, Gabriella T. and Camilloni, Carlo and Vendruscolo, Michele},
  title     = {A kinetic ensemble of the Alzheimer’s A$\beta$ peptide},
  journal   = {Nature Computational Science},
  volume    = {1},
  pages     = {71--78},
  year      = {2021},
  doi       = {10.1038/s43588-020-00003-w}
}

@article{Gervasio,
  author  = {Gervasio, Francesco L. and Laio, Alessandro and Parrinello, Michele},
  title   = {Flexible Docking in Solution Using Metadynamics},
  journal = {Journal of the American Chemical Society},
  volume  = {127},
  number  = {8},
  pages   = {2600--2607},
  year    = {2005},
  doi     = {10.1021/ja0445950}
}

@article{Cavalli,
  author  = {Cavalli, Andrea and Spitaleri, Alessandra and Saladino, Giorgio and Gervasio, Francesco L.},
  title   = {Investigating drug–target association and dissociation mechanisms using metadynamics},
  journal = {Wiley Interdisciplinary Reviews: Computational Molecular Science},
  volume  = {5},
  number  = {6},
  pages   = {643--663},
  year    = {2015},
  doi     = {10.1002/wcms.1244}
}

@article{FoldingHome,
author  = {Shirts, Michael and Pande, Vijay S.},
  title   = {COMPUTING: Screen Savers of the World Unite!},
  journal = {Science},
  volume  = {290},
  number  = {5498},
  pages   = {1903--1904},
  year    = {2000},
  doi     = {10.1126/science.290.5498.1903}}

@article{gTPS1,
  author  = {Ghamari, Danial and Covino, Roberto and Hauke, Philipp and Faccioli, Pietro},
  title   = {Sampling rare conformational transitions with a quantum computer},
  journal = {Scientific Reports},
  volume  = {11},
  number  = {1},
  pages   = {20032},
  year    = {2022},
  doi     = {10.1038/s41598-022-20032-x},
  url     = {https://doi.org},
  publisher = {Nature Publishing Group}
}

@article{gTPS2,
  author  = {Ghamari, Danial and Covino, Roberto and Hauke, Philipp and Faccioli, Pietro},
  title   = {Sampling a Rare Protein Transition Using Quantum Annealing},
  journal = {Journal of Chemical Theory and Computation},
  volume  = {20},
  number  = {5},
  pages   = {1961--1971},
  year    = {2024},
  doi     = {10.1021/acs.jctc.3c01174},
  url     = {https://doi.org},
  publisher = {American Chemical Society}
}

@article{kindis,
  author    = {Frank No{\'e} and Cecilia Clementi},
  title     = {Kinetic Distance and Kinetic Maps from Molecular Dynamics Simulation},
  journal   = {Journal of Chemical Theory and Computation},
  year      = {2015},
  volume    = {11},
  number    = {10},
  pages     = {5002--5011},
  doi       = {10.1021/acs.jctc.5b00553},
  url       = {https://doi.org/10.1021/acs.jctc.5b00553}
}

@article{REMD,
  author  = {Yuji Sugita and Yuko Okamoto},
  title   = {Replica-exchange molecular dynamics method for protein folding},
  journal = {Chemical Physics Letters},
  volume  = {314},
  number  = {1-2},
  pages   = {141--151},
  year    = {1999},
  doi     = {10.1016/S0009-2614(99)01123-9}
}

@article{idealMETAD0,
  author    = {Massimiliano Bonomi and Alessandro Barducci and Michele Parrinello},
  title     = {Reconstructing the Equilibrium Boltzmann Distribution from Well-Tempered Metadynamics},
  journal   = {Journal of Computational Chemistry},
  volume    = {30},
  number    = {11},
  pages     = {1615--1621},
  year      = {2009},
  doi       = {10.1002/jcc.21305},
  publisher = {Wiley}
}

@article{idealMETAD1,
  author       = {James F. Dama and Michele Parrinello and Gregory A. Voth},
  title        = {Well-Tempered Metadynamics Converges Asymptotically},
  journal      = {Physical Review Letters},
  volume       = {112},
  number       = {24},
  pages        = {240602},
  year         = {2014},
  doi          = {10.1103/PhysRevLett.112.240602},
  publisher    = {American Physical Society}
}

@book{Risken1989,
  author    = {Risken, Hannes},
  title     = {The {Fokker--Planck} Equation: Methods of Solution and Applications},
  edition   = {2nd},
  series    = {Springer Series in Synergetics},
  volume    = {18},
  publisher = {Springer},
  address   = {Berlin, Heidelberg},
  year      = {1989},
  doi       = {10.1007/978-3-642-61544-3}
}

@article{legoll2010,
  author  = {Legoll, Fr{\'e}d{\'e}ric and Leli{\`e}vre, Tony},
  title   = {Effective dynamics using conditional expectations},
  journal = {Nonlinearity},
  volume  = {23},
  number  = {9},
  pages   = {2131--2163},
  year    = {2010},
  doi     = {10.1088/0951-7715/23/9/006}
}

@article{hummer2005,
  author  = {Hummer, Gerhard},
  title   = {Position-dependent diffusion coefficients and free energies from
             {B}ayesian analysis of equilibrium and replica molecular dynamics simulations},
  journal = {New Journal of Physics},
  volume  = {7},
  pages   = {34},
  year    = {2005},
  doi     = {10.1088/1367-2630/7/1/034}
}

@article{nystrom1930,
  author  = {Nystr{\"o}m, Evert J.},
  title   = {{\"U}ber die praktische {A}ufl{\"o}sung von {I}ntegralgleichungen
             mit {A}nwendungen auf {R}andwertaufgaben},
  journal = {Acta Mathematica},
  volume  = {54},
  pages   = {185--204},
  year    = {1930}
}

@article{coifman2006gh,
  author  = {Coifman, Ronald R. and Lafon, St{\'e}phane},
  title   = {Geometric harmonics: a novel tool for multiscale out-of-sample
             extension of empirical functions},
  journal = {Applied and Computational Harmonic Analysis},
  volume  = {21},
  number  = {1},
  pages   = {31--52},
  year    = {2006}
}

@article{facco2017,
  author  = {Facco, Elena and d'Errico, Maria and Rodriguez, Alex and Laio, Alessandro},
  title   = {Estimating the intrinsic dimension of datasets by a minimal neighborhood information},
  journal = {Scientific Reports},
  volume  = {7},
  pages   = {12140},
  year    = {2017},
  doi     = {10.1038/s41598-017-11873-y}
}

@article{lau2007,
  author  = {Lau, A. W. C. and Lubensky, T. C.},
  title   = {State-dependent diffusion: Thermodynamic consistency and its path integral formulation},
  journal = {Physical Review E}, volume = {76}, pages = {011123}, year = {2007}}

@article{faccioli2010,
  author  = {Faccioli, P.},
  title   = {Molecular dynamics at low time resolution},
  journal = {The Journal of Chemical Physics}, volume = {133}, pages = {164106}, year = {2010}}

@article{dsilva2018,
  author  = {Dsilva, Carmeline J. and Talmon, Ronen and Coifman, Ronald R. and Kevrekidis, Ioannis G.},
  title   = {Parsimonious representation of nonlinear dynamical systems through manifold learning: A chemotaxis case study},
  journal = {Applied and Computational Harmonic Analysis},
  volume  = {44},
  number  = {3},
  pages   = {759--773},
  year    = {2018},
  doi     = {10.1016/j.acha.2015.06.008}
}

@article{noe2015kinetic,
  author  = {No{\'e}, Frank and Clementi, Cecilia},
  title   = {Kinetic Distance and Kinetic Maps from Molecular Dynamics Simulation},
  journal = {Journal of Chemical Theory and Computation},
  volume  = {11},
  number  = {10},
  pages   = {5002--5011},
  year    = {2015},
  doi     = {10.1021/acs.jctc.5b00553}
}

@article{Nadler2006,
  author  = {Nadler, Boaz and Lafon, St{\'e}phane and Coifman, Ronald R. and Kevrekidis, Ioannis G.},
  title   = {Diffusion maps, spectral clustering and reaction coordinates of dynamical systems},
  journal = {Applied and Computational Harmonic Analysis},
  volume  = {21},
  number  = {1},
  pages   = {113--127},
  year    = {2006},
  doi     = {10.1016/j.acha.2005.07.004}
}

@article{LL2011,
  author  = {Lindorff-Larsen, Kresten and Piana, Stefano and Dror, Ron O. and Shaw, David E.},
  title   = {How Fast-Folding Proteins Fold},
  journal = {Science},
  volume  = {334},
  number  = {6055},
  pages   = {517--520},
  year    = {2011},
  doi     = {10.1126/science.1208351}
}

@article{CHARMM36,
  author  = {Best, Robert B. and Zhu, Xiao and Shim, Jihyun and Lopes, Pedro E. M. and Mittal, Jeetain and Feig, Michael and MacKerell, Jr., Alexander D.},
  title   = {Optimization of the Additive {CHARMM} All-Atom Protein Force Field Targeting Improved Sampling of the Backbone $\phi$, $\psi$ and Side-Chain $\chi_1$ and $\chi_2$ Dihedral Angles},
  journal = {Journal of Chemical Theory and Computation},
  volume  = {8},
  number  = {9},
  pages   = {3257--3273},
  year    = {2012},
  doi     = {10.1021/ct300400x}
}

@article{Robustelli2018,
  author  = {Robustelli, Paul and Piana, Stefano and Shaw, David E.},
  title   = {Developing a molecular dynamics force field for both folded and disordered protein states},
  journal = {Proceedings of the National Academy of Sciences},
  volume  = {115},
  number  = {21},
  pages   = {E4758--E4766},
  year    = {2018},
  doi     = {10.1073/pnas.1800690115}
}

@article{Wu2020VAMP,
  author  = {Wu, Hao and No{\'e}, Frank},
  title   = {Variational Approach for Learning {M}arkov Processes from Time Series Data},
  journal = {Journal of Nonlinear Science},
  volume  = {30},
  pages   = {23--66},
  year    = {2020},
  doi     = {10.1007/s00332-019-09567-y}
}

@article{Molgedey1994,
  author  = {Molgedey, L. and Schuster, H. G.},
  title   = {Separation of a mixture of independent signals using time delayed correlations},
  journal = {Physical Review Letters},
  volume  = {72},
  number  = {23},
  pages   = {3634--3637},
  year    = {1994},
  doi     = {10.1103/PhysRevLett.72.3634}
}

@article{PerezHernandez2013,
  author  = {P{\'e}rez-Hern{\'a}ndez, Guillermo and Paul, Fabian and Giorgino, Toni and De Fabritiis, Gianni and No{\'e}, Frank},
  title   = {Identification of slow molecular order parameters for {M}arkov model construction},
  journal = {The Journal of Chemical Physics},
  volume  = {139},
  number  = {1},
  pages   = {015102},
  year    = {2013},
  doi     = {10.1063/1.4811489}
}

@article{Mardt2018,
  author  = {Mardt, Andreas and Pasquali, Luca and Wu, Hao and No{\'e}, Frank},
  title   = {{VAMPnets} for deep learning of molecular kinetics},
  journal = {Nature Communications},
  volume  = {9},
  pages   = {5},
  year    = {2018},
  doi     = {10.1038/s41467-017-02388-1}
}

@article{Zahn2000,
  author  = {Zahn, Ralph and Liu, Aizhuo and L{\"u}hrs, Thorsten and Riek, Roland and von Schroetter, Christine and L{\'o}pez Garc{\'i}a, Francisco and Billeter, Martin and Calzolai, Luigi and Wider, Gerhard and W{\"u}thrich, Kurt},
  title   = {{NMR} solution structure of the human prion protein},
  journal = {Proceedings of the National Academy of Sciences},
  volume  = {97},
  pages   = {145--150},
  year    = {2000}
}

@article{Prusiner1998,
  author  = {Prusiner, Stanley B.},
  title   = {Prions},
  journal = {Proceedings of the National Academy of Sciences},
  volume  = {95},
  pages   = {13363--13383},
  year    = {1998}
}

@article{SanzHernandez2021,
  author  = {Sanz-Hern{\'a}ndez, M{\'a}ximo and Barritt, Joseph D. and Sobek, Jens and Hornemann, Simone and Aguzzi, Adriano and De Simone, Alfonso},
  title   = {Mechanism of misfolding of the human prion protein revealed by a pathological mutation},
  journal = {Proceedings of the National Academy of Sciences},
  volume  = {118},
  number  = {12},
  pages   = {e2019631118},
  year    = {2021},
  doi     = {10.1073/pnas.2019631118}
}

@article{Santambrogio2026,
  author  = {Santambrogio, Carlo and Innocenti, Nicole and Zanon, Annarita and Requena, Jes{\'u}s R. and Mancini, Ines and Astolfi, Andrea and Barreca, Maria Letizia and Faccioli, Pietro and Biasini, Emiliano and Grandori, Rita},
  title   = {Native mass spectrometry reveals conformational selectivity of a small molecule designed to target a folding intermediate of the cellular prion protein},
  journal = {bioRxiv},
  year    = {2026},
  doi     = {10.64898/2026.12.10.772811},
  note    = {preprint}
}

@article{dietrich2021sde,
  author  = {Dietrich, Felix and Makeev, Alexei and Kevrekidis, George and Evangelou, Nikolaos and Bertalan, Tom and Reich, Sebastian and Kevrekidis, Ioannis G.},
  title   = {Learning effective stochastic differential equations from microscopic simulations: linking stochastic numerics to deep learning},
  journal = {Chaos},
  volume  = {33},
  number  = {2},
  pages   = {023121},
  year    = {2023},
  doi     = {10.1063/5.0113632}
}

@article{tiana2012ratcheted,
  author  = {Tiana, Guido and Camilloni, Carlo},
  title   = {Ratcheted molecular-dynamics simulations identify efficiently the transition state of protein folding},
  journal = {The Journal of Chemical Physics},
  volume  = {137},
  number  = {23},
  pages   = {235101},
  year    = {2012},
  doi     = {10.1063/1.4769085}
}

@article{Bowman2010adaptive,
  author  = {Bowman, Gregory R. and Ensign, Daniel L. and Pande, Vijay S.},
  title   = {Enhanced Modeling via Network Theory: Adaptive Sampling of {M}arkov State Models},
  journal = {Journal of Chemical Theory and Computation},
  volume  = {6}, pages = {787--794}, year = {2010}, doi = {10.1021/ct900620b}
}

@article{Doerr2014adaptive,
  author  = {Doerr, S. and De Fabritiis, G.},
  title   = {On-the-Fly Learning and Sampling of Ligand Binding by High-Throughput Molecular Simulation},
  journal = {Journal of Chemical Theory and Computation},
  volume  = {10}, pages = {2064--2069}, year = {2014}, doi = {10.1021/ct400919u}
}

@article{Huber1996WE,
  author  = {Huber, G. A. and Kim, S.},
  title   = {Weighted-ensemble {B}rownian dynamics simulations for protein association reactions},
  journal = {Biophysical Journal},
  volume  = {70}, pages = {97--110}, year = {1996}, doi = {10.1016/S0006-3495(96)79552-8}
}

@article{Zuckerman2017WE,
  author  = {Zuckerman, Daniel M. and Chong, Lillian T.},
  title   = {Weighted Ensemble Simulation: Review of Methodology, Applications, and Software},
  journal = {Annual Review of Biophysics},
  volume  = {46}, pages = {43--57}, year = {2017}, doi = {10.1146/annurev-biophys-070816-033834}
}

@article{Invernizzi2020OPES,
  author  = {Invernizzi, Michele and Parrinello, Michele},
  title   = {Rethinking Metadynamics: From Bias Potentials to Probability Distributions},
  journal = {The Journal of Physical Chemistry Letters},
  volume  = {11}, pages = {2731--2736}, year = {2020}, doi = {10.1021/acs.jpclett.0c00497}
}

@article{Bonati2021deepTICA,
  author  = {Bonati, Luigi and Piccini, GiovanniMaria and Parrinello, Michele},
  title   = {Deep learning the slow modes for rare events sampling},
  journal = {Proceedings of the National Academy of Sciences},
  volume  = {118}, pages = {e2113533118}, year = {2021}, doi = {10.1073/pnas.2113533118}
}

\end{document}